\documentclass[a4paper,11p]{article}

\pdfoutput=1

\usepackage[T1]{fontenc} 
\usepackage{graphicx}
\usepackage{epsfig}
\usepackage{amssymb}
\usepackage{amsfonts}
\usepackage{amsmath,euscript,array,mathrsfs}
\usepackage{bbold}
\usepackage{epsf}
\usepackage{slashed}
\usepackage{comment}
\usepackage{colortbl}
\usepackage{cite}

\usepackage{xcolor}
\usepackage{amsmath, amsthm, amsfonts, amssymb, latexsym}
\usepackage[a4paper]{geometry}
\usepackage[utf8]{inputenc}
\usepackage{longtable}
\usepackage{bm}
\usepackage{breqn}

\usepackage[caption=false]{subfig}
\usepackage[colorlinks=true,linktocpage=true,linkcolor=blue,citecolor=blue]{hyperref}

\usepackage{tikz}
\usetikzlibrary{decorations.markings,decorations.pathmorphing}

\usepackage{float}
\usepackage{subfig}

\usepackage{authblk}

\newcommand{\ydot}{\hspace{-0.5mm}\cdot \hspace{-0.5mm}}

\newcommand{\cminus}{\mathbin{\mkern-1.5mu-\mkern-1.5mu}}

\usepackage[font=small,labelfont=bf]{caption}
\graphicspath{ {./images/} }

\numberwithin{equation}{section}

\title{\LARGE \bf Relativistic Navier--Stokes description of heavy-ion collisions

}

\author{Yago~Bea}

\affil{Universidade de Vigo, Departamento de Matemática Aplicada II, As Lagoas, 32004 Ourense, Spain.}

\affil{Instituto de Física, Computación e Ciencia Aeroespacial (IFCAE), Universidade de Vigo. Campus de As Lagoas, E-32004, Ourense, Spain}

\date{}

\begin{document}
	
	\maketitle
	
	\begin{abstract}
	
	We use the causal and well-posed relativistic Navier--Stokes theory of Bemfica, Disconzi, Noronha and Kovtun (BDNK) to describe the quark--gluon plasma produced in Pb--Pb collisions at $\sqrt{s_{\rm NN}}=2.76$~TeV. We introduce \textsc{NASIC}, a new code that solves the BDNK equations in 2+1 dimensions, as well as the second-order theory of Denicol, Niemi, Moln\'ar and Rischke (DNMR) that underlies most current simulations. Using event-by-event fluctuating TRENTo initial conditions, with identical equation of state and transport coefficients, both theories describe the spectra and elliptic flow of identified hadrons measured by ALICE, with largely compatible results. The DNMR evolutions, however, violate causality in sizable regions of the fireball. 
We then analyze the sensitivity to the regulators: doubling the frame coefficients in BDNK theory changes the spectra by less than $1\%$ in off-central collisions, whereas doubling $\tau_\pi$ in DNMR theory changes them by about $6\%$. Reducing $\tau_\pi$ brings the DNMR observables closer to the BDNK ones, but introduces larger causality violations, revealing a tension between being in the effective-field-theory regime and preserving causality. 
In the smaller Xe--Xe system these effects are accentuated. 
Relativistic Navier--Stokes theory thus emerges as a viable and robust framework for heavy-ion phenomenology.
	
	\end{abstract}
	
	\tableofcontents

\section{Introduction}

The quark--gluon plasma (QGP) provides a unique laboratory for studying strongly interacting matter under extreme conditions.
Heavy-ion collisions at the Relativistic Heavy Ion Collider (RHIC) and at the Large Hadron Collider (LHC) have established over the past two decades a broad experimental program devoted to its characterization~\cite{Jaiswal:2020hvk,Busza:2018rrf}, which continues with high-precision measurements~\cite{ALICE:2022wpn,Okawa:2023asr,Aparin:2023fml} and will be extended by forthcoming facilities at the LHC, FAIR and NICA~\cite{ALICE:2022wwr,Agarwal:2022ydl,MPD:2022qhn}. Central to the interpretation of these measurements is relativistic viscous hydrodynamics, whose success in describing the collective behavior of the QGP has made it an essential tool for the quantitative extraction of its properties from experimental data~\cite{Romatschke:2017ejr,Heinz:2004qz,Teaney:2009qa,Heinz:2024jwu}.

The extension of hydrodynamics to relativistic dissipative systems has a long history. The early first-order formulations, namely the relativistic versions of the Navier--Stokes equations due to Eckart~\cite{Eckart:1940te} and to Landau and Lifshitz~\cite{LandauBook}, were later shown to suffer from pathologies related to stability and causality~\cite{Hiscock:1985zz}. Why the theory that should describe viscous fluids in a relativistic setting appeared to be unphysical remained a fundamental open question for decades. The study of the quark--gluon plasma, however, called for a relativistic viscous hydrodynamic description~\cite{Teaney:2003kp}. These difficulties motivated the development of theories with an enlarged set of dynamical variables, most notably the Müller--Israel--Stewart (MIS) framework~\cite{Muller:1967zza,Israel:1976tn,Israel:1979wp} and its subsequent extensions, such as DNMR~\cite{Denicol:2012cn}. 
In these theories, which are rooted in kinetic theory, the dissipative part of the stress tensor is treated as an independent dynamical variable, governed by its own evolution equation, and terms up to second order in the gradient expansion are retained.
They alleviated the problems of the first-order formulations and have since become the standard framework of relativistic viscous hydrodynamics, extensively employed in phenomenological simulations of heavy-ion collisions and implemented in well-established codes such as MUSIC~\cite{Schenke:2010nt,Schenke:2010rr,Paquet:2015lta}, SONIC~\cite{Habich:2014jna}, VISHNU~\cite{Shen:2014vra} and Trajectum~\cite{Nijs:2020roc}.

More recently, however, it has been understood how to obtain a well-behaved version of relativistic Navier--Stokes theory. From the modern perspective of effective field theory (EFT), hydrodynamics can be understood as a gradient expansion, with ideal hydrodynamics as the leading-order term and relativistic Navier--Stokes theory corresponding to the inclusion of the first-order correction. Formally, performing a perturbative field redefinition at first order provides a physically equivalent description up to higher-order terms, which are small and negligible if the system is in the effective-field-theory regime. Performing different field redefinitions and truncating at first order thus provides physically equivalent versions of the relativistic Navier--Stokes equations; this is a standard procedure in effective field theory. Hence, in this specific sense, there is a family of relativistic Navier--Stokes equations, one for each field redefinition~\cite{Kovtun:2019hdm}. In this context, a field redefinition is also known as a `hydrodynamic frame'.

A major advance was the mathematical analysis of the well-posedness and causality of the equations in these general frames by Bemfica, Disconzi and Noronha~\cite{Bemfica:2017wps,Bemfica:2019knx,Bemfica:2020zjp}, with further developments by Kovtun~\cite{Kovtun:2019hdm}, including their interpretation from the EFT perspective. The resulting formulation has since become known as BDNK. This analysis shows that causality and well-posedness hold provided that a set of inequalities involving the frame coefficients is satisfied, conditions that the Landau frame fails to meet, which explains the pathologies of the traditional formulations. This constitutes a key development in the foundations of relativistic hydrodynamics, from which a new framework for relativistic viscous fluids is now emerging. 
The message for phenomenologists is simple: a well-behaved version can be obtained by performing a suitable field redefinition of the usual Landau-frame relativistic Navier--Stokes equations.

This naturally raises a fundamental question: can one hydrodynamic formulation provide a systematically more accurate description of the experimental data than another? Two arguments bear on this question. First, within the regime of validity of hydrodynamics, formulations that encode the same physics to a given order in the gradient expansion are expected to provide equivalent descriptions, with differences appearing only at higher order. In this regime, one should therefore not expect a genuine phenomenological preference for one formulation over another. Second, the situation is qualitatively different if one formulation fails to satisfy the conditions required for a causal and well-posed evolution. In such a regime, its dynamics can no longer be regarded as a controlled and predictive description, irrespective of whether particular observables remain numerically close to the experimental data.

We now turn to the mathematical foundations of MIS-type theories. For years, these theories were used to describe experimental data from heavy-ion collisions without a proof of their well-posedness and causality. It was not until recently that the first results were obtained~\cite{Bemfica:2020xym}, which have since been extended~\cite{Cordeiro:2026jle}. One of their most important conclusions is that the causality and well-posedness conditions depend on the local state of the fluid, through its energy density and dissipative stresses, and must therefore be monitored pointwise in spacetime for every evolution. Tests of these conditions in realistic simulations have revealed violations in some regions of spacetime, and further studies over recent years have confirmed this picture~\cite{Plumberg:2021bme,Chiu:2021muk,ExTrEMe:2023nhy,Domingues:2024pom,Bea:2025eov,Gavassino:2025bsn}. 

Evaluating the implications of these violations for the interpretation of the experimental data remains an open challenge. At present, no way has been found to remedy these problems within MIS-type theories, and the only way to avoid them is to use a formulation in which they are absent, such as BDNK theory. 
The implications are not expected to be dramatic, since MIS-type theories describe the experimental data to a large extent, but they may affect the interpretation of some observables. A prominent example is the extraction of the QCD transport coefficients: in MIS-type theories, the violations happen to be larger where the gradients are larger, which are precisely the regions in which the observables are most sensitive to these coefficients.

We emphasize, however, that this correlation should not be mistaken for a causal relation. Since the violations tend to appear where the gradients are large, one might be led to attribute them to a breakdown of the gradient expansion, that is, to the system lying outside the EFT regime. Well-posedness and causality, on the one hand, and the validity of the EFT, on the other, are nevertheless independent questions, which merely happen to coincide in some of the MIS-type evolutions studied so far. Counterexamples exist in both directions: Navier--Stokes theory in the Landau frame is ill posed arbitrarily deep in the EFT regime, whereas BDNK theory in suitable frames is well posed arbitrarily far from it. Below we will also show examples where DNMR theory, with a reduced relaxation time, fails even at equilibrium (no gradients) in a realistic QGP evolution.

Building on these foundational results, several numerical studies investigated the nonlinear dynamics of relativistic Navier--Stokes theory and established the viability of evolving the equations~\cite{Bea:2023rru,Bantilan:2022ech,Pandya:2021ief,Pandya:2022pif,Pandya:2022sff,Keeble:2025bkc,Clarisse:2025lli}.These results provided evidence that the BDNK equations admit physically sensible hydrodynamic solutions in controlled setups.
In particular, Ref.~\cite{Bea:2023rru} analyzed, in controlled settings, important aspects that were essential for further extensions to phenomenological applications, such as frame robustness and effective-field-theory analyses, paving the way for the subsequent developments.
More recently, relativistic Navier--Stokes theory has also been applied to boost-invariant $(2+1)$-dimensional systems with fluctuating initial conditions, including a comparison with MIS theory~\cite{Patel:2026dba}.

A first direct application to heavy-ion phenomenology was presented in \cite{Bea:2025eov}, where relativistic Navier--Stokes theory was used to describe central Pb--Pb collisions at the LHC and was shown to reproduce the measured transverse-momentum spectra satisfactorily. This study provided a proof of principle that relativistic Navier--Stokes theory can serve as a viable framework for heavy-ion phenomenology and constitutes an important motivation for the present work. That study also presented the first comparison with MIS-type theory in the description of experimental data; we show in Appendix~\ref{sec:minimalMIS} that the large second-order effects found there originate in the minimal MIS theory used, and are largely absent in DNMR theory.

Beyond this proof of principle, Ref.~\cite{Bea:2025eov} addressed several conceptual and practical issues in the implementation of relativistic Navier--Stokes theory in realistic simulations. A simple class of hydrodynamic frames was identified that retains the minimal structures required to ensure causality and well-posedness, leading to particularly transparent conditions on the frame parameters, and the physical interpretation of the additional frame-dependent terms was clarified through the distinction between type-I and type-II frames. In a non-conformal theory these conditions depend on the local thermodynamic state, through the speed of sound, so it is not a priori guaranteed that a single frame can satisfy them throughout an evolution. It was proven, by explicit construction, that frames exist for which the conditions are satisfied for every state. This constitutes one of the main advantages over MIS-type theories, for which no such result is currently known. The specification of the initial time derivatives, required since the relativistic Navier--Stokes equations are second order in time, was also addressed, and the dependence of the evolution on the hydrodynamic frame was investigated quantitatively, providing a direct test of frame robustness. Taken together, these results laid the conceptual and practical foundations for the realistic phenomenological applications of relativistic Navier--Stokes theory that we present here.\newline

In this paper, we advance this program by extending the applications of relativistic Navier--Stokes theory in heavy-ion phenomenology.
We perform event-by-event simulations with fluctuating initial conditions generated using TRENTo, an equation of state obtained from lattice QCD, and temperature-dependent shear and bulk viscosities, and fully resolve the transverse dynamics under longitudinal boost invariance. The hydrodynamic evolution is followed up to particlization, with the freeze-out hypersurface reconstructed using the Cornelius algorithm and particle distributions obtained through the Cooper--Frye prescription. We apply this framework to Pb--Pb collisions at $\sqrt{s_{NN}}=2.76$~TeV at the LHC in the 0--5\% and 40--50\% centrality classes, and obtain a satisfactory description of the transverse-momentum spectra and elliptic flow of identified hadrons measured by the ALICE Collaboration.

To carry out this program, we introduce \textsc{NASIC}, a numerical code that solves the relativistic Navier--Stokes equations in $(2+1)$ dimensions. \textsc{NASIC} accommodates a general equation of state, state-dependent shear and bulk viscosities, and arbitrary frame functions, allowing different causal and well-posed hydrodynamic frames to be explored. Its implementation is validated through convergence tests on realistic heavy-ion evolutions and through Gubser flow.

For comparison with standard frameworks, we employ the widely used DNMR theory, with second-order transport coefficients based on those of the MUSIC code; to this end, we have adapted \textsc{NASIC} to evolve the DNMR equations. Both theories are evolved with identical input: initial data, equation of state, transport coefficients, freeze-out prescription, calibration and numerical code. This allows for a quantitative comparison of how the two theories describe the observables. We find that both theories describe the data with comparable quality.

From the EFT perspective discussed above, the regulators of both theories, namely the frame-dependent terms in BDNK theory and the second-order terms in DNMR theory, enter only at second order in the gradient expansion, and their effect on the observables is therefore expected to be small. This expectation holds only if the evolution lies within the EFT regime. We verify that this is the case by comparing the viscous contributions to the stress tensor with the ideal ones: they are about $30\%$ at the initial time and decrease rapidly during the evolution. Moreover, we vary the regulators of each theory by a factor of two. In BDNK theory, this amounts to a change of hydrodynamic frame, so that the analysis of the sensitivity to the regulators is at the same time a test of frame robustness: the observables are essentially unchanged, confirming that BDNK theory is frame robust in realistic event-by-event evolutions and extending the tests of our previous work. In DNMR theory, doubling the relaxation time changes the observables considerably more, particularly in off-central collisions. Since the second-order terms of DNMR theory are proportional to $\tau_\pi$, a natural way to suppress this dependence is to reduce the relaxation time; halving $\tau_\pi$ indeed brings the DNMR results closer to those of relativistic Navier--Stokes theory.

This route, however, collides with causality. We evaluate the DNMR causality conditions pointwise in spacetime, finding violations in substantial regions inside the freeze-out surface. These regions are larger in smaller systems, such as off-central collisions. When $\tau_\pi$ is halved to bring the DNMR solutions closer to the EFT regime, the violations grow until they cover the whole region inside the freeze-out surface.

To verify whether our conclusions become more pronounced in smaller systems, we further analyze Xe--Xe collisions at $\sqrt{s_{NN}}=5.44$~TeV, restricting ourselves to central collisions. Compared with central Pb--Pb collisions, the dependence of DNMR theory on its regulator, relative to that of BDNK theory, increases, and the violations of causality are slightly enhanced. The natural next step is light-ion collisions, where, based on this work, we expect both the sensitivity to the regulators and the causality violations to become more pronounced; we will report on them elsewhere.

The interested reader may jump to section \ref{sec:Discussion} Discussion for a summary and conclusions. 

\section{Relativistic Navier-Stokes theory}

We consider a relativistic fluid characterized by an equation of state
\begin{equation}
	p=p(\epsilon)\,,
	\label{equation_of_state}
\end{equation}
where $\epsilon$ and $p$ denote the energy density and pressure. The speed of sound is given by
\begin{equation}
	c_s^2:=\frac{dp}{d\epsilon}\,.
	\label{Definition_speed_of_sound}
\end{equation}

The fluid four-velocity is normalized as $u^\mu u_\mu=-1$. We use the mostly-plus metric signature, $(-,+,+,+)$, and units $\hbar=c=k_B=1$, converting between fm and GeV with $\hbar c=0.1973$~GeV\,fm.
 We define the projector transverse to the fluid four-velocity as
$\Delta^{\mu\nu}:=g^{\mu\nu}+u^\mu u^\nu$. We further introduce the comoving derivatives  $\, \dot{ \epsilon} \,:= u^{\mu}\nabla_{\mu} \epsilon$ and $\dot u^\mu:=u^\nu\nabla_\nu u^\mu$ and the spatial derivative transverse to the fluid flow $\nabla_{\perp}^{\mu}:= \Delta^{\mu\nu} \nabla_{\nu} $.
The shear and vorticity tensors are defined, respectively, as
\begin{equation}
	\sigma^{\mu\nu}
	:=\nabla^{\mu}_{\perp} u^{\nu} + \nabla^{\nu}_{\perp} u^{\mu}-\frac{2}{3} \Delta^{\mu\nu} \nabla_{\alpha} u^{\alpha} \,,
	\qquad
	\omega^{\mu\nu}
	:=
	\frac{1}{2}
	\left(\nabla^{\mu}_{\perp} u^{\nu} - \nabla^{\nu}_{\perp} u^{\mu} 
	\right)\,.
\end{equation}

The constitutive relations of ideal hydrodynamics are given by
\begin{equation}
	T^{\mu\nu} = \epsilon\,u^\mu\,u^\nu + p\,\Delta^{\mu\nu} \, .
	\label{Constitutive_ideal} 
\end{equation}
The dynamical equations are given by the conservation of the stress-energy tensor
\begin{equation}
	\nabla_{\mu}T^{\mu\nu} = 0\,, 
	\label{conservation0} 
\end{equation}
Equivalently, \eqref{conservation0} can be expressed in terms of their longitudinal and transverse projections with respect to the fluid four-velocity,
which explicitly are
\begin{subequations}
	\begin{align}
		 \frac{\dot{\epsilon}}{\epsilon+p}+\nabla \ydot u  &=0\,\,, \label{EOMs_ideal_hydrodynamicsa}\\
		\dot{u}^{\mu}+c_s^2 \frac{\nabla_{\perp}^{\mu} \epsilon}{\epsilon+p}&=0\,\,,\label{EOMs_ideal_hydrodynamicsb}
	\end{align}
	\label{EOMs_ideal_hydrodynamics}
\end{subequations}
Where $\nabla \ydot u := \nabla_{\mu} u^{\mu}$. 
The first-order constitutive relations in the hydrodynamic gradient expansion in the Landau frame are given by \cite{LandauBook}
\begin{equation}
	T^{\mu\nu} = \epsilon\,u^\mu\,u^\nu + p\,\Delta^{\mu\nu} -\eta \, \sigma^{\mu\nu} - \zeta \, \nabla \ydot u \, \Delta^{\mu\nu}  \,,
	\label{Constitutive_first_order_non_conformal_Landau} 
\end{equation}
where $\eta$ and $\zeta$ denote the shear and bulk viscosities, respectively.
The Landau frame is the standard hydrodynamic frame used in heavy-ion phenomenology, and we start the presentation from this theory to make contact with the conventional approach. 

Following the principles of effective field theory, we consider a field redefinition of the fundamental hydrodynamic fields $\{\epsilon,u^{\mu}\}$ by first order terms in the hydrodynamic gradient expansion. 
Poincare symmetry allows two scalar structures $\{\dot{\epsilon}, \nabla \ydot u\}$ and two vectors structures
$\{\dot{u}^{\mu},\nabla_{\perp}^{\mu} \epsilon\}$.
Specifically, we consider the following field redefinition 
\begin{subequations}
	\begin{align}
		\epsilon &\rightarrow \epsilon+ \mathcal{A} %
		\,\,, \label{Field_redefinition_non_conformal2a}\\
		u^\mu  &\rightarrow u^\mu + \frac{\mathcal{Q}^{\mu}}{\epsilon+p} %
		\,\, ,\label{Field_redefinition_non_conformal2b}
	\end{align}
	\label{Field_redefinition_non_conformal2}
\end{subequations}
Where
\begin{subequations}
\begin{align}
	\mathcal{A} &:= a_1\,(\eta+\frac{3}{4}\zeta)  \left(\frac{\dot{\epsilon}}{\epsilon+p}+\nabla \cdot u \right) \,,  \label{Our_field_redefinitiona} \\
	\mathcal{Q}^{\mu} &:= a_2 (\eta+\frac{3}{4}\zeta) \left( \dot{u}^{\mu}+c_s^2 \frac{\nabla_{\perp}^{\mu} \epsilon}{\epsilon+p} \right) \,.	\label{Our_field_redefinitionb}
\end{align}
	\label{Our_field_redefinition}
\end{subequations}
Here, $a_1$ and $a_2$  are functions of the energy density that parametrize the field redefinition. 
We consider a particular subset of the most general field redefinitions allowed by the symmetries~\cite{Kovtun:2019hdm}, namely the class of type~II frames introduced in~\cite{Bea:2025eov}, where it was demonstrated to be well suited for phenomenological applications.
Type II frames are defined as those proportional to the ideal equations of motion, and type I frames are those not proportional to the ideal hydrodynamics equations of motion~\cite{Bea:2025eov}.

Under the field redefinition \eqref{Field_redefinition_non_conformal2} the stress tensor \eqref{Constitutive_first_order_non_conformal_Landau} takes the form

\begin{align}
	T^{\mu\nu}
	={}
	\epsilon\,u^\mu u^\nu
	+p\,\Delta^{\mu\nu}
	-\eta \,\sigma^{\mu\nu}
	-\zeta & \,\nabla \hspace{-0.5mm}\cdot \hspace{-0.5mm} u\,
	\Delta^{\mu\nu}
	\nonumber\\
	&+\mathcal{A}\,u^\mu u^\nu
	+c_s^2\mathcal{A}\,\Delta^{\mu\nu}
	+\mathcal{Q}^{\mu}u^\nu
	+u^\mu\mathcal{Q}^\nu
	\,,
	\label{stress_tensor_generic_frame}
\end{align}
where contributions of second and higher order in derivatives have been neglected, consistently with effective field theory.
The dynamical equations of the theory are derived by imposing the conservation law~\eqref{conservation0} on the stress tensor~\eqref{stress_tensor_generic_frame}, obtaining

\begin{subequations}
	\begin{align}
		\dot{\epsilon}+(\epsilon+p)\nabla \ydot u
		&=
		\zeta\,(\nabla \ydot u)^2
		+\frac{1}{2}\eta\,\sigma_{\mu\nu}\sigma^{\mu\nu}
		\nonumber\\
		&\quad
		-\dot{\mathcal A}
		-(1+c_s^2)\mathcal A\,\nabla \ydot u
		-\nabla \ydot \mathcal Q
		+u\ydot\dot{\mathcal Q}
		\,,
		\label{explicit_EOMsa}
		\\[1ex]
		(\epsilon+p)\dot u^\mu
		+c_s^2\nabla_\perp^\mu\epsilon
		&=
		\zeta\,(\nabla \ydot u)\dot u^\mu
		+\nabla_\perp^\mu\!\left(\zeta\,\nabla \ydot u\right)
		+\Delta^\mu_{\lambda}\nabla_\nu
		\!\left(\eta\,\sigma^{\nu\lambda}\right)
		\nonumber\\
		&\quad
		\cminus(1+c_s^2)\mathcal A\,\dot u^\mu
		\cminus\nabla_\perp^\mu\!\left(c_s^2\mathcal A\right)
		\cminus\dot{\mathcal Q}^{\mu}
		\cminus\frac{4}{3} \nabla \ydot u \, \mathcal Q^\mu
		\cminus u\ydot\dot{\mathcal Q}\,u^\mu
		\cminus\mathcal Q_\nu
		(
		\frac{1}{2}\sigma^{\nu\mu}
		+\omega^{\nu\mu}
		)
		.
		\label{explicit_EOMsb}
	\end{align}
	\label{explicit_EOMs}
\end{subequations}

These constitute the relativistic Navier-Stokes equations expressed in a general type~II frame.
Each pair of functions $a_1(\epsilon)$, $a_2(\epsilon)$ corresponds to a different field redefinition, or hydrodynamic frame \cite{Kovtun:2019hdm}, and the Landau frame is given by $a_1=a_2=0$.
For type-II frames, the general conditions for a locally well-posed initial value problem (Cauchy problem) and for causality derived in Refs.~\cite{Bemfica:2019knx,Bemfica:2020gcl} reduce, as shown in Ref.~\cite{Bea:2025eov}, to the simple inequalities
\begin{equation}
	a_1 \geq \frac{4}{3c_s^2}   \, \,, ~~~~~  a_2 \geq \frac{a_1}{\frac{3}{4}(1-c_s^2)^2 a_1-c_s^2}  \, \,.
	\label{wellposedness_conditions0} 
\end{equation}
Their simplicity makes them particularly convenient for phenomenological applications\footnote{equivalent conditions were subsequently considered in Ref.~\cite{Patel:2026dba}.}.

The terms $\mathcal{A}$ and $\mathcal{Q}^{\mu}$ are proportional to the ideal hydrodynamic equations of motion and therefore contribute only at second or higher order on shell. Consequently, within the EFT regime, they do not modify the physical content of the theory at first order, and $\epsilon$ and $u^\mu$ retain their usual Landau frame interpretations as the local-rest-frame energy density and fluid four-velocity, respectively. 
That is, type II frames satisfying \eqref{wellposedness_conditions0} `regulate' the Navier-Stokes equations so that they are well behaved, and at the same time they do not change the physical content to first order as long as the system is in the EFT regime.

From a phenomenological perspective, the additional terms can be regarded as regulating contributions to the evolution equations. In the regime relevant for heavy-ion phenomenology, they remain parametrically small and therefore do not significantly modify the physical evolution. Their role is thus not to introduce new leading-order dynamics, but rather to regularize the equations while leaving the phenomenological content essentially unchanged. From the point of view of effective field theory, this behavior is natural. The additional contributions enter at higher order in the gradient expansion and therefore lie beyond the first-order hydrodynamic terms. As long as the system remains within the regime of validity of the effective theory, such higher-order corrections are expected to remain subleading with respect to the leading hydrodynamic dynamics.

From a mathematical perspective, however, these terms play a crucial role. Although parametrically small, they modify the differential structure of the equations in such a way that the initial-value problem becomes well posed. Their importance is therefore not associated with a large quantitative effect on the physical evolution, but with ensuring the mathematical consistency and predictivity of the theory. 

Finally, we present a specific frame. We now address an important question:  can we choose a frame such that the conditions \eqref{wellposedness_conditions0}  are ensured for every value of energy density, and thus ensured for every point in space time and for every evolution? Answering this question is of great relevance, otherwise the main advantage over MIS would be lost. In \cite{Bea:2025eov} it was proven that it is possible, by finding at least one such frame, namely
\begin{equation}
\{a_1,a_2\}=\left\{\frac{25}{12\, c_s^2}\,,\;\frac{100}{75-150\, c_s^2+27\, c_s^4}\right\}
\qquad (\text{frame 1})\,,
\label{sharply_causal_frame1}
\end{equation}
For a QCD equation of state, this frame satisfies the inequalities~\eqref{wellposedness_conditions0} for every value of $\epsilon$, which enters through $c_s^2(\epsilon)$.

When describing the experimental data, we will check that the results are robust against changing hydrodynamic frames. Moreover, when performing EFT analysis and frame robustness, we will consider different frames. An important question is that sufficiently close frames will provide close solutions, so in order to properly test frame robustness, the frames must be sufficiently different from each other. For this purpose, we consider the same frame as above separated by a factor of 2
\begin{equation}
\{a_1,a_2\}=2\left\{\frac{25}{12\, c_s^2}\,,\;\frac{100}{75-150\, c_s^2+27\, c_s^4}\right\}
\qquad (\text{frame 2})\,,
\label{sharply_causal_frame2}
\end{equation}
Unlike frame 1, which saturates the second inequality in Eq.~\eqref{wellposedness_conditions0}, so that its largest characteristic speed equals the speed of light (it is sharply causal), frame 2 does not saturate it.

\subsection{Second-order theory: DNMR}

For comparison with relativistic Navier--Stokes, we consider the second-order theory derived by Denicol, Niemi, Moln\'ar, and Rischke (DNMR) from the Boltzmann equation~\cite{Denicol:2012cn}, which belongs to the M\"uller--Israel--Stewart class~\cite{Muller:1967zza,Israel:1976tn,Israel:1979wp} and underlies most current hydrodynamic simulations of heavy-ion collisions~\cite{Schenke:2010nt,Schenke:2010rr,Paquet:2015lta}. In this theory, the shear stress tensor $\pi^{\mu\nu}$ and the bulk pressure $\Pi$ are promoted to independent dynamical variables. The energy-momentum tensor reads
\begin{equation}
T^{\mu\nu}=\epsilon\, u^\mu u^\nu+(p+\Pi)\,\Delta^{\mu\nu}+\pi^{\mu\nu},
\label{eq:Tmunu_DNMR}
\end{equation}
where $\Delta^{\mu\nu}=g^{\mu\nu}+u^\mu u^\nu$, and $\pi^{\mu\nu}$ is symmetric, transverse, $u_\mu\pi^{\mu\nu}=0$, and traceless, $\pi^\mu{}_\mu=0$. The dissipative variables obey the relaxation equations
\begin{align}
\tau_\Pi\, u^\mu\nabla_\mu\Pi+\Pi&=-\zeta\,\theta-\delta_{\Pi\Pi}\,\Pi\,\theta-\frac{\lambda_{\Pi\pi}}{2}\,\pi^{\mu\nu}\sigma_{\mu\nu}\,,
\label{eq:DNMR_bulk}\\
\tau_\pi\,\Delta^{\mu\nu}_{\alpha\beta}\,u^\lambda\nabla_\lambda\pi^{\alpha\beta}+\pi^{\mu\nu}&=-\eta\,\sigma^{\mu\nu}-\delta_{\pi\pi}\,\pi^{\mu\nu}\theta-\frac{\tau_{\pi\pi}}{2}\,\pi_\alpha^{\langle\mu}\sigma^{\nu\rangle\alpha}-\varphi_7\,\pi_\alpha^{\langle\mu}\pi^{\nu\rangle\alpha}-\frac{\lambda_{\pi\Pi}}{2}\,\Pi\,\sigma^{\mu\nu}\,,
\label{eq:DNMR_shear}
\end{align}
with $\theta=\nabla_\mu u^\mu$, $\sigma^{\mu\nu}$ the shear tensor defined above, $\Delta^{\mu\nu}_{\alpha\beta}=\tfrac{1}{2}(\Delta^\mu_\alpha\Delta^\nu_\beta+\Delta^\mu_\beta\Delta^\nu_\alpha)-\tfrac{1}{3}\Delta^{\mu\nu}\Delta_{\alpha\beta}$, and $A^{\langle\mu}_\lambda B^{\nu\rangle\lambda}=\Delta^{\mu\nu}_{\alpha\beta}A^{\alpha\lambda}B^\beta{}_\lambda$. Our $\sigma^{\mu\nu}$ is twice the shear tensor used in Refs.~\cite{Denicol:2012cn,Schenke:2010nt,Schenke:2010rr,Paquet:2015lta}; the factors $1/2$ keep the normalization of the transport coefficients of those references. As in most applications to heavy-ion collisions, we omit the couplings to the vorticity. The equations of motion are the conservation equations $\nabla_\mu T^{\mu\nu}=0$ together with Eqs.~\eqref{eq:DNMR_bulk} and~\eqref{eq:DNMR_shear}. When all second-order coefficients vanish, they reduce to the relativistic Navier--Stokes constitutive relations in the Landau frame, $\pi^{\mu\nu}=-\eta\sigma^{\mu\nu}$ and $\Pi=-\zeta\theta$.

The relaxation terms, proportional to $\tau_\pi$ and $\tau_\Pi$, and the terms with coefficients $\delta_{\Pi\Pi}$, $\lambda_{\Pi\pi}$, $\delta_{\pi\pi}$, $\tau_{\pi\pi}$, $\varphi_7$, and $\lambda_{\pi\Pi}$ are all of second order in gradients. In DNMR theory these coefficients are not independent: for a given microscopic theory they are determined in terms of the relaxation times. We use the values implemented in MUSIC~\cite{Schenke:2010nt,Schenke:2010rr,Paquet:2015lta},
\begin{equation}
\tau_\pi=\frac{5\,\eta}{\epsilon+p}\,,\qquad
\tau_\Pi=\frac{\zeta}{15\left(\frac{1}{3}-c_s^2\right)^2(\epsilon+p)}\,,
\label{eq:relaxation_times}
\end{equation}
and
\begin{equation}
\frac{\delta_{\pi\pi}}{\tau_\pi}=\frac43,\quad
\frac{\tau_{\pi\pi}}{\tau_\pi}=\frac{10}{7},\quad
\frac{\lambda_{\pi\Pi}}{\tau_\pi}=\frac65,\quad
\frac{\delta_{\Pi\Pi}}{\tau_\Pi}=\frac23,\quad
\frac{\lambda_{\Pi\pi}}{\tau_\Pi}=\frac85\Big(\frac13-c_s^2\Big),
\label{eq:DNMR_coefficients}
\end{equation}
while we set $\varphi_7=0$, whereas MUSIC uses $\varphi_7=9/(70p)$.
From the effective-field-theory point of view adopted in this work, the physics we aim to constrain, the shear and bulk viscosities $\eta$ and $\zeta$, enters at first order, while these terms are of second order and play the same role as the frame terms of BDNK theory, i.e., they regulate the first-order theory. Within the regime of validity of hydrodynamics, the observables should therefore not depend appreciably on their values. Although $\tau_\pi$ is in principle a physical transport coefficient of QCD, extracting it from data would require observables sensitive to second-order effects, which would signal that the evolution is at the edge of the regime of validity of the effective theory; we therefore do not attempt to determine it. We take the values~\eqref{eq:relaxation_times} as a reference and test the dependence of the observables on them by repeating the simulations with $\tau_\pi$ doubled, and also reduced by a factor of two, keeping $\tau_\Pi$ fixed, so that all shear coefficients proportional to $\tau_\pi$ are rescaled accordingly (Sec.~\ref{sec:sensitivity}).
We have also considered the minimal MIS theory used in Ref.~\cite{Bea:2025eov}, in which all second-order coefficients other than the relaxation times are set to zero. Although effective field theory would suggest that its second-order terms are small, in heavy-ion collisions we find them to be large, whereas in DNMR theory the additional terms largely compensate the relaxation term. We therefore use DNMR theory for the comparison with relativistic Navier--Stokes theory; details are given in Appendix~\ref{sec:minimalMIS}.

Causality of Eqs.~\eqref{eq:DNMR_bulk} and~\eqref{eq:DNMR_shear} in the full nonlinear regime is determined by the necessary and sufficient conditions of Ref.~\cite{Cordeiro:2026jle}, which extend the earlier results of Ref.~\cite{Bemfica:2020xym}. Let $\Lambda_1\le\Lambda_2\le\Lambda_3$ be the eigenvalues of $\pi^\mu{}_\nu$ in the space orthogonal to $u^\mu$ ($\Lambda_1+\Lambda_2+\Lambda_3=0$), $E=\epsilon+p+\Pi$, and $\hat v_a$ the components, in the corresponding eigenbasis, of a unit spatial vector in the local rest frame. The squared characteristic velocities $w$ along $\hat v$ are the roots of $\mathcal P_3(w)=w^3-\mathcal A_2w^2+\mathcal A_1w-\mathcal A_0$, and the evolution is causal if and only if, for every direction,
\begin{equation}
\mathcal D\ge0,\quad 0\le\tfrac{\mathcal A_2}{3}\le1,\quad \mathcal A_1\ge0,\quad \mathcal A_0\ge0,\quad 1-\mathcal A_2+\mathcal A_1-\mathcal A_0\ge0,\quad 1-\tfrac23\mathcal A_2+\tfrac13\mathcal A_1\ge0,
\label{eq:causality_DNMR}
\end{equation}
where $\mathcal D=-27\big[2(\mathcal A_2/3)^3-(\mathcal A_2/3)\mathcal A_1+\mathcal A_0\big]^2-4\big[\mathcal A_1-3(\mathcal A_2/3)^2\big]^3$ is the discriminant; that is, all characteristic velocities are real and do not exceed the speed of light. Eliminating $\delta\epsilon$, $\delta\Pi$ and $\delta\pi^{\mu\nu}$ from the principal symbol in the local rest frame, we find $\mathcal P_3(w)=\det(w\,\mathbb 1-N)$, with $N_{ab}=K_{ab}/(E+\Lambda_a)$ and
\begin{equation}
K_{ab}=\delta_{ab}\Big[\bar\eta+\frac{\tau_{\pi\pi}}{4\tau_\pi}\big(\Lambda_a+\Lambda_{\hat v}\big)\Big]
+\hat v_a\hat v_b\Big[c_s^2E+\bar\zeta+\frac{\bar\eta}{3}+\Big(\frac{\delta_{\pi\pi}}{\tau_\pi}-\frac{\tau_{\pi\pi}}{12\tau_\pi}\Big)\Lambda_a\Big]
+\hat v_a\hat v_b\Lambda_b\Big[c_s^2+\frac{\lambda_{\Pi\pi}}{\tau_\Pi}-\frac{\tau_{\pi\pi}}{12\tau_\pi}\Big],
\end{equation}
where $\bar\eta=(\eta+\lambda_{\pi\Pi}\Pi/2)/\tau_\pi$, $\bar\zeta=(\zeta+\delta_{\Pi\Pi}\Pi)/\tau_\Pi$ and $\Lambda_{\hat v}=\sum_a\Lambda_a\hat v_a^2$. For $\delta_{\pi\pi}=\tau_{\pi\pi}=\lambda_{\Pi\pi}=0$ this reproduces Corollary~2 of Ref.~\cite{Cordeiro:2026jle}. With the coefficients of Eqs.~\eqref{eq:relaxation_times} and~\eqref{eq:DNMR_coefficients},
\begin{equation}
\bar\eta=\frac{\epsilon+p}{5}+\frac{3}{5}\Pi,\qquad
\bar\zeta=15\Big(\frac13-c_s^2\Big)^2(\epsilon+p)+\frac23\Pi,
\end{equation}
so the conditions depend only on $\epsilon$, $\Pi$, $\Lambda_a$ and $c_s^2$, and not on $\eta/s$ or $\zeta/s$. In equilibrium, $\Lambda_a=\Pi=0$, the roots are $w=1/5$ (shear) and $w=c_s^2+15(1/3-c_s^2)^2+4/15$ (sound), so that causality requires $2/15\le c_s^2\le 7/15$, which holds for a standard QCD equation of state. The speed of sound of our equation of state has its minimum, $c_s^2=0.144$, at $T\approx147$~MeV, so the equilibrium state is causal everywhere, but with a small margin near the crossover. When $\tau_\pi$ is reduced by a factor of two, the shear contribution to $\bar\eta$ doubles, the equilibrium roots become $w=2/5$ and $w=c_s^2+15(1/3-c_s^2)^2+8/15$, and causality in equilibrium requires $1/5\le c_s^2\le 2/5$, which is violated in a temperature window around the minimum of $c_s^2$. We evaluate Eqs.~\eqref{eq:causality_DNMR} at every grid point on a grid of directions $\hat v$.
More generally, for $\tau_\pi=f\,\tau_\pi^{\rm ref}$, causality in equilibrium at the minimum of $c_s^2$ requires $f\gtrsim0.83$.

\section{A new numerical code: \textsc{NASIC}}
\label{sec:NASIC}

In this section we present a new code, \textsc{NASIC}: {\it relativistic NAvier--Stokes for Ion Collisions}. 
Although designed to evolve the BDNK equations, \textsc{NASIC} has also been adapted to evolve DNMR theory, which we use for comparison throughout this work.

We consider our fluid in $3+1$ dimensional Minkowski spacetime. We assume boost invariance along one spatial direction, which we identify with the beam axis. 
 We use Milne coordinates adapted to the beam axis, $\{\tau,x,y,\eta_s\}$, which are related to Cartesian coordinates $\{t,x,y,z\}$ by
\begin{align}
&t=\tau \cosh{\eta_s} \,,~~~ z=\tau \sinh{\eta_s} \,.
\label{Milne_coordinates}
\end{align}
The four velocity is
\begin{align}
	&u^{\mu}=(u^{\tau},u^x,u^y,0) \,,
	\label{u_components}
\end{align}
where $u^{\tau}=\sqrt{1+(u^x)^2+(u^y)^2}$. 

We evolve the relativistic Navier-Stokes equations 	\eqref{explicit_EOMs}, which under these symmetry assumptions become $(2+1)$-dimensional partial differential equations (PDEs) depending on the coordinates $\tau$, $x$ and $y$, and we choose as our fundamental variables $\{\epsilon,u^x,u^y\}$.
The equations of motion are second order in derivatives and linear
in the second time derivatives of the fundamental variables. We therefore solve
algebraically for these derivatives.
Denoting
\begin{equation}
	\mathbf U := (\epsilon,u^x,u^y)\,,
\end{equation}
the resulting expressions can be written schematically as
\begin{equation}
	\partial_\tau^2 U_A
	=
	F_A\!\left(
	\mathbf U,\partial_\tau\mathbf U,
	\partial_k\mathbf U,\partial_k\partial_\tau\mathbf U,\partial_k\partial_l\mathbf U
	\right),
	\qquad
	A\in\{\epsilon,u^x,u^y\}\,,
\end{equation}
where $k,l\in\{x,y\}$. The explicit expressions for $F_A$ are lengthy and
will not be displayed.

To obtain a system that is first order in time, we introduce the time derivatives of the fundamental variables as new independent variables,
\begin{equation}
	\mathbf \Pi := \partial_\tau \mathbf U\,,
\end{equation}
so that the evolution equations take the compact form
\begin{equation}
	\partial_\tau\mathbf U=\mathbf\Pi,
	\qquad
	\partial_\tau\mathbf\Pi=\mathbf F\,.
\end{equation}
Collecting the six evolved fields into the state vector $\mathbf W:=(\mathbf U,\mathbf\Pi)$, this system can be written as
\begin{equation}
	\partial_\tau \mathbf W = \mathbf R(\mathbf W)\,,
	\qquad
	\mathbf R(\mathbf W) := \left(\mathbf\Pi,\mathbf F\right).
\end{equation}
This formulation allows the system to be evolved using standard explicit
time-integration schemes.

Relativistic Navier--Stokes theory allows for a general equation of state, state-dependent transport coefficients, and general frame functions $a_1(\epsilon)$ and $a_2(\epsilon)$, consistently with the effective-field-theory framework. This generality is preserved in \textsc{NASIC}, which accommodates arbitrary functions $p(\epsilon)$, $\eta(\epsilon)$, $\zeta(\epsilon)$, $a_1(\epsilon)$, and $a_2(\epsilon)$.

The equations are discretized on a uniform Cartesian spatial grid using sixth-order
centered finite-difference operators for the first and second spatial derivatives.
Time integration is performed with a fourth-order Adams--Bashforth multistep
scheme, initialized using a standard fourth-order Runge--Kutta method for the
first time steps. Sixth-order Kreiss--Oliger dissipation is included to control
high-frequency numerical noise. In the following, we describe each of these ingredients in detail.

\textit{Grid.} We discretize the transverse plane on a uniform Cartesian grid covering the domain $(x,y)\in[-L,L]^2$, with $N$ points in each direction. The grid points are located at
\begin{equation}
x_i = -L + (i-1)\,h\,,\qquad y_j = -L + (j-1)\,h\,,\qquad i,j=1,\dots,N\,,
\end{equation}
with uniform spacing $h \equiv \Delta x = \Delta y = 2L/N$, so that the origin $x=y=0$ is a grid point. Regarding the number of points used in our simulations, 
the results for the 0--5\% class are obtained with $N=500$ and those for the 40--50\% class with $N=400$, while coarser and finer grids are used for the convergence tests of Appendix~\ref{sec:AppendixA}; the value of $L$ is specified for each simulation.
We impose periodic boundary conditions, implemented by padding the domain with $N_g=3$ ghost zones in each direction, which is the minimum required by the sixth-order stencils used for the spatial derivatives and the Kreiss--Oliger dissipation described below. The domain is chosen large enough that the fluid does not reach the boundaries during the evolution, so the choice of boundary conditions does not affect the results; we adopt periodic boundary conditions for simplicity.

\textit{Finite differences.} Spatial derivatives are discretized with standard sixth-order centered finite-difference stencils. Denoting by $f$ any of the evolved variables, by $f_{i,j}$ its value at $(x_i,y_j)$, and by $f^{(k)}_{m}$ its value at the grid point displaced $m$ points from $(x_i,y_j)$ along the direction $k\in\{x,y\}$ (i.e., $f^{(x)}_{m}=f_{i+m,j}$ and $f^{(y)}_{m}=f_{i,j+m}$, with $f^{(k)}_{0}=f_{i,j}$), the first and second derivatives along $k$ are approximated as
\begin{align}
\left.\partial_k f\right|_{i,j} &\simeq \frac{-f^{(k)}_{-3}+9f^{(k)}_{-2}-45f^{(k)}_{-1}+45f^{(k)}_{1}-9f^{(k)}_{2}+f^{(k)}_{3}}{60\,h}, \label{eq:FD1}\\
\left.\partial_k^2 f\right|_{i,j} &\simeq \frac{2f^{(k)}_{-3}-27f^{(k)}_{-2}+270f^{(k)}_{-1}-490f^{(k)}_{0}+270f^{(k)}_{1}-27f^{(k)}_{2}+2f^{(k)}_{3}}{180\,h^2}.
\end{align}
The mixed derivative is computed directly with a single two-dimensional stencil, given by the tensor product of the one-dimensional first-derivative stencils in Eq.~\eqref{eq:FD1},
\begin{equation}
\left.\partial_x\partial_y f\right|_{i,j} \simeq \frac{1}{3600\,h^2}\sum_{m,m'=-3}^{3} c_m\, c_{m'}\, f_{i+m,\,j+m'},
\qquad
(c_{-3},\dots,c_{3}) = (-1,\,9,\,-45,\,0,\,45,\,-9,\,1),
\end{equation}
which involves only the $6\times 6$ off-axis points around $(x_i,y_j)$ (since $c_0=0$) and is also sixth-order accurate.

\textit{Time integration.} After the spatial discretization, the first-order system $\partial_\tau \mathbf W = \mathbf R(\mathbf W)$ reduces to a set of ordinary differential equations for the evolved fields at each grid point, where all spatial derivatives appearing in $\mathbf F$ are evaluated with the finite-difference operators described above. We integrate this system in time with the explicit fourth-order Adams--Bashforth (AB4) method,
\begin{equation}
\mathbf{W}^{n+1} = \mathbf{W}^{n} + \frac{\Delta\tau}{24}\left(55\,\mathbf{R}^{n} - 59\,\mathbf{R}^{n-1} + 37\,\mathbf{R}^{n-2} - 9\,\mathbf{R}^{n-3}\right),
\label{eq:AB4}
\end{equation}
where $\mathbf{W}^{n}$ denotes the solution at $\tau^{n}=\tau_{0}+n\,\Delta\tau$ and $\mathbf{R}^{n}\equiv\mathbf{R}(\mathbf{W}^{n})$. Being a multistep scheme, AB4 requires only one evaluation of the right-hand side per time step, which makes it computationally cheaper than a Runge--Kutta method of the same order. However, Eq.~\eqref{eq:AB4} needs the right-hand side at the three previous time levels, which are not available at the beginning of the evolution. We therefore compute the first time steps with the classical fourth-order Runge--Kutta (RK4) method,
\begin{equation}
\mathbf{W}^{n+1} = \mathbf{W}^{n} + \frac{\Delta\tau}{6}\left(\mathbf{k}_1 + 2\,\mathbf{k}_2 + 2\,\mathbf{k}_3 + \mathbf{k}_4\right),
\end{equation}
with intermediate stages
\begin{equation}
\mathbf{k}_1 = \mathbf{R}\big(\mathbf{W}^{n}\big), \quad
\mathbf{k}_2 = \mathbf{R}\big(\mathbf{W}^{n} + \tfrac{\Delta\tau}{2}\,\mathbf{k}_1\big), \quad
\mathbf{k}_3 = \mathbf{R}\big(\mathbf{W}^{n} + \tfrac{\Delta\tau}{2}\,\mathbf{k}_2\big), \quad
\mathbf{k}_4 = \mathbf{R}\big(\mathbf{W}^{n} + \Delta\tau\,\mathbf{k}_3\big),
\end{equation}
after which the evolution proceeds with AB4. Since both schemes are fourth-order accurate, the start-up procedure does not degrade the global order of the time integration. The time step is kept constant throughout the evolution and set as $\Delta\tau = C_{\rm CFL}\, h$, where $h$ is the grid spacing and $C_{\rm CFL}$ the Courant factor. Unless otherwise stated, we use $C_{\rm CFL} = 0.05$, which we found to provide stable evolutions for the cases considered here.

\textit{Kreiss--Oliger dissipation.} To damp high-frequency numerical noise, we apply sixth-order Kreiss--Oliger dissipation~\cite{KreissOliger} as a filter at the end of each complete time step, after either the RK4 or the AB4 update. For each component $f$ of $\mathbf W$, the updated value at the grid point $(x_i,y_j)$ is modified as
\begin{equation}
f_{i,j} \;\to\; f_{i,j} + \frac{\sigma_{KO}}{64}\sum_{k\in\{x,y\}}\left(f^{(k)}_{-3}-6f^{(k)}_{-2}+15f^{(k)}_{-1}-20f^{(k)}_{0}+15f^{(k)}_{1}-6f^{(k)}_{2}+f^{(k)}_{3}\right),
\end{equation}
where $f^{(k)}_{m}$ is defined as in the finite-difference stencils above and $\sigma_{KO}\geq0$ controls the strength of the dissipation. The stencil corresponds to $h^{6}(D_+D_-)^3 f/64$ along each direction, with $D_\pm$ the forward and backward first-order difference operators, so it acts mainly on modes with wavelengths of a few grid spacings while being negligible for well-resolved smooth solutions. It uses three points on each side, and therefore requires no additional ghost zones. Unless otherwise stated, we use $\sigma_{KO}=0.3$.

\textit{Summary of an evolution step.} A single evolution step from $\tau^{n}$ to $\tau^{n+1}$ proceeds schematically as follows:
\begin{enumerate}
    \item The required hydrodynamic quantities are evaluated from the evolved
    variables $\mathbf W^{n}$ at $\tau^{n}$.

    \item The first, second, and mixed spatial derivatives are computed using the
    finite-difference operators.

    \item These quantities are used to construct the right-hand side $\mathbf R^{n}$ of the
    evolution equations.

    \item The right-hand side is supplied to the time integrator (AB4, or RK4 during the
    first time steps), which advances the evolved variables to $\tau^{n+1}$.

    \item The Kreiss--Oliger filter is applied to the updated variables $\mathbf W^{n+1}$.
\end{enumerate}
This procedure is repeated throughout the evolution.

\textit{Validation tests.} We have validated \textsc{NASIC} with a series of tests, presented in Appendix~\ref{sec:AppendixA}. Most importantly, we perform a self-convergence test directly on realistic heavy-ion evolutions used in the phenomenological analysis, three events of the 40--50\% class evolved with BDNK theory in frame 1, on grids with $N=300$, 400 and 500 points. This tests the numerical scheme in the same regime in which the physical results are obtained, with fluctuating initial data and steep gradients. The solution converges throughout the evolution, with an order that is lower at early times, where the gradients are largest, and approaches 3--4 for most of the evolution. In addition, we verify that the observables do not change appreciably when the resolution is increased. Finally, we reproduce Gubser flow, a nontrivial multidimensional test in the conformal limit, for which the numerical solution converges to the semi-analytic one with order 4.5--4.7, close to the formal order of the scheme.

\textit{Adaptation to DNMR theory.} To compare with the standard approach, we have adapted \textsc{NASIC} to evolve the DNMR equations, that is, $\nabla_\mu T^{\mu\nu}=0$ with the stress tensor~\eqref{eq:Tmunu_DNMR} together with the relaxation equations~\eqref{eq:DNMR_bulk} and~\eqref{eq:DNMR_shear}. In this case, the equations of motion are first order in time, so no reduction is needed and the vector of evolved variables consists of the fundamental hydrodynamic fields together with the independent components of the shear-stress tensor and the bulk pressure,
\begin{equation}
\mathbf W_{\rm DNMR} := \left(\epsilon,\,u^x,\,u^y,\,\pi^{xx},\,\pi^{xy},\,\pi^{yy},\,\Pi\right).
\end{equation}
Under the symmetry assumptions above, $\pi^{\mu\nu}$ has three independent components, and the remaining ones, $\pi^{\tau\tau}$, $\pi^{\tau x}$, $\pi^{\tau y}$, and $\pi^{\eta\eta}$, are determined by the orthogonality and tracelessness conditions $u_\mu\pi^{\mu\nu}=0$ and $\pi^\mu{}_\mu=0$. The equations of motion are linear in the time derivatives of $\mathbf W_{\rm DNMR}$; we solve this linear system in closed form. The equations then take the form $\partial_\tau\mathbf W_{\rm DNMR}=\mathbf R_{\rm DNMR}(\mathbf W_{\rm DNMR})$, where the right-hand side contains only first-order spatial derivatives. The initial data are described in Sec.~\ref{sec:Trento}.

We find that the DNMR evolutions are less stable than the BDNK ones in sharply causal frames, especially at the edge of the fireball, where the energy density approaches the regulator. To obtain stable evolutions, we adjust some of the numerical ingredients described above. We use fourth-order finite differences for the spatial derivatives, which we find to be more stable in this case, a Courant factor $C_{\rm CFL}=0.05$, and a Kreiss--Oliger coefficient $\sigma_{KO}$ between $0.2$ and $0.02$, depending on the evolution. In a few evolutions we also increase the regulator up to $\epsilon_{\rm reg}=5\times10^{-5}\,\epsilon_{\rm max}$. By contrast, the BDNK evolutions are stable over a wide range of numerical parameters. All other numerical ingredients (grid, time integration, Kreiss--Oliger filter and energy-density regulator) are the same as for BDNK theory.

\textit{Computational cost.} A key advantage of the numerical scheme described above is its computational efficiency. Finite-difference discretizations evaluate spatial derivatives directly from the grid values with fixed stencils, avoiding the reconstruction, flux evaluation, and limiting steps required by finite-volume schemes, and the AB4 integrator requires only one evaluation of the right-hand side per time step. As a representative example, the relativistic Navier--Stokes evolution of Fig.~\ref{Evolution_off_central_1} on a $400\times400$ grid, from $\tau_0$ to $\tau=\mathrm{10}$~fm/$c$, takes about $14$~minutes on a laptop with a 14-core Apple M4 Pro processor and 48~GB of RAM, using a \textsc{Mathematica}~14.1 implementation with the core routines compiled to C.
The efficiency of finite-difference schemes compared to finite-volume ones has also been noted in other codes used for heavy-ion phenomenology, such as Trajectum~\cite{Nijs:2020roc,Nijs:2020ors}, which offers both a finite-difference solver, based on Ref.~\cite{Luzum:2008cw}, and a finite-volume solver.
The use of finite differences rather than conservative, flux-based methods is possible because viscosity smooths out shock waves in BDNK theory, so that the solutions remain smooth and well resolved; we discuss this choice in more detail in Appendix~\ref{sec:AppendixA}.

\paragraph{Equation of state and viscosities.} We employ the equation of state obtained from lattice QCD by the HotQCD collaboration \cite{HotQCD:2014kol}, which they parameterize by

\begin{align}
	\frac{p}{T^4}(T)&= \frac{1}{2}\left(1+\tanh\left[c_t(\bar{t}-t_0)\right] \right) \frac{p_{\text{id}}+a_n/\bar{t}+b_n/\bar{t}^2
		+d_n/\bar{t}^4}{1+a_d/\bar{t}+b_d/\bar{t}^2
		+d_d/\bar{t}^4} \, \,, 
	\label{EoS_QCD}
\end{align}

With $\bar{t}=T/\tilde{T}_c$ and 

\small
\begin{center}
\begin{tabular}{ |c|c|c|c|c|c|c|c|c|c| } 
\hline
 $\tilde{T}_c$ & $p_{\text{id}}$ & $c_t $  &  $t_0$    & $a_n$      & $b_n$  & $d_n$      &  $a_d$ & $b_d$    & $d_d$ \\ 
 \hline
        154 &      $95\pi^2/180$          & 3.8706 & 0.9761  & -8.7704 & 3.92 & 0.3419 &  -1.26 & 0.8425 & -0.0475 \\ 
 \hline
\end{tabular}
\end{center}
\normalsize

With the temperature assumed to be in MeV. The entropy density, energy density and speed of sound follow from the standard thermodynamic relations $s=dp/dT$, $\epsilon=Ts-p$ and $c_s^2=dp/d\epsilon$.

The parametrization \eqref{EoS_QCD} is fitted to lattice data and is not meant to describe very low temperatures. Below $T\approx 70$~MeV the speed of sound decreases rapidly, and the energy density vanishes at $T\approx 54$~MeV and becomes negative below. However, a hydrodynamic simulation necessarily contains regions of arbitrarily low energy density: the dilute edges of the fireball, which extend down to the regulator $\epsilon_{\rm reg}=10^{-5}\epsilon_{\rm max}$ that we impose in the initial data.
 The physics of interest is insensitive to these regions, which lie far below the freeze-out surface, but they are evolved numerically like any other part of the grid. Therefore the equation of state has to be defined there, and it has to be smooth: any non-smoothness of $p(\epsilon)$ at low energy densities becomes a non-smoothness of the evolved fields at the edges of the fireball, which degrades the convergence of the high-order finite-difference scheme and can spoil the evolution. This is especially important because, as the fireball expands and cools, an increasing fraction of the grid lies in this region. For the same reason, we do not use tabulated equations of state interpolated at low order, which introduce kinks at the table nodes.

We therefore continue the equation of state to low energy densities by an analytic blend in the speed of sound,
\begin{equation}
c_s^2(\epsilon)=F(\epsilon)\,c_{s,\mathrm{HQ}}^2(\epsilon)+\left[1-F(\epsilon)\right]L\,,\qquad
F(\epsilon)=\frac{1}{2}\left[1+\tanh\!\left(\ln\frac{\epsilon}{\epsilon_m}+1\right)\right],
\label{EoS_blend}
\end{equation}
where $c_{s,\mathrm{HQ}}^2(\epsilon)$ is the speed of sound of \eqref{EoS_QCD} at the temperature at which its energy density equals $\epsilon$, which is well defined and smooth for all $\epsilon>0$, and $\epsilon_m=\epsilon_{\mathrm{HQ}}(80~\mathrm{MeV})=4.329\times10^{-3}$~GeV/fm$^3$. The pressure is obtained by integration, $p(\epsilon)=\int_0^{\epsilon}c_s^2\,d\epsilon'$, so that $p\to0$ as $\epsilon\to0$, and the constant $L=0.2835$ is fixed by requiring that $p$ coincides with the HotQCD pressure at high temperature. The temperature and the entropy density follow from $d\ln T=c_s^2\,d\epsilon/(\epsilon+p)$ and $s=(\epsilon+p)/T$, so the resulting equation of state is thermodynamically consistent by construction. It is analytic in the whole range of energy densities, and the speed of sound decreases monotonically from $L$ at low energy densities to the HotQCD values above $T\approx100$~MeV. The modification of HotQCD is negligible in the region relevant for the physics: for $T\geq120$~MeV the speed of sound and the pressure differ from \eqref{EoS_QCD} by less than $1.1\times10^{-4}$ and $6\times10^{-4}$ (relative), respectively, and by less than $5\times10^{-6}$ and $3\times10^{-5}$ for $T\geq150$~MeV.

We use the parametrizations of the specific shear and bulk viscosities of Ref.~\cite{Bernhard:2019bmu}, with the maximum a posteriori values obtained in the Bayesian analysis of Ref.~\cite{Parkkila:2021tqq},
\begin{subequations}
	\begin{align}
		(\eta/s)(T)&= (\eta/s)(\hat{T}_c)+(\eta/s)_{\text{slope}} (T-\hat{T}_c)\left(\frac{T}{\hat{T}_c}\right)^{(\eta/s)_{\text{crv}}} \, \,, \label{Initial_data_sinusoidala}\\
		(\zeta/s)(T)&= \frac{(\zeta/s)_{\text{max}}}{1+\left( \frac{T-(\zeta/s)_{\text{peak}}}{(\zeta/s)_{\text{width}}}\right)^2} \, \,, \label{Initial_data_sinusoidald}
	\end{align}
	\label{shear_bulk_viscosities_QCD}
\end{subequations} 
With
\small
\begin{center}
\begin{tabular}{ |c|c|c|c|c|c|c| } 
 \hline
 $\hat{T}_c$ & $(\eta/s)(\hat{T}_c)$ & $(\eta/s)_{\text{slope}}$  &  $(\eta/s)_{\text{crv}}$     & $(\zeta/s)_{\text{peak}}$     & $(\zeta/s)_{\text{max}}$  & $(\zeta/s)_{\text{width}}$      \\ 
 \hline
        0.147 &     0.104        & 0.425 &  -0.738  & 0.170 & 0.010& 0.057  \\ 
 \hline
\end{tabular}
\end{center}
\normalsize
Where the temperature is expressed in GeV. In Refs.~\cite{Bernhard:2019bmu,Parkkila:2021tqq}, Eq.~\eqref{Initial_data_sinusoidala} is used for $T>\hat{T}_c$, with $\eta/s$ constant below $\hat{T}_c$. Since such a piecewise definition is not smooth at $\hat{T}_c$, we use Eq.~\eqref{Initial_data_sinusoidala} at all temperatures, and regularize it at low energy densities as described below.

As for the equation of state, these parametrizations have to be continued to the dilute regions of the fireball. The quantities that enter the equations of motion are $\eta/(\epsilon+p)=(\eta/s)/T$ and $\zeta/(\epsilon+p)=(\zeta/s)/T$, which set the dissipative length scales and, in BDNK, the frame parameters. At low temperatures, Eq.~\eqref{Initial_data_sinusoidala} vanishes at $T\approx45$~MeV and becomes negative below, while Eq.~\eqref{Initial_data_sinusoidald} tends to the constant $(\zeta/s)_{\rm max}/[1+((\zeta/s)_{\rm peak}/(\zeta/s)_{\rm width})^2]\approx10^{-3}$, so that $\zeta/(\epsilon+p)$ grows as $1/T$. We therefore blend both quantities, with the same function $F(\epsilon)$ of Eq.~\eqref{EoS_blend}, towards their values at $T_m=80$~MeV:
\begin{equation}
\frac{\eta}{\epsilon+p}=F(\epsilon)\,\frac{(\eta/s)(T)}{T}+\left[1-F(\epsilon)\right]\frac{(\eta/s)(T_m)}{T_m}\,,\qquad
\frac{\zeta}{\epsilon+p}=F(\epsilon)\,\frac{(\zeta/s)(T)}{T}+\left[1-F(\epsilon)\right]\frac{(\zeta/s)(T_m)}{T_m}\,,
\label{transport_blend}
\end{equation}
where $T(\epsilon)$ is the temperature of the equation of state described above. Both quantities are thus analytic, positive and bounded at all energy densities, and they coincide with Eqs.~\eqref{shear_bulk_viscosities_QCD} in the region relevant for the physics, up to corrections of relative order $1-F\lesssim10^{-3}$ for $T\geq120$~MeV.

Since our code evolves the energy density $\epsilon$, the equation of state and the transport coefficients enter the simulations as functions of $\epsilon$, namely $p(\epsilon)$, $c_s^2(\epsilon)$, $T(\epsilon)$, $s(\epsilon)$, $\eta(\epsilon)$ and $\zeta(\epsilon)$, which constitute the input of NASIC. These functions cannot be written in closed form, since they involve the inversion of $\epsilon_{\rm HQ}(T)$ and the integrals that define $p(\epsilon)$ and $T(\epsilon)$. We therefore tabulate them on a grid of $8001$ points uniform in $\ln\epsilon$, from $\epsilon=10^{-30}$~GeV$^4$ to $\epsilon=31.12$~GeV$^4$, which corresponds to $T=1.2$~GeV, with spacing $\Delta\ln\epsilon\approx9\times10^{-3}$. We store $\ln p$, $\ln T$, $\ln s$, $\ln\eta$, $\ln\zeta$ and $c_s^2$ as functions of $\ln\epsilon$, and evaluate them by seventh-order polynomial interpolation. The interpolation error, measured against the exact construction at the midpoints between grid points, is below $4\times10^{-14}$ (relative) for $p$, $T$ and $s$ and below $3\times10^{-15}$ for $c_s^2$, that is, at the level of machine precision.

\subsection{Initial conditions: TRENTo}
\label{sec:Trento}

The relativistic Navier–Stokes equations \eqref{explicit_EOMs} are second order in derivatives. Accordingly, the initial data consist of the fundamental variables, in our case $\epsilon$, $u^x$, and $u^y$, together with their first time derivatives, $\partial_\tau\epsilon$, $\partial_\tau u^x$, and $\partial_\tau u^y$, specified throughout the computational domain on the initial time slice. \textsc{NASIC} allows for general initial data of this form.

For the phenomenological applications considered in this work, we employ fluctuating initial conditions generated with TRENTo~\cite{Moreland:2014oya,TRENToGitHub}. 
TRENTo provides event-by-event transverse profiles $s_{\rm TR}(x,y)$ of the entropy deposited per unit rapidity.
The model is characterized by the reduced-thickness parameter $p$, the fluctuation parameter $k$ and the nucleon width $w$; the overall normalization of the profiles is fixed separately by the constant $N_s$ introduced below.
 For Pb--Pb collisions at $\sqrt{s_{NN}}=2.76$~TeV we use $p=0$, $k=1.6$, $w=0.5$~fm, and an inelastic nucleon--nucleon cross section $\sigma_{NN}=6.4$~fm$^2$, consistent with the Bayesian analysis of Ref.~\cite{Bernhard:2016tnd}, with all other parameters set to their default values; the changes for Xe--Xe collisions are given in Sec.~\ref{sec:XeXe}. The TRENTo profiles are computed on a grid covering $-20\le x,y\le 20$~fm with spacing $0.025$~fm, i.e., $1600\times1600$ points, and are then interpolated onto the \textsc{NASIC} grid.

The default TRENTo profiles are not smooth, since the Gaussian thickness function of each nucleon is truncated at five nucleon widths. We modified TRENTo to remove this artificial truncation and to use the exact exponential, so that the resulting initial data are smooth, which improves the convergence of the finite differences in \textsc{NASIC}. Details are given in Appendix~\ref{app:trento_smooth}.

Centrality classes are determined as in experiment, by sorting a sample of 1000 minimum-bias TRENTo events according to their total integrated entropy, which serves as a proxy for the final charged-particle multiplicity. For each event, TRENTo also provides the number of participant nucleons $N_{\rm part}$ and the eccentricities $\varepsilon_n$ of the initial entropy profile, which for $n=2$ quantify its ellipticity; for definitions see Appendix~\ref{app:trento_smooth}. The events evolved in each class are specified in Sec.~\ref{sec:Phenomenology}.

The initial entropy density $s$ is obtained by multiplying the TRENTo profile of each event, $s_{\rm TR}(x,y)$, by the normalization constant $N_s$, which is the same for all events, and the initial energy density then follows from the equation of state,
\begin{equation}
s(\tau_0,x,y) = \frac{N_s\, s_{\rm TR}(x,y)}{\tau_0}\,,
\qquad
\epsilon(\tau_0,x,y) = \epsilon\big(s(\tau_0,x,y)\big)\,,
\qquad
u^x(\tau_0,x,y)=u^y(\tau_0,x,y)=0\,,
\label{eq:initial_profile}
\end{equation}
where $\epsilon(s)$ is obtained from the equation of state through the thermodynamic relations $s=dp/dT$ and $\epsilon=Ts-p$, and the fluid is initially at rest in the transverse plane. The normalization constant $N_s$ and the initialization time $\tau_0$ are calibrated to the experimental spectra in the $0$--$5\%$ centrality class and kept fixed for all other classes, so that the results for non-central collisions involve no additional tuning. The same initial profiles are used for the BDNK and DNMR theories.

To regularize the initial data in the dilute periphery, a standard procedure in numerical simulations of the quark--gluon plasma, we add a small constant floor $\epsilon_{\rm reg}$ to the initial energy-density profile of Eq.~\eqref{eq:initial_profile}. We set $\epsilon_{\rm reg}=10^{-5}\,\epsilon_{\rm max}$, with $\epsilon_{\rm max}$ the maximum of the profile, and increase it up to $5\times10^{-5}\,\epsilon_{\rm max}$ in a few evolutions in frame 2 and in DNMR theory, which are less stable numerically in that region. We verified that varying $\epsilon_{\rm reg}$, including reductions by a factor of two, leaves the observables unchanged within numerical accuracy.

We now describe the initial data that we choose for the first time derivatives $\partial_\tau\epsilon$, $\partial_\tau u^x$, and $\partial_\tau u^y$. 
Given that TRENTo does not provide these derivatives, we choose them such that they satisfy the ideal equations of motion \eqref{EOMs_ideal_hydrodynamics} on the initial time slice, setting at $\tau=\tau_0$
\begin{equation}
	\partial_\tau \epsilon = -\frac{\epsilon+p}{\tau_0}\,,
	\qquad
	\partial_\tau u^x = -\frac{c_s^2\,\partial_x\epsilon}{\epsilon+p}\,,
	\qquad
	\partial_\tau u^y = -\frac{c_s^2\,\partial_y\epsilon}{\epsilon+p}\,,
	\label{Initial_data_boost_inv1}
\end{equation}
where both sides are evaluated at $\tau=\tau_0$, with the energy density on the right-hand side given by the initial profile \eqref{eq:initial_profile}.
This is a natural choice: if the system is already described by hydrodynamics at $\tau_0$, its initial data satisfy the ideal equations of motion up to first-order gradient corrections, which are small within the regime of validity of the EFT.
This prescription has been shown to provide a suitable initialization for the description of experimental data from heavy-ion collisions in Ref.~\cite{Bea:2025eov}, as well as in controlled setups for conformal theories in Ref.~\cite{Bea:2023rru}.  Moreover, it is consistent with the general analysis of initial conditions in relativistic Navier--Stokes theory from an effective field theory perspective presented in Ref.~\cite{Gavassino:2026xjw}.

Alternatively, the time derivatives can be obtained from dynamical models of the pre-equilibrium stage, such as classical Yang--Mills simulations like IP-Glasma~\cite{Schenke:2018fci} or effective kinetic theory propagators such as K{\o}MP{\o}ST~\cite{Kurkela:2018wud,Kurkela:2018vqr}.
Since these models evolve the system in time, they provide the time derivatives of the hydrodynamic fields at the initialization time, which could replace Eq.~\eqref{Initial_data_boost_inv1} in the initialization of the BDNK equations. We leave this study for future work.

The initial energy density provided by TRENTo, together with the vanishing initial velocity, defines Landau-frame quantities, $T^{\mu\nu}u_\nu=-\epsilon\,u^\mu$, which should in general be transformed to the causal frame in which the BDNK equations are evolved. In our setup no transformation is needed: since the initial time derivatives in Eq.~\eqref{Initial_data_boost_inv1} satisfy the ideal equations of motion, $\mathcal{A}$ and $\mathcal{Q}^\mu$ vanish identically at $\tau=\tau_0$, and the two frames coincide. Even for more general initial data, the difference would be of second order for the type-II frames considered here, and hence small.

For the DNMR evolutions, the evolved variables are $\epsilon$, $u^x$, $u^y$, the three independent components of the shear-stress tensor, $\pi^{xx}$, $\pi^{xy}$, and $\pi^{yy}$, and the bulk pressure $\Pi$. The initial energy density and flow velocity are chosen exactly as in the BDNK case, Eq.~\eqref{eq:initial_profile}. For the dissipative currents, we use their Navier--Stokes values at $\tau=\tau_0$,
\begin{equation}
\pi^{\mu\nu} = -\eta\,\sigma^{\mu\nu}\,,
\qquad
\Pi = -\zeta\,\nabla_\mu u^\mu\,,
\end{equation}
with $\sigma^{\mu\nu}$ the shear tensor. Since the fluid is initially at rest in the transverse plane, the only contribution to $\sigma^{\mu\nu}$ and $\nabla_\mu u^\mu$ comes from the longitudinal boost-invariant expansion, $\nabla_\mu u^\mu = 1/\tau_0$, and these expressions reduce to
\begin{equation}
\pi^{xx}=\pi^{yy}=\frac{2\eta}{3\tau_0}\,,
\qquad
\pi^{xy}=0\,,
\qquad
\Pi=-\frac{\zeta}{\tau_0}\,,
\end{equation}
where the transport coefficients are evaluated with the initial energy-density profile.

\subsection{Particlization: Cornelius and Cooper--Frye}
\label{sec:cornelius}

To determine the particlization hypersurface, $\Sigma_{\rm fo}$, we employ the Cornelius algorithm~\cite{Huovinen:2012is}.
We define particlization to occur at a constant temperature $T_{\rm fo}$, or equivalently at the corresponding energy density $\epsilon_{\rm fo}$ determined by the equation of state.
Cornelius reconstructs $\Sigma_{\rm fo}$ from the hydrodynamic fields defined on the discrete spacetime grid. For this purpose, the hydrodynamic fields are stored every 10 time steps, so that the temporal extent of the cells used by Cornelius is $10\,\Delta\tau$, while their spatial extent is the grid spacing $h$. In each cell of the $(\tau,x,y)$ grid, Cornelius determines whether the surface $\epsilon=\epsilon_{\rm fo}$ crosses the cell by comparing the energy density at its eight vertices with $\epsilon_{\rm fo}$, locates the intersection points along the cell edges by linear interpolation, and constructs the corresponding surface elements and their outward-pointing normal vectors. The hydrodynamic fields, in particular the transverse velocities $u^x$ and $u^y$, are interpolated trilinearly at the centroid of each surface element. In BDNK theory, the fields used to construct the hypersurface and interpolated on it are those mapped back to the Landau frame, Eq.~\eqref{Landau_matching}. We thus obtain the geometrical and hydrodynamic information on the particlization hypersurface required for the subsequent conversion into particle distributions,
\begin{equation}
\left.
\left\{
d\Sigma_\mu,\,
\epsilon,\,
u^x,\,
u^y
\right\}
\right|_{\Sigma_{\rm fo}} .
\label{eq:Cornelius_output}
\end{equation}
Once the particlization hypersurface and the hydrodynamic fields on it have been determined, the continuous fluid description must be converted into a description in terms of emitted particles. This conversion is performed locally on the particlization hypersurface, where the thermodynamic and hydrodynamic properties of the fluid determine the momentum distribution of the particles emitted from each surface element.

The Cooper--Frye prescription~\cite{Cooper:1974mv} provides a relation between the hydrodynamic fields on the particlization hypersurface and the resulting particle distributions.
Physically, it assumes that each element of the hypersurface emits hadrons with a thermal distribution in the local rest frame of the fluid, which is blue-shifted by the local fluid velocity due to the expansion.
For a hadron species $i$, the invariant momentum distribution is given by
\begin{equation}
E\frac{dN_i}{d^3p}
=
\frac{g_i}{(2\pi)^3}
\int_{\Sigma_{\rm fo}}
p^\mu d\Sigma_\mu\,
f_i(x,p)\,,
\label{eq:CooperFrye}
\end{equation}
where $g_i$ denotes the degeneracy of the species, $p^\mu$ its four-momentum, $d\Sigma_\mu$ the oriented hypersurface element, and $f_i(x,p)$ the distribution function evaluated from the local hydrodynamic fields on $\Sigma_{\rm fo}$. We assume that hadrons are emitted with a Boltzmann distribution in the local rest frame of the fluid, $f_i=\exp\left(p^\mu u_\mu/T_{\rm fo}\right)$.

For the boost-invariant evolution considered in this work, the integration over the spacetime rapidity can be performed analytically. We parametrize the particle four-momentum in terms of its transverse momentum $p_T$, azimuthal angle $\phi_p$, and momentum rapidity $y_p$, with transverse mass $m_T=\sqrt{m_i^2+p_T^2}$. In Milne coordinates, its components read $p^\tau = m_T\cosh(y_p-\eta_s)$, $p^x=p_T\cos\phi_p$, $p^y=p_T\sin\phi_p$, and $p^\eta=m_T\sinh(y_p-\eta_s)/\tau$, while the fluid four-velocity is given by Eq.~\eqref{u_components}. The surface element takes the form $d\Sigma_\mu=(d\Sigma_\tau,d\Sigma_x,d\Sigma_y,0)\,d\eta_s$, where the components $d\Sigma_\tau$, $d\Sigma_x$, and $d\Sigma_y$ are obtained from Cornelius and include the factor $\tau$, such that $d\Sigma_\tau=\tau\,dx\,dy$ for a surface of constant $\tau$. Integrating over $\eta_s$, Eq.~\eqref{eq:CooperFrye} becomes
\begin{align}
\frac{dN_i}{p_T\,dp_T\,dy_p\,d\phi_p}
\propto{}&
\int_{\Sigma_{\rm fo}}
e^{\,p_T\left(u^x\cos\phi_p+u^y\sin\phi_p\right)/T_{\rm fo}}
\left[
m_T\,K_1\!\left(\frac{m_T u^\tau}{T_{\rm fo}}\right) d\Sigma_\tau
\right.
\nonumber\\
&\left.
+\,
p_T\,K_0\!\left(\frac{m_T u^\tau}{T_{\rm fo}}\right)\left(\cos\phi_p\, d\Sigma_x+\sin\phi_p\, d\Sigma_y\right)
\right],
\label{eq:CooperFrye_boost}
\end{align}
where $K_0$ and $K_1$ are modified Bessel functions of the second kind, $m_i$ is the mass of the hadron species $i$, and the integral now runs over the three-dimensional hypersurface in $(\tau,x,y)$; see, e.g., Ref.~\cite{Heinz:2004qz}. As a consequence of boost invariance, the result is independent of $y_p$, and we accordingly compare with experimental data at midrapidity. Since chemical freeze-out and resonance decays are not included in our setup, the absolute yields of the different hadron species are not predicted. We therefore leave the proportionality constant in Eq.~\eqref{eq:CooperFrye_boost} unspecified and fix it independently for each hadron species by fitting the experimental spectra in the $0$--$5\%$ centrality class, together with the freeze-out temperature $T_{\rm fo}$, the normalization $N_s$, and the initialization time $\tau_0$. All these parameters are then kept fixed for all other centrality classes, so that both the shape of the spectra and their centrality dependence are predictions of the calculation. The proportionality constant cancels in $v_2$.

The transverse-momentum spectrum and the elliptic flow coefficient are obtained from the azimuthal dependence of Eq.~\eqref{eq:CooperFrye_boost}. For each event, the spectrum is given by
\begin{equation}
\frac{dN_i}{p_T\,dp_T\,dy_p}
=
\int_0^{2\pi} d\phi_p\,\frac{dN_i}{p_T\,dp_T\,dy_p\,d\phi_p}\,,
\label{eq:spectrum_def}
\end{equation}
and the elliptic flow coefficient is computed from the rotationally invariant magnitude of the second Fourier harmonic,
\begin{equation}
v_2(p_T) = \frac{\left|\int_0^{2\pi} d\phi_p\, e^{2i\phi_p}\, \dfrac{dN_i}{p_T\,dp_T\,dy_p\,d\phi_p}\right|}{\int_0^{2\pi} d\phi_p\,\dfrac{dN_i}{p_T\,dp_T\,dy_p\,d\phi_p}}\,,
\label{eq:v2_def}
\end{equation}
which is independent of the orientation of the event. The $p_T$-integrated $v_2$ of each event, which enters Eq.~\eqref{eq:v2SP} as $v_{2,e}^{\rm ref}$, is defined analogously, by integrating numerator and denominator over 
$0<p_T<2$~GeV and summing over pions, kaons and protons weighted with the constants~\eqref{calib_constants}.
In summary, for each hydrodynamic evolution we construct the particlization hypersurface with Cornelius, obtaining the data in Eq.~\eqref{eq:Cornelius_output}, and insert them into Eq.~\eqref{eq:CooperFrye_boost}, where the surface integral reduces to a sum over the surface elements; the spectra and $v_2$ then follow from Eqs.~\eqref{eq:spectrum_def} and~\eqref{eq:v2_def}.

To compare with experimental data, we average over the events of each centrality class. The spectra are computed as the event average of Eq.~\eqref{eq:spectrum_def}. The elliptic flow is computed with the scalar-product method used by ALICE~\cite{ALICE:2014wao},
\begin{equation}
v_2\{\mathrm{SP}\}(p_T)=\frac{\langle N_e(p_T)\,v_{2,e}(p_T)\,v_{2,e}^{\rm ref}\rangle}{\langle N_e(p_T)\rangle\sqrt{\langle (v_{2,e}^{\rm ref})^2\rangle}}\,,
\label{eq:v2SP}
\end{equation}
where $\langle\cdots\rangle$ denotes the average over events, $N_e(p_T)$ and $v_{2,e}(p_T)$ are the spectrum and elliptic flow of event $e$, Eqs.~\eqref{eq:spectrum_def} and~\eqref{eq:v2_def}, and $v_{2,e}^{\rm ref}$ is its $p_T$-integrated elliptic flow defined above. Combining the magnitudes of $v_{2,e}(p_T)$ and $v_{2,e}^{\rm ref}$ in this way assumes that the second-order event plane is independent of $p_T$, as is the case to a good approximation in hydrodynamics.

We conclude this section by commenting on some aspects of the particlization procedure. First, we include the entire freeze-out hypersurface in the Cooper--Frye integral, without excluding the regions where $p^\mu d\Sigma_\mu<0$, which correspond to particles flowing back into the hydrodynamic region; we have explicitly verified that the effect of these contributions on the observables considered in this work is small.
Second, we include the shear viscous correction to the distribution function only for the elliptic flow, Eq.~\eqref{eq:deltaf_shear}, where it plays a significant role; the spectra are computed without it.
Third, we consider only thermal hadrons emitted directly from the freeze-out hypersurface, without resonance decays. As a consequence, the excess of pions observed experimentally at low transverse momentum, which originates mainly from resonance decays, is not reproduced by our calculations, and we exclude this region when fixing the normalization constant $N_s$. Moreover, we employ a single freeze-out hypersurface and do not include a hadronic afterburner such as \textsc{SMASH}~\cite{SMASH:2016zqf}, so that chemical and kinetic freeze-out are not distinguished. In particular, the relative yields of the different hadron species are not a prediction of our setup, but are fixed by hand through the constants~\eqref{calib_constants}. These extensions will be considered in future work. Since our main goal is to assess the performance of BDNK theory in realistic simulations and to compare it with DNMR theory under identical conditions, rather than to perform a precision fit to experimental data, these simplifications are applied identically to all evolutions, allowing for a consistent comparison between theories.

\paragraph{Viscous corrections to the distribution function.}
For the elliptic flow, we include the shear viscous correction to the distribution function at particlization. Following the standard Grad (14-moment) prescription employed in MUSIC~\cite{Schenke:2010nt,Schenke:2010rr,Paquet:2015lta}, the Boltzmann distribution is replaced by
\begin{equation}
f_i(x,p)=f_{0,i}(x,p)\left[1+\frac{p^\mu p^\nu\pi_{\mu\nu}}{2(\epsilon+p)T_{\rm fo}^2}\right],
\qquad
f_{0,i}=e^{p^\mu u_\mu/T_{\rm fo}},
\label{eq:deltaf_shear}
\end{equation}
where $\epsilon+p$ is evaluated at the freeze-out energy density. For the time being, we do not include the bulk viscous correction, which is left for future work; for consistency, it is omitted in both theories.

The required shear stress tensor is obtained differently in each theory. In DNMR theory, $\pi^{\mu\nu}$ is a dynamical field, and its independent components $\pi^{xx}$, $\pi^{xy}$, and $\pi^{yy}$ are interpolated at the centroid of each hypersurface element with the same trilinear interpolation used for the fluid velocity. The remaining components follow from transversality, $u_\mu\pi^{\mu\nu}=0$, and tracelessness,
\begin{equation}
\pi^{\tau x}=\frac{u^x\pi^{xx}+u^y\pi^{xy}}{u^\tau},\quad
\pi^{\tau y}=\frac{u^x\pi^{xy}+u^y\pi^{yy}}{u^\tau},\quad
\pi^{\tau\tau}=\frac{u^x\pi^{\tau x}+u^y\pi^{\tau y}}{u^\tau},\quad
\tau^2\pi^{\eta\eta}=\pi^{\tau\tau}-\pi^{xx}-\pi^{yy}.
\label{eq:pi_components}
\end{equation}
In BDNK theory, there is no independent shear stress tensor, and the hydrodynamic variables of a general frame differ from those of the Landau frame by terms that are formally of second order on shell but can be numerically sizable. On the hypersurface, we therefore construct the full energy-momentum tensor of BDNK theory, including the first-order terms, which involve the time derivatives of the fields, available from the evolution, and their spatial derivatives, which we compute on the exported time slices. We then perform the Landau matching, $T^{\mu}{}_{\nu}u_L^\nu=-\epsilon_L u_L^\mu$, and obtain the shear stress tensor as $\pi_L^{\mu\nu}=\Delta_L^{\mu\nu\alpha\beta}T_{\alpha\beta}$, where $\Delta_L^{\mu\nu\alpha\beta}$ is the transverse traceless projector with respect to $u_L^\mu$. The Landau-frame quantities $\epsilon_L$, $u_L^\mu$, and $\pi_L^{\mu\nu}$ are then used both to construct the hypersurface and in Eq.~\eqref{eq:deltaf_shear}, so that the particlization is performed with the same physical variables in both theories.

Since the correction in Eq.~\eqref{eq:deltaf_shear} is polynomial in the momentum, the integration over the spacetime rapidity can still be carried out analytically. Writing $\xi=y_p-\eta_s$, the contraction reads
\begin{equation}
p^\mu p^\nu\pi_{\mu\nu}=m_T^2\cosh^2\!\xi\,\pi^{\tau\tau}-2m_T\cosh\xi\,P_1+P_2+m_T^2\sinh^2\!\xi\,\tau^2\pi^{\eta\eta},
\end{equation}
with $P_1=p_T(\cos\phi_p\,\pi^{\tau x}+\sin\phi_p\,\pi^{\tau y})$ and $P_2=p_T^2(\cos^2\!\phi_p\,\pi^{xx}+2\sin\phi_p\cos\phi_p\,\pi^{xy}+\sin^2\!\phi_p\,\pi^{yy})$. The viscous correction then adds to the integrand of Eq.~\eqref{eq:CooperFrye_boost} the term
\begin{align}
\frac{e^{\,p_T\left(u^x\cos\phi_p+u^y\sin\phi_p\right)/T_{\rm fo}}}{2(\epsilon+p)T_{\rm fo}^2}
\Big[&
m_T\,d\Sigma_\tau\left(m_T^2\pi^{\tau\tau}I_3-2m_TP_1I_2+P_2I_1+m_T^2\tau^2\pi^{\eta\eta}J_1\right)
\nonumber\\
&+p_T\,d\Sigma_\perp\left(m_T^2\pi^{\tau\tau}I_2-2m_TP_1I_1+P_2I_0+m_T^2\tau^2\pi^{\eta\eta}J_0\right)\Big],
\label{eq:CooperFrye_deltaf}
\end{align}
where $d\Sigma_\perp=\cos\phi_p\,d\Sigma_x+\sin\phi_p\,d\Sigma_y$, and, with $z=m_Tu^\tau/T_{\rm fo}$,
\begin{equation}
I_0=K_0,\quad I_1=K_1,\quad I_2=\tfrac12(K_0+K_2),\quad I_3=\tfrac14(3K_1+K_3),\quad
J_0=\tfrac12(K_2-K_0),\quad J_1=\tfrac14(K_3-K_1),
\end{equation}
all evaluated at $z$. These follow from $\int_0^\infty d\xi\,\cosh(n\xi)\,e^{-z\cosh\xi}=K_n(z)$. For $\pi^{\mu\nu}=0$, Eq.~\eqref{eq:CooperFrye_boost} is recovered.

\section{Phenomenology of heavy-ion collisions}
\label{sec:Phenomenology}

We perform numerical simulations of the hydrodynamic evolution of the quark--gluon plasma and compare the resulting predictions with measurements from Pb--Pb collisions at the LHC. We consider two observables measured by the ALICE Collaboration at a centre-of-mass energy of $\sqrt{s_{\mathrm{NN}}}=2.76$~TeV: the transverse-momentum spectra of identified hadrons and their elliptic flow coefficient $v_2$.

The transverse-momentum spectra of pions, kaons and protons measured by ALICE~\cite{ALICE:2013mez} in the $0$--$5\%$ and $40$--$50\%$ centrality classes are shown, together with our results, in Fig.~\ref{Transverse_momentum_figure}.
The elliptic flow coefficient $v_2$ of identified hadrons measured by ALICE~\cite{ALICE:2014wao} in the $40$--$50\%$ class is shown, together with our results, in Fig.~\ref{v2_figure}.
In all figures, each data point is represented by a box whose width corresponds to the $p_T$ bin and whose height corresponds to the total uncertainty, obtained by adding statistical and systematic uncertainties in quadrature.
The experimental data are publicly available through HEPData at \url{https://www.hepdata.net/record/ins1222333} for the spectra and at \url{https://www.hepdata.net/record/ins1297103} for the elliptic flow.

To describe these data, we generate with TRENTo an ensemble of 1000 minimum-bias events and sort it into centrality classes according to their total entropy, as described in Sec.~\ref{sec:Trento}. We use only the events of the $0$--$5\%$ and $40$--$50\%$ classes. For each class, the number of TRENTo events $N_{\rm ev}$, the mean impact parameter $\langle b\rangle$, the mean number of participants $\langle N_{\rm part}\rangle$, and the root-mean-square eccentricity $\varepsilon_2\{2\}=\sqrt{\langle\varepsilon_2^2\rangle}$ are
\begin{center}
\begin{tabular}{ccccc}
\hline\hline
Centrality & $N_{\rm ev}$ & $\langle b\rangle$ [fm] & $\langle N_{\rm part}\rangle$ & $\varepsilon_2\{2\}$ \\
\hline
$0$--$5\%$   & 50  & 2.15  & 388.0 & 0.114 \\
$40$--$50\%$ & 100 & 10.60 & 85.7  & 0.508 \\
\hline\hline
\end{tabular}
\end{center}
The TRENTo profiles are generated with a fixed random seed, 12345, so that the full ensemble can be exactly reproduced.
From each class we select the events used in the hydrodynamic evolutions. In the 0--5\% class we evolve a single event, event A (825), with $b=2.02$~fm and $\varepsilon_2=0.135$. In the 40--50\% class we evolve 10 events, chosen such that their $\varepsilon_2\{2\}$ reproduces that of the full class to within 0.2\%:
\begin{center}
\begin{tabular}{ccccccccccc}
\hline\hline
Event & 41 & 169 (B) & 189 & 192 & 199 & 305 & 345 & 550 & 620 & 655 \\
\hline
$b$ [fm] & 10.70 & 10.50 & 9.87 & 10.30 & 10.50 & 9.82 & 11.30 & 10.20 & 10.70 & 10.20 \\
$\varepsilon_2$ & 0.432 & 0.527 & 0.702 & 0.626 & 0.404 & 0.618 & 0.126 & 0.362 & 0.545 & 0.480 \\
\hline\hline
\end{tabular}
\end{center}
All spectra and elliptic-flow coefficients shown below for the 40--50\% class are averages over this ensemble. Events A and B are the events of their classes closest to the class averages of the total entropy and of the root-mean-square ellipticity and triangularity, $\varepsilon_2\{2\}$ and $\varepsilon_3\{2\}$, with each deviation normalized by the standard deviation within the class. We use them to display the real-time evolutions in Figs.~\ref{Evolution_central_1} and~\ref{Evolution_off_central_1}.

\subsection{Central collisions: radial flow}

\begin{figure}[thbp]
\centering
		{\includegraphics[width=0.49\textwidth]{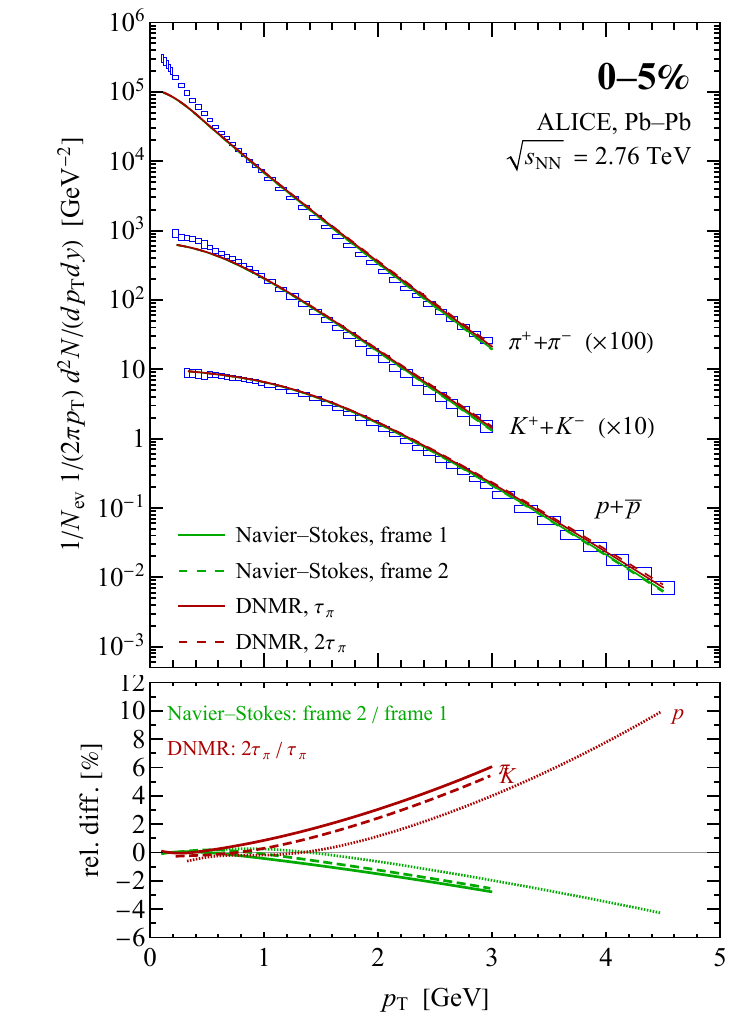}} 
		{\includegraphics[width=0.49\textwidth]{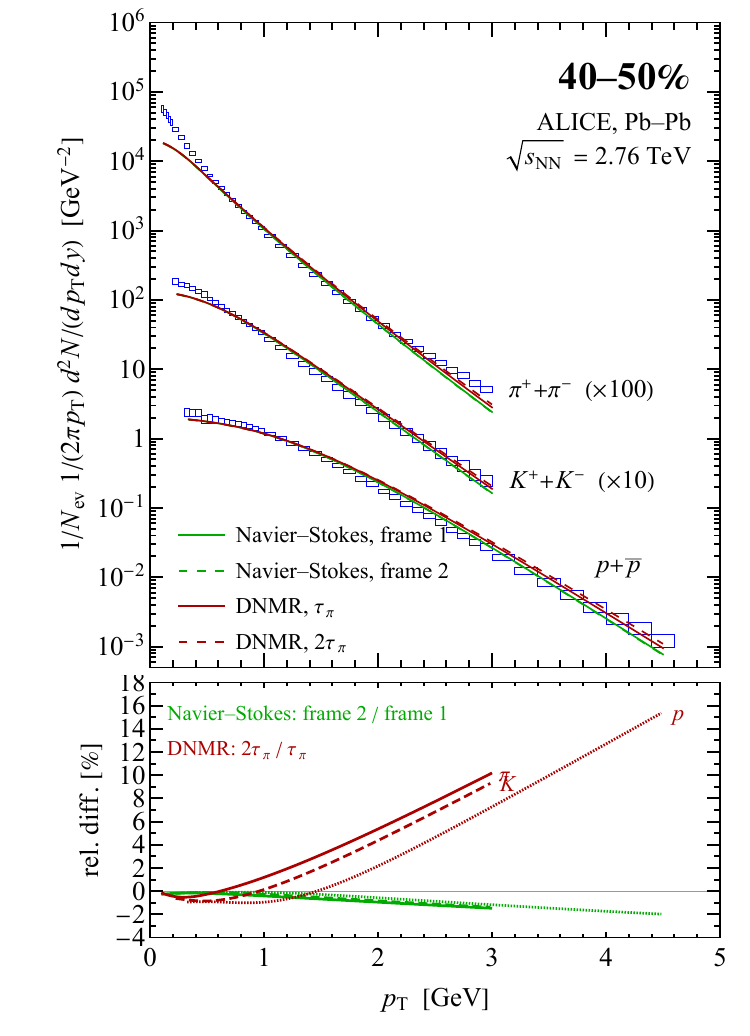}} 
\caption{Transverse-momentum spectra of pions, kaons and protons in Pb--Pb collisions at $\sqrt{s_{NN}}=2.76$~TeV in the 0--5\% (left) and 40--50\% (right) centrality classes. Upper panels: ALICE data~\cite{ALICE:2013mez} (boxes, total uncertainties) and results for relativistic Navier--Stokes (BDNK) theory in frame~1 (solid green) and frame~2 (dashed green), and for DNMR theory with $\tau_\pi$ (solid red) and $2\tau_\pi$ (dashed red), for event A in the 0--5\% class and averaged over the 10 events of the ensemble in the 40--50\% class, all with the parameters~\eqref{calib_params} and constants~\eqref{calib_constants} obtained from the 0--5\% class. The pion and kaon spectra are multiplied by 100 and 10, respectively, for display. Lower panels: relative difference, in percent, between the spectra in frame~2 and frame~1 (green) and between DNMR with $2\tau_\pi$ and with $\tau_\pi$ (red), for pions (solid), kaons (dashed) and protons (dotted).}
	\label{Transverse_momentum_figure}
\end{figure}

\textit{Calibration.} We calibrate the model on event A of the 0--5\% class, evolved with relativistic Navier--Stokes (BDNK) theory in frame~1, Eq.~\eqref{sharply_causal_frame1}, by comparing the spectra of pions, kaons and protons with the ALICE measurements in this class~\cite{ALICE:2013mez} (Fig.~\ref{Transverse_momentum_figure}, left). Exploring the parameter space, we find that the data are well described by
\begin{equation}
\tau_0=0.6~\text{fm}/c\,,\qquad T_{\rm fo}=120~\text{MeV}\,,\qquad N_s=37\,.
\label{calib_params}
\end{equation}
The constant $N_s$ sets the overall normalization of the initial entropy density. Since our approach does not include a separate chemical freeze-out or resonance decays, it does not capture the relative abundances of the different species. We therefore multiply the spectrum of each species by a constant $c_i$, which sets its overall normalization, and obtain
\begin{equation}
c_\pi=4.099\,,\qquad c_K=4.662\,,\qquad c_p=31.67\,.
\label{calib_constants}
\end{equation}
The constants $c_i$ multiply the right-hand side of Eq.~\eqref{eq:CooperFrye_boost} as written, with no additional factors, and are independent of the factors of 100 and 10 applied to the pion and kaon spectra in the figures, which are used only for display. The parameters~\eqref{calib_params} and the constants~\eqref{calib_constants} are kept fixed for all events, centrality classes and frames, so that the results in the 40--50\% class are predictions of the model.
The DNMR evolutions use the same parameters~\eqref{calib_params} and constants~\eqref{calib_constants}, obtained from the BDNK calibration, without any recalibration.

\textit{Radial flow.} With these parameters, the BDNK calculation reproduces the pion, kaon, and proton spectra over the whole measured $p_T$ range with a relative root-mean-square difference $\Delta=13.3\%$ (Fig.~\ref{Transverse_momentum_figure}, left). We define, for two spectra $N_i^{A}$ and $N_i^{B}$ of a species $i=\pi,K,p$,
\begin{equation}
\Delta_i^2=\frac{1}{L_i}\int_{I_i}\!\left(\frac{N_i^{B}}{N_i^{A}}-1\right)^{2} dp_T\,,
\qquad
\Delta^2=\frac{\sum_i L_i\,\Delta_i^2}{\sum_i L_i}\,,
\label{eq:Delta_rms}
\end{equation}
where $I_i$ is the $p_T$ range measured by ALICE and $L_i$ its length; for the data, the integral is a sum over the measured bins weighted by their widths. For each species, $\Delta_\pi=18.9\%$, $\Delta_K=12.3\%$ and $\Delta_p=8.4\%$.
The main deviation is a deficit of pions at $p_T\lesssim0.7$~GeV, which is expected since our approach does not include resonance decays, which mainly populate the low-$p_T$ region of the pion spectrum. The spectra display the characteristic signature of radial flow: the collective expansion flattens the spectra at low $p_T$, more strongly for heavier hadrons, an effect well reproduced by the hydrodynamic evolution. To quantify the radial flow, we compute the mean transverse velocity on the freeze-out hypersurface, weighted by the particle flux $u^\mu d\Sigma_\mu$. We obtain $\langle\beta_T\rangle=0.678$, consistent with the value $0.651\pm0.020$ extracted by ALICE from a combined blast-wave fit to the pion, kaon, and proton spectra~\cite{ALICE:2013mez}. 
The DNMR evolutions, with the same calibration, produce spectra that differ from the BDNK ones by $\Delta=5.16\%$, with $\langle\beta_T\rangle=0.682$, and describe the data with $\Delta=15.5\%$. Relativistic Navier--Stokes theory thus provides a description of the spectra comparable to that of the standard second-order approach.

\begin{figure}[thbp]
	\centering
	{\includegraphics[width=0.99\textwidth]{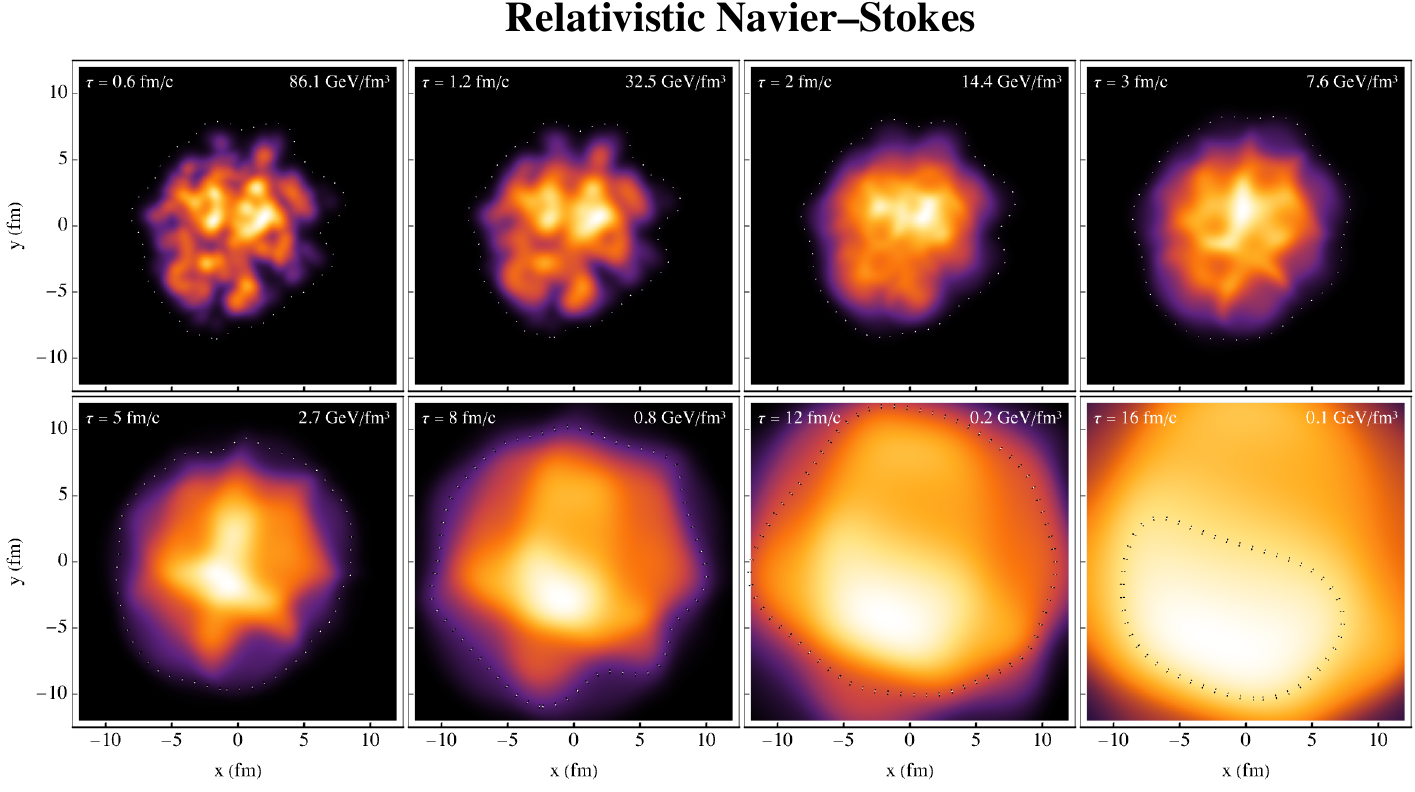}} 
	{\includegraphics[width=0.99\textwidth]{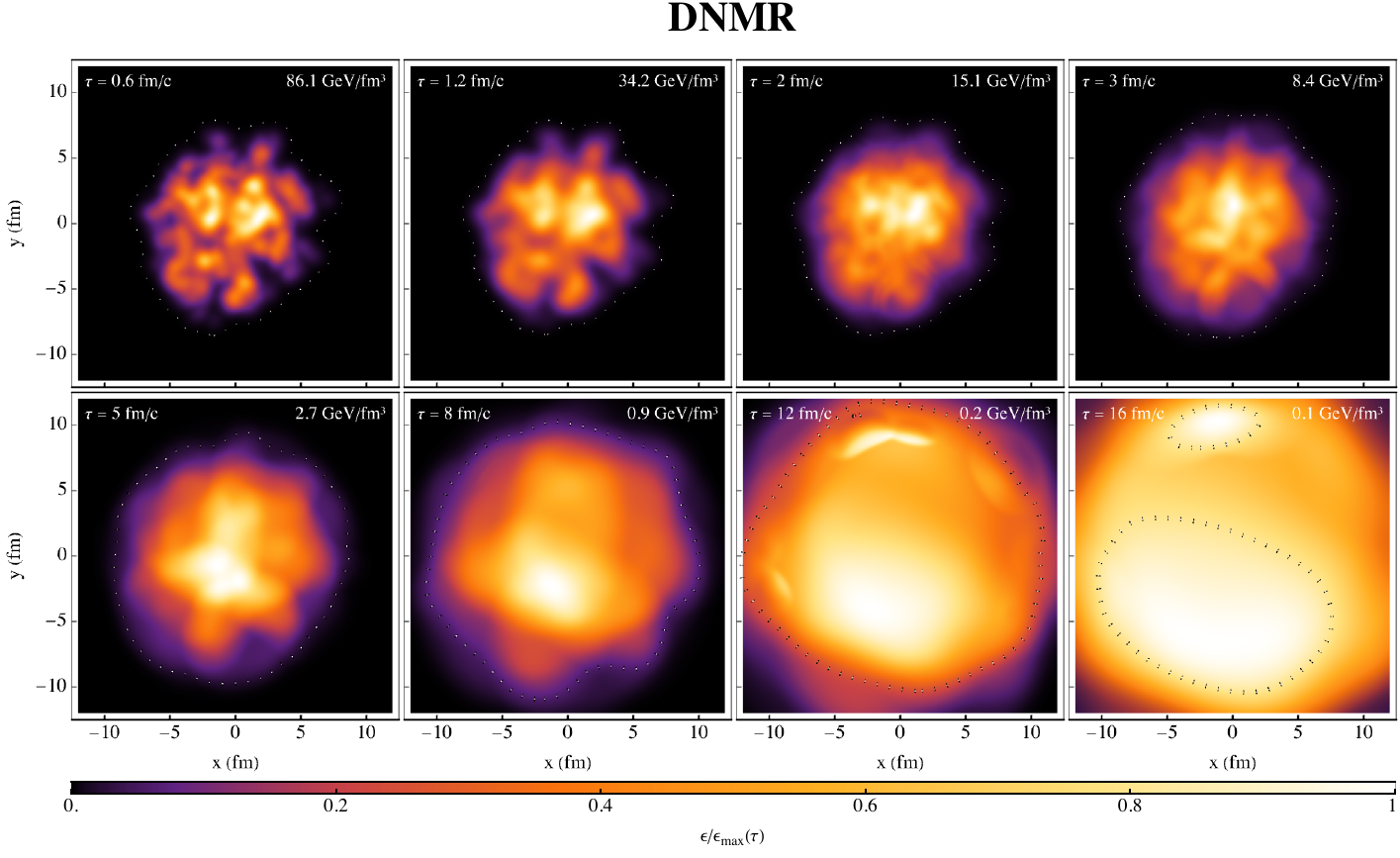}} 
\caption{Evolution of event A in the transverse plane obtained with relativistic Navier--Stokes (BDNK) theory in frame~1 (top) and with DNMR theory with relaxation time $\tau_{\pi}$ (bottom), with the same initial profile, equation of state, shear and bulk viscosities and calibration~\eqref{calib_params}. Each panel shows the energy density normalized to its maximum at that proper time, $\epsilon/\epsilon_{\rm max}(\tau)$, at $\tau=0.6,\,1.2,\,2,\,3,\,5,\,8,\,12$ and $16$~fm/$c$; the value of $\epsilon_{\rm max}(\tau)$ is given in the upper-right corner of each panel. The dotted line indicates freeze-out. The first snapshot, at $\tau=\tau_0$, is identical in both rows and shows the initial TRENTo profile of event A.}
\label{Evolution_central_1}
\end{figure}

\textit{Evolution of event A.} To illustrate the underlying dynamics, we now show the real-time evolution of event A, Fig.~\ref{Evolution_central_1}, obtained with BDNK theory in frame~1 (top) and with DNMR theory (bottom), with the same initial profile, equation of state, shear and bulk viscosities, calibration and freeze-out temperature. Each snapshot displays the energy density in the transverse plane normalized to its maximum at that proper time, $\epsilon/\epsilon_{\rm max}(\tau)$, from the initial TRENTo profile at $\tau_0=0.6$~fm/$c$ to $\tau=16$~fm/$c$, close to the end of the freeze-out, which is completed at $\tau\simeq\mathrm{18.3}$~fm/$c$. The initially lumpy profile is smoothed out as the system expands, and the fireball develops the nearly isotropic radial flow characteristic of central collisions. The two theories produce very similar evolutions, consistent with the fact that the system lies within the regime of validity of the effective theory (Sec.~\ref{sec:eft}); the DNMR evolution, however, violates the nonlinear causality conditions in parts of the fireball, as discussed in Sec.~\ref{sec:causality}.

\textit{Back to Landau frame.} All the results presented in this work, including the evolution in Fig.~\ref{Evolution_central_1}, are obtained after mapping the hydrodynamic fields of the BDNK frame back to the Landau frame,
\begin{equation}
\epsilon_L=\epsilon+\mathcal{A}\,,\qquad u^\mu_L=u^\mu+\frac{\mathcal{Q}^\mu}{\epsilon+p}\,.
\label{Landau_matching}
\end{equation}
In type-II frames, $\mathcal{A}$ and $\mathcal{Q}^\mu$ are formally of second order on shell, so the evolved $\epsilon$ and $u^\mu$ are already close to their Landau-frame values. Strictly speaking, however, the prediction of the theory for the physical fields is given by Eq.~\eqref{Landau_matching}, and this matching also makes the results more robust: for a representative event of the 40--50\% class, the difference between the spectra obtained in frames~1 and~2 decreases from about $6\%$ to below $1\%$ for $p_T\leq 2$~GeV. This is in line with Ref.~\cite{Bea:2023rru}, where criterion~C, which accounts for the change of frame, was found to be more robust than criterion~B.

\subsection{Off-central collisions: radial and elliptic flow}

We now turn to the 40--50\% class, for which we evolve the 10 events of the ensemble described above with both theories, using the parameters~\eqref{calib_params} and constants~\eqref{calib_constants} obtained from the 0--5\% class, without any further adjustment. All the results in this class are therefore genuine predictions of the model.

\textit{Radial flow.} The right panel of Fig.~\ref{Transverse_momentum_figure} compares the event-averaged spectra of pions, kaons and protons with the ALICE data. Since the parameters~\eqref{calib_params} and the constants~\eqref{calib_constants} are fixed in the 0--5\% class, this comparison tests both the shape of the spectra, set by the radial flow developed in a smaller system, and their absolute normalization, set by the centrality dependence of the multiplicity. BDNK theory reproduces the data with $\Delta=18.8\%$, Eq.~\eqref{eq:Delta_rms}, with $\Delta_\pi=23.8\%$, $\Delta_K=14.6\%$ and $\Delta_p=17.3\%$. The kaon and proton spectra are well described from their lowest measured $p_T$ up to $p_T\simeq 2.5$ and $4.5$~GeV, respectively, and the pion spectrum for $0.5\lesssim p_T\lesssim 2$~GeV. As in the central class, the calculation underestimates the pion yield at low $p_T$, where resonance decays, not included in our approach, dominate, and to a lesser extent the lowest-$p_T$ kaons and protons. At $p_T\gtrsim2$~GeV, the calculated pion spectrum falls below the data, as expected from the increasing contribution of non-thermal particles from hard processes. The mean transverse velocity on the freeze-out hypersurface, averaged over the ensemble, is $\langle\beta_T\rangle=0.635$. It is smaller than in the central class, as expected for a smaller and shorter-lived system, and somewhat larger than the value $0.574\pm0.016$ extracted by ALICE from a blast-wave fit in this class~\cite{ALICE:2013mez}, a model-dependent estimate that is not directly equivalent to our flux-weighted average. With the same calibration, the DNMR spectra differ from the BDNK ones by $\Delta=10.5\%$, with $\langle\beta_T\rangle=0.644$, and describe the data with $\Delta=19.2\%$.

\begin{figure}[thbp]
	\centering
		{\includegraphics[width=0.99\textwidth]{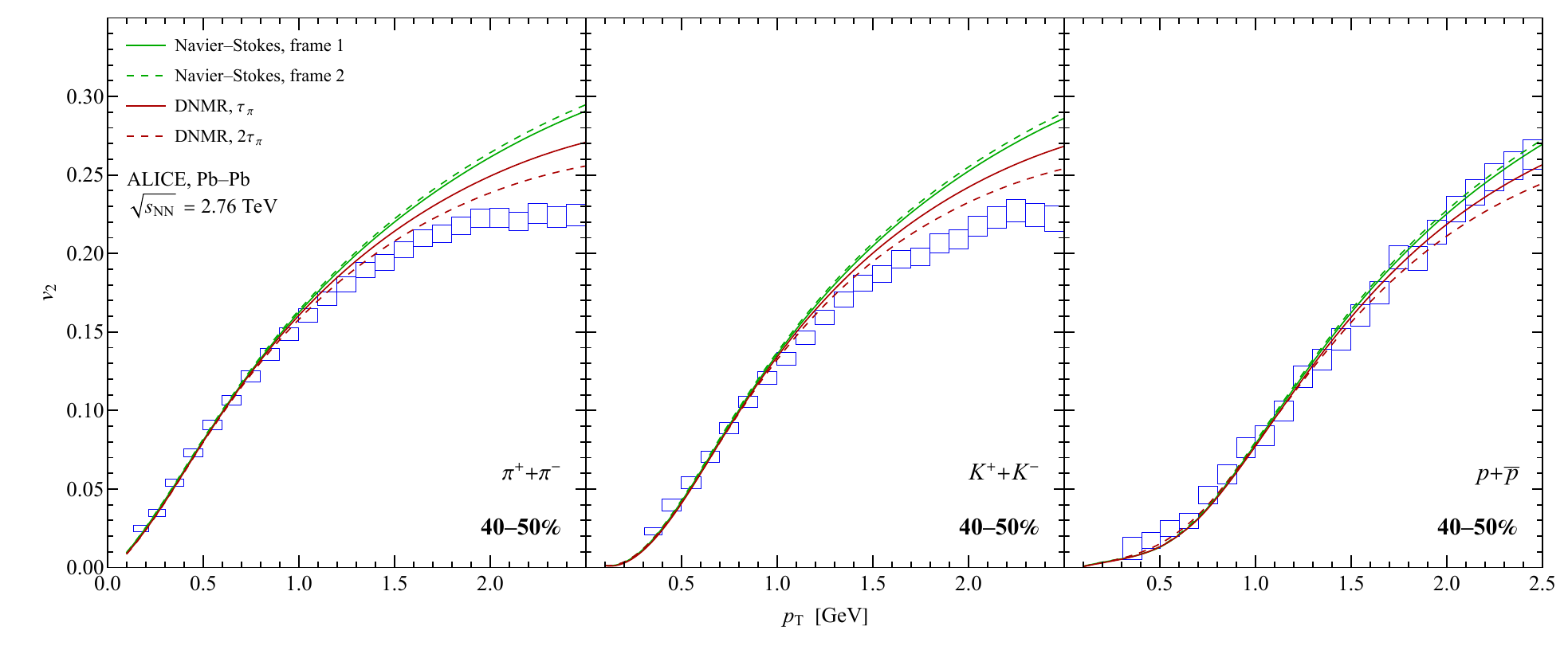}} 
\caption{Elliptic flow $v_2\{\mathrm{SP}\}(p_T)$ of pions (left), kaons (center) and protons (right) in Pb--Pb collisions at $\sqrt{s_{NN}}=2.76$~TeV in the 40--50\% class. Boxes: ALICE data obtained with the scalar-product method~\cite{ALICE:2014wao}, with total uncertainties. Lines: scalar-product elliptic flow over the 10-event ensemble, Eq.~\eqref{eq:v2SP}, for relativistic Navier--Stokes (BDNK) theory in frames~1 (solid green) and~2 (dashed green) and for DNMR theory with $\tau_\pi$ (solid red) and $2\tau_\pi$ (dashed red); each line averages 10 independent hydrodynamic evolutions, 40 in total. All calculations use the parameters~\eqref{calib_params} and constants~\eqref{calib_constants} obtained from the 0--5\% class and include the shear viscous correction to the distribution function, Eq.~\eqref{eq:deltaf_shear}.}
\label{v2_figure}
\end{figure}

\begin{figure}[thbp]
\centering
		{\includegraphics[width=0.99\textwidth]{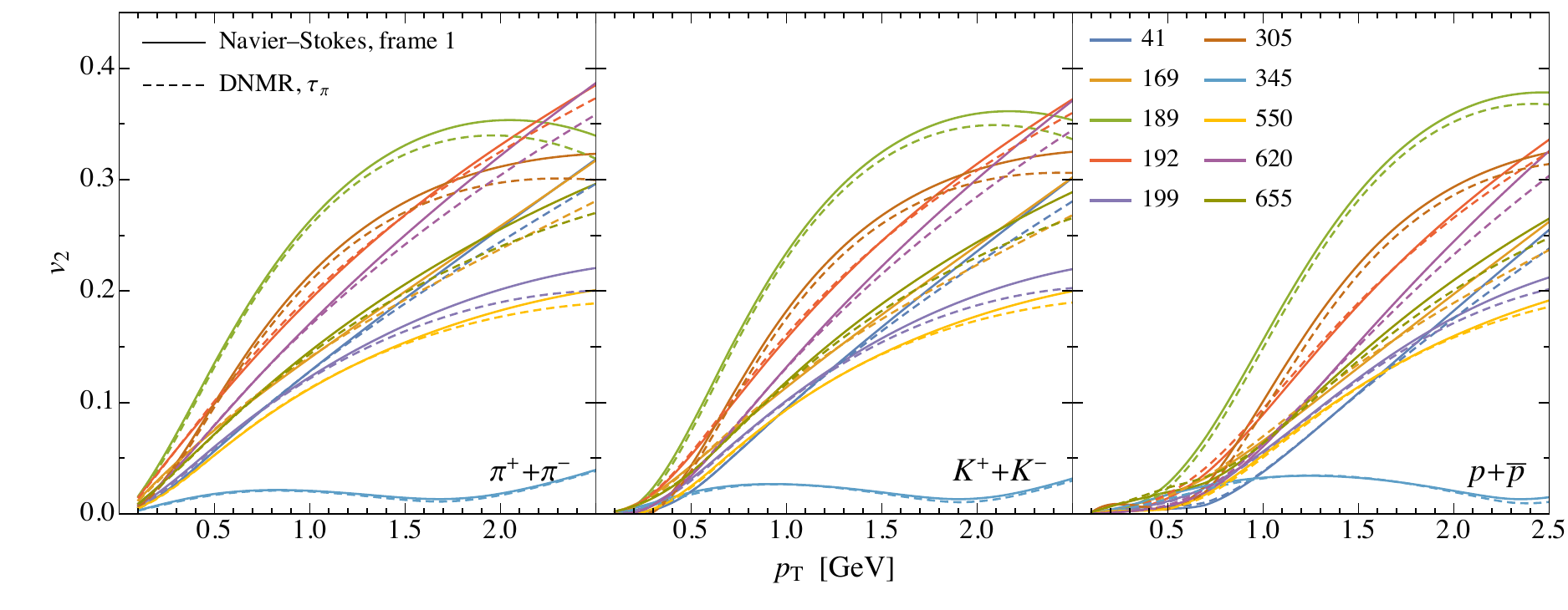}} 
\caption{Elliptic flow $v_2(p_T)$ of pions (left), kaons (center) and protons (right) for each of the 10 events of the 40--50\% ensemble, distinguished by color, obtained with relativistic Navier--Stokes (BDNK) theory in frame~1 (solid) and with DNMR theory with $\tau_\pi$ (dashed), both including the shear viscous correction to the distribution function, Eq.~\eqref{eq:deltaf_shear}. Event 345, with the smallest eccentricity, has $v_2\lesssim0.04$.}
\label{v2_events_regulators}
\end{figure}

\textit{Elliptic flow.} Figure~\ref{v2_figure} compares the elliptic flow $v_2\{\mathrm{SP}\}(p_T)$ of pions, kaons and protons, Eq.~\eqref{eq:v2SP}, with the ALICE measurements obtained with the same method~\cite{ALICE:2014wao}. For this observable, and only for it, we include the shear viscous correction to the distribution function, Eq.~\eqref{eq:deltaf_shear}, which reduces $v_2$ at large $p_T$. BDNK theory describes the data with $\Delta^{v_2}=14.2\%$ ($\Delta^{v_2}_\pi=16.6\%$, $\Delta^{v_2}_K=16.9\%$ and $\Delta^{v_2}_p=3.8\%$). Since $v_2$ vanishes at low $p_T$, we replace the relative difference used for the spectra by the relative $L^2$ difference
\begin{equation}
\left(\Delta_i^{v_2}\right)^2=\frac{\int_{I_i}\big(v_{2,i}^{B}-v_{2,i}^{A}\big)^2 dp_T}{\int_{I_i}\big(v_{2,i}^{A}\big)^2 dp_T}\,,
\qquad
\left(\Delta^{v_2}\right)^2=\frac{\sum_i\int_{I_i}\big(v_{2,i}^{B}-v_{2,i}^{A}\big)^2 dp_T}{\sum_i\int_{I_i}\big(v_{2,i}^{A}\big)^2 dp_T}\,,
\label{eq:Delta_v2}
\end{equation}
where $I_i$ extends from the lowest $p_T$ measured by ALICE to $2.5$~GeV, the upper limit of the figure; for the data, the integrals become sums over the measured bins weighted by their widths.
BDNK theory reproduces the magnitude of $v_2$ and its mass ordering, with lighter hadrons exhibiting a larger $v_2$ at a given $p_T$, a characteristic signature of the interplay between elliptic and radial flow. For protons, the agreement with the data is good over the whole range. For pions and kaons, the agreement is good up to $p_T\simeq1$~GeV, while at larger $p_T$ the calculation overestimates the data, by about 18\% at $p_T\simeq2$~GeV. This is expected from ingredients not included in our approach, such as hadronic rescattering, resonance decays and non-thermal particles from hard processes, which reduce $v_2$ in this range. 
With the same calibration, the DNMR evolutions differ from the BDNK ones by $\Delta^{v_2}=3.97\%$ and describe the data with $\Delta^{v_2}=10.3\%$. Their smaller $v_2$ at large $p_T$, closer to the data, depends on the value of $\tau_\pi$, as shown in Sec.~\ref{sec:sensitivity}, and should therefore not be interpreted as a better description. 
Within the setup considered here, both theories thus provide a description of the data of comparable quality.
Finally, Fig.~\ref{v2_events_regulators} shows the elliptic flow of the individual events. It exhibits a large event-by-event spread, driven by the fluctuations of the initial eccentricity, which both theories follow closely.

\begin{figure}[thbp]
	\centering
	{\includegraphics[width=0.99\textwidth]{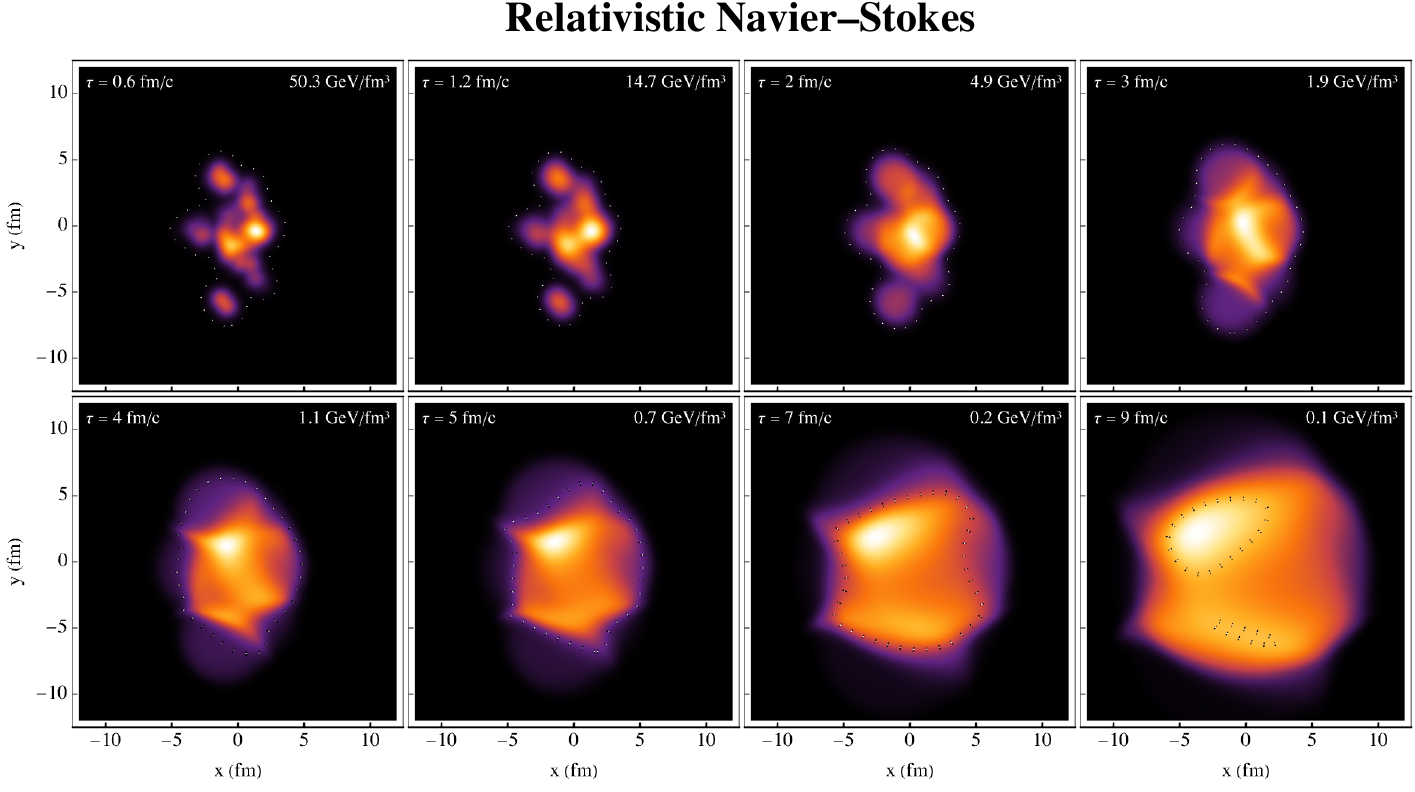}} 
	{\includegraphics[width=0.99\textwidth]{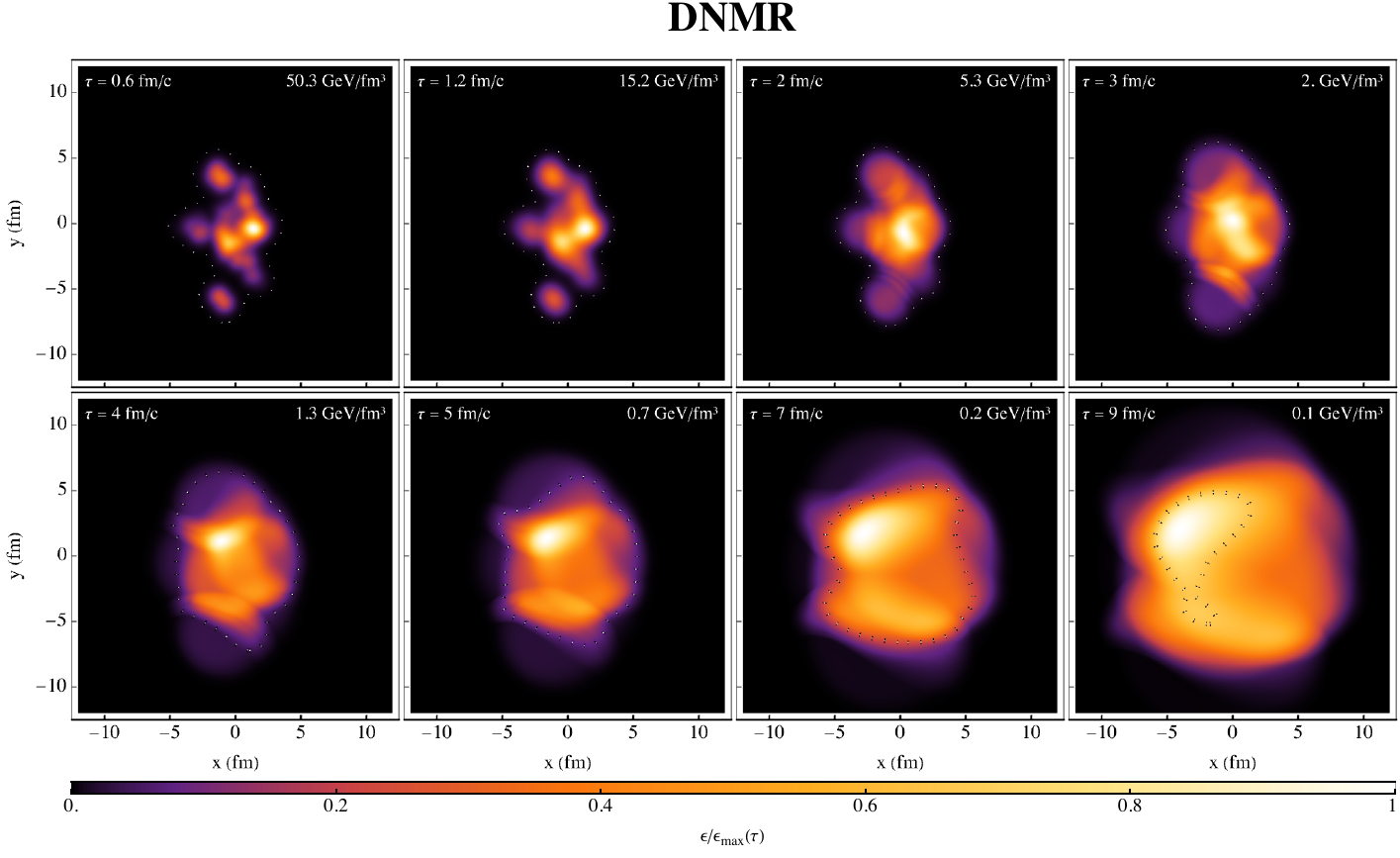}} 
	\caption{Evolution of event B, in the 40--50\% class, in the transverse plane, obtained with relativistic Navier--Stokes (BDNK) theory in frame~1 (top) and with DNMR theory with $\tau_\pi$ (bottom), with identical initial data, equation of state, transport coefficients and parameters~\eqref{calib_params}. Each snapshot shows the energy density normalized to its maximum at that proper time, $\epsilon/\epsilon_{\rm max}(\tau)$; the time $\tau$ is indicated in the upper-left corner and $\epsilon_{\rm max}(\tau)$ in the upper-right corner. The dotted line marks the freeze-out surface. The numerical grid, $\pm 17.5$~fm, is larger than the region shown.}
	\label{Evolution_off_central_1}
\end{figure}

\textit{Evolution of event B.} Figure~\ref{Evolution_off_central_1} shows the evolution of event B in the transverse plane, with BDNK theory in frame~1 (top) and DNMR theory with $\tau_\pi$ (bottom). The initial profile has the characteristic almond shape of off-central collisions, here elongated along $y$. The larger pressure gradients along $x$ drive a faster expansion in that direction, which converts the initial spatial anisotropy into the momentum anisotropy measured by $v_2$. As in the central case, both theories produce very similar evolutions.

\textit{Grid convergence.} To verify that our results are converged with respect to the spatial resolution, we repeated all the evolutions on finer grids, increasing the resolution from $400\times400$ to $500\times500$ points in the 0--5\% class and from $300\times300$ to $400\times400$ points in the 40--50\% class. Details are given in Appendix~\ref{sec:AppendixA}.

\subsection{Sensitivity to the regulators}
\label{sec:sensitivity}

In this subsection we show that the observables depend on the regulator of DNMR theory more strongly than on that of BDNK theory. Doubling the regulators of each theory changes the identified-particle spectra and elliptic flow by about 2\% or less in BDNK theory and by 3.5--6\% in DNMR theory. The ratio between both variations is 2.2 for the spectra in the 0--5\% class and increases to 6.5 in the 40--50\% class, where it is 3.3 for the elliptic flow. This increase suggests that the stronger dependence of DNMR theory on its regulator becomes more pronounced in smaller systems. We also show that reducing $\tau_\pi$ brings the spectra of DNMR theory closer to those of relativistic Navier--Stokes theory: in the 0--5\% class, their difference decreases from 12\% at $3\tau_\pi$ to 3\% at $\tau_\pi/2$. We discuss each observable in detail below.

\textit{Radial flow.} To quantify the sensitivity of the spectra to the regulators, we use the relative root-mean-square differences $\Delta_i$ and $\Delta$ of Eq.~\eqref{eq:Delta_rms}, over the $p_T$ ranges measured by ALICE, namely $[0.1,3]$, $[0.2,3]$ and $[0.3,4.5]$~GeV for pions, kaons and protons, respectively. The table below lists $\Delta$ and $\Delta_i$ for a change of the frame in BDNK theory and of $\tau_\pi$ in DNMR theory, together with their ratio.

\begin{center}
\begin{tabular}{lc@{\hspace{2em}}ccc}
\hline\hline
$0$--$5\%$ & $\Delta$ [\%] & $\Delta_\pi$ [\%] & $\Delta_K$ [\%] & $\Delta_p$ [\%] \\
\hline
BDNK: frame 2 vs frame 1 & \textbf{1.7} & 1.4 & 1.2 & 2.0 \\
DNMR: $2\tau_\pi$ vs $\tau_\pi$ & \textbf{3.6} & 2.9 & 2.5 & 4.4 \\
\hline
Ratio DNMR / BDNK & \textbf{2.2} & 2.1 & 2.1 & 2.2 \\
\hline\hline
$40$--$50\%$ & $\Delta$ [\%] & $\Delta_\pi$ [\%] & $\Delta_K$ [\%] & $\Delta_p$ [\%] \\
\hline
BDNK: frame 2 vs frame 1 & \textbf{0.88} & 0.80 & 0.72 & 1.0 \\
DNMR: $2\tau_\pi$ vs $\tau_\pi$ & \textbf{5.7} & 4.8 & 4.3 & 7.0 \\
\hline
Ratio DNMR / BDNK & \textbf{6.5} & 6.0 & 5.9 & 6.8 \\
\hline\hline
\end{tabular}
\end{center}

In the 0--5\% class, doubling $\tau_\pi$ in DNMR theory changes the spectra by about twice as much as changing the frame in BDNK theory, $\Delta=3.6\%$ versus $1.7\%$. In the 40--50\% class this ratio increases to 6.5, with $\Delta=5.7\%$ versus $0.88\%$. The sensitivity of DNMR theory to its regulator relative to that of BDNK theory therefore grows as the size of the system decreases.  This is directly visible in the lower panels of Fig.~\ref{Transverse_momentum_figure}, where the relative differences produced by doubling $\tau_\pi$ in DNMR theory are about twice as large as those produced by changing the frame in BDNK theory in the 0--5\% class, and about six times as large in the 40--50\% class. The ratios obtained for each species separately are consistent with the global ones.

In the 40--50\% class, the same comparison performed event by event gives ratios between 4.5 and 20, with mean $7.4\pm4.4$, so that the increase with respect to the 0--5\% class is present in every event of the ensemble and is not an effect of the averaging.

To determine whether DNMR theory approaches relativistic Navier--Stokes theory as its regulator is reduced, we perform evolutions in addition to those described so far. In the 0--5\% class, we evolve the event with DNMR theory for $3\tau_\pi$ and $\tau_\pi/2$, besides $\tau_\pi$ and $2\tau_\pi$. In the 40--50\% class, we evolve each of the 10 events of the ensemble with $\tau_\pi/2$, which amounts to 10 additional evolutions. For each value of the regulator, we compute the global difference $\Delta$, Eq.~\eqref{eq:Delta_rms}, between the resulting spectra and those of BDNK theory in frame 1 and in frame 2. The results are listed in the table below.

\begin{center}
\begin{tabular}{lcc}
\hline\hline
$0$--$5\%$ & $\Delta$ vs frame 1 [\%] & $\Delta$ vs frame 2 [\%] \\
\hline
DNMR, $3\tau_\pi$ & 12.3 & 14.3 \\
DNMR, $2\tau_\pi$ & 8.9 & 10.8 \\
DNMR, $\tau_\pi$ & 5.2 & 6.9 \\
DNMR, $\tau_\pi/2$ & 3.2 & 4.9 \\
\hline\hline
$40$--$50\%$ & $\Delta$ vs frame 1 [\%] & $\Delta$ vs frame 2 [\%] \\
\hline
DNMR, $2\tau_\pi$ & 17.2 & 18.3 \\
DNMR, $\tau_\pi$ & 10.6 & 11.6 \\
DNMR, $\tau_\pi/2$ & 6.2 & 7.2 \\
\hline\hline
\end{tabular}
\end{center}

In both centrality classes and for both frames, the difference between DNMR and BDNK theories decreases monotonically as $\tau_\pi$ is reduced. In the 0--5\% class it falls from $12.3\%$ at $3\tau_\pi$ to $3.2\%$ at $\tau_\pi/2$ with respect to frame 1, and in the 40--50\% class from $17.2\%$ at $2\tau_\pi$ to $6.2\%$ at $\tau_\pi/2$. At $\tau_\pi/2$ the remaining difference is about twice the one between the two frames of BDNK theory in the 0--5\% class, and about seven times in the 40--50\% class. Reducing the regulator therefore brings DNMR theory into the regime in which it reproduces relativistic Navier--Stokes theory, as expected from its interpretation as an effective field theory. This would suggest reducing $\tau_\pi$ as the natural way to bring the predictions of DNMR theory closer to those of first-order hydrodynamics. As we show in Sec.~\ref{sec:causality}, however, reducing $\tau_\pi$ enlarges the regions of the fireball in which DNMR theory violates causality, so that this route is not available.

\textit{Elliptic flow.} For the elliptic flow we use the relative $L^2$ differences $\Delta_i^{v_2}$ and $\Delta^{v_2}$ of Eq.~\eqref{eq:Delta_v2}, from the lowest $p_T$ measured by ALICE to 2.5~GeV. The table below lists these differences in the 40--50\% class for a change of the frame in BDNK theory and of $\tau_\pi$ in DNMR theory, together with their ratio.

\begin{center}
\begin{tabular}{lc@{\hspace{2em}}ccc}
\hline\hline
$40$--$50\%$ & $\Delta^{v_2}$ [\%] & $\Delta^{v_2}_\pi$ [\%] & $\Delta^{v_2}_K$ [\%] & $\Delta^{v_2}_p$ [\%] \\
\hline
BDNK: frame 2 vs frame 1 & \textbf{1.1} & 1.1 & 1.1 & 1.1 \\
DNMR: $2\tau_\pi$ vs $\tau_\pi$ & \textbf{3.7} & 3.8 & 3.7 & 3.5 \\
\hline
Ratio DNMR / BDNK & \textbf{3.3} & 3.5 & 3.4 & 3.1 \\
\hline\hline
\end{tabular}
\end{center}

Doubling $\tau_\pi$ in DNMR theory changes the elliptic flow by about 3.3 times more than changing the frame in BDNK theory, $\Delta^{v_2}=3.7\%$ versus $1.1\%$, and the ratios obtained for each species are consistent with the global one. The same comparison performed event by event gives a mean ratio of $3.5\pm1.5$, so that this result is not an effect of the averaging over the ensemble. As for the spectra, the predictions of DNMR theory are thus considerably more sensitive to its regulator than those of BDNK theory to the choice of frame.
Without the viscous correction $\delta f$ to the distribution function, the differences are smaller, $\Delta^{v_2}=0.6\%$ for BDNK theory and $1.3\%$ for DNMR theory, and their ratio decreases to 2.2, so that a substantial part of the sensitivity of the elliptic flow to the regulators enters through $\delta f$.

We perform the same analysis for the elliptic flow in the 40--50\% class, using the evolutions with $2\tau_\pi$, $\tau_\pi$ and $\tau_\pi/2$ described above. The table below lists the global difference $\Delta^{v_2}$, Eq.~\eqref{eq:Delta_v2}, between the elliptic flow obtained with DNMR theory and that of BDNK theory in frame 1 and in frame 2.

\begin{center}
\begin{tabular}{lcc}
\hline\hline
$40$--$50\%$ & $\Delta^{v_2}$ vs frame 1 [\%] & $\Delta^{v_2}$ vs frame 2 [\%] \\
\hline
DNMR, $2\tau_\pi$ & 7.5 & 8.5 \\
DNMR, $\tau_\pi$ & 4.0 & 5.0 \\
DNMR, $\tau_\pi/2$ & 2.4 & 3.5 \\
\hline\hline
\end{tabular}
\end{center}

Reducing the regulator from $2\tau_\pi$ to $\tau_\pi$ halves the difference with respect to both frames, and reducing it further to $\tau_\pi/2$ decreases it again, to 2.4\% with respect to frame 1. As for the spectra, the elliptic flow of DNMR theory therefore approaches that of relativistic Navier--Stokes theory monotonically as $\tau_\pi$ is reduced.

Finally, we note that, while in BDNK theory all the regulators are doubled when changing from frame 1 to frame 2, in DNMR theory we double only the shear relaxation time $\tau_\pi$, leaving the bulk relaxation time $\tau_\Pi$ unchanged. Doubling $\tau_\Pi$ as well would possibly increase the differences found for DNMR theory; we leave this analysis for future work.

\textit{Frame robustness.} The results above constitute a direct test of the frame robustness of relativistic Navier--Stokes theory, namely of the independence of its physical predictions on the choice of hydrodynamic frame within the accuracy of the gradient expansion. Changing from frame 1 to frame 2 doubles all the regulators of BDNK theory, which modifies the evolution only at second order in gradients. We have performed this test for the event of the 0--5\% class and for each of the 10 events of the 40--50\% class, that is, for 11 initial geometries, i.e., 22 BDNK evolutions. In both centrality classes the observables are essentially insensitive to the frame: the identified-particle spectra change by $\Delta=1.7\%$ in the 0--5\% class and by $\Delta=0.88\%$ in the 40--50\% class, with no species exceeding 2.0\%, and the elliptic flow changes by $\Delta^{v_2}=1.1\%$, or $0.6\%$ without $\delta f$. These variations are between 2 and 7 times smaller than those obtained by doubling $\tau_\pi$ in DNMR theory. The predictions of BDNK theory are therefore frame robust in both centrality classes, which is consistent with the evolutions lying in the regime in which the gradient expansion is under control.

\subsection{Validity of the gradient expansion}
\label{sec:eft}

We now perform an effective field theory analysis to assess the validity of the gradient expansion of the solutions. We start by comparing the size of the dissipative terms to the ideal ones. To this end, we split the stress tensor into its ideal and dissipative parts, $T^{\mu\nu}=T^{\mu\nu}_{\rm ideal}+\Delta T^{\mu\nu}$, where $T^{\mu\nu}_{\rm ideal}=(\epsilon+p)u^\mu u^\nu+p\,g^{\mu\nu}$, and use the ratio
\begin{equation}
\mathcal{R}(\tau)=\frac{\displaystyle\int_{T>T_{\rm fo}} d^2x_\perp\,\sqrt{\Delta T_{\mu\nu}\,\Delta T^{\mu\nu}}}{\displaystyle\int_{T>T_{\rm fo}} d^2x_\perp\,\sqrt{T^{\rm ideal}_{\mu\nu}\,T_{\rm ideal}^{\mu\nu}}}\,,
\label{eq:R_ratio}
\end{equation}
where the integrals extend over the region of the transverse plane with $T>T_{\rm fo}$, and $\sqrt{T^{\rm ideal}_{\mu\nu}T_{\rm ideal}^{\mu\nu}}=\sqrt{\epsilon^2+3p^2}$. In BDNK theory, we take $\Delta T^{\mu\nu}$ to contain only the shear and bulk terms, $\Delta T^{\mu\nu}=-\eta\sigma^{\mu\nu}-\zeta\theta\Delta^{\mu\nu}$, without the frame-dependent terms $\mathcal A$ and $\mathcal Q^\mu$. In DNMR theory we consider two choices: the evolved dissipative stress, $\Delta T^{\mu\nu}=\pi^{\mu\nu}+\Pi\Delta^{\mu\nu}$, and its first-order (Navier--Stokes) value evaluated on the same solution, $\Delta T^{\mu\nu}=-\eta\sigma^{\mu\nu}-\zeta\theta\Delta^{\mu\nu}$; their difference measures the size of the second-order terms. Both integrands are Lorentz scalars, so the comparison is covariant at each point; the integration over surfaces of constant $\tau$, however, introduces a dependence on this choice of slicing, which is the natural one for the boost-invariant evolution.

\begin{figure}[thbp]
	\centering
	{\includegraphics[width=0.49\textwidth]{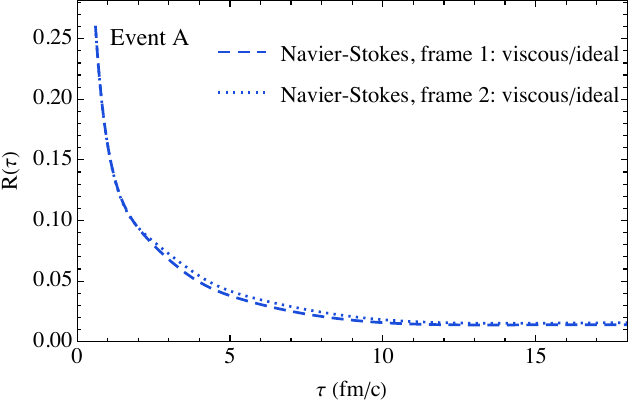}} 
	{\includegraphics[width=0.49\textwidth]{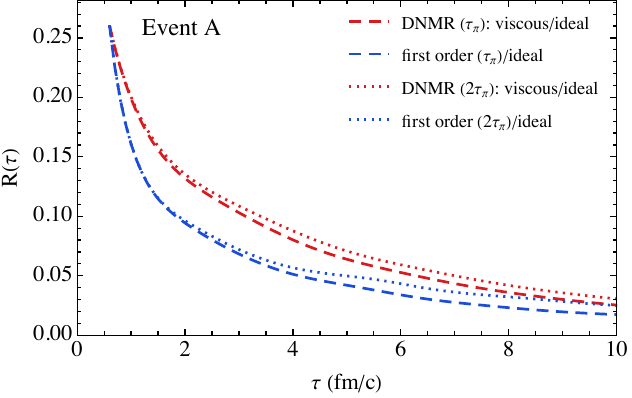}} 
	{\includegraphics[width=0.49\textwidth]{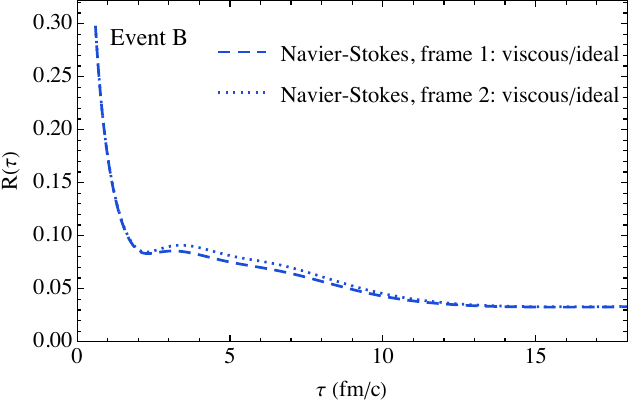}} 
	{\includegraphics[width=0.49\textwidth]{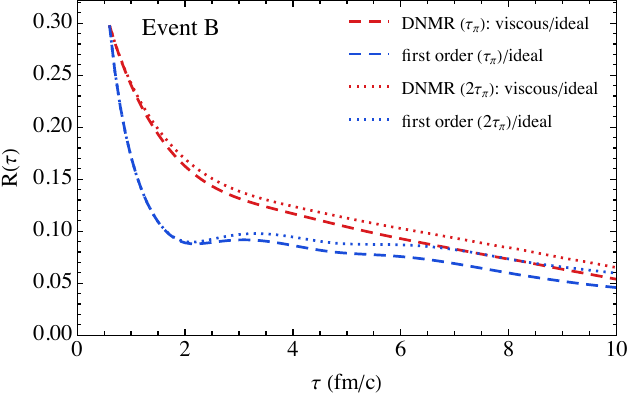}} 
\caption{Size of the viscous corrections and of the second-order terms during the evolution of event A (top) and event B (bottom). The ratio $\mathcal R(\tau)$, Eq.~\eqref{eq:R_ratio}, measures the magnitude of the viscous part of the energy--momentum tensor relative to the ideal part, integrated over the region with $T>T_{\rm fo}$. Left: relativistic Navier--Stokes (BDNK) theory in frame~1 (dashed) and frame~2 (dotted). Right: DNMR theory, comparing the full viscous stress (red) with its first-order value evaluated on the same DNMR solution (blue), for $\tau_\pi$ (dashed) and $2\tau_\pi$ (dotted).}
	\label{EFT_analysis}
\end{figure}

For the relativistic Navier--Stokes (BDNK) evolution of event A in frame 1, we find $\mathcal R=26\%$ at $\tau=\tau_0$, decreasing to $9.4\%$ at $\tau=2$~fm/$c$ and $3.8\%$ at $\tau=5$~fm/$c$. For that of event B, $\mathcal R=30\%$ at $\tau=\tau_0$, decreasing to $8.6\%$ at $\tau=2$~fm/$c$ and $4.3\%$ at $\tau=10$~fm/$c$. Dissipative corrections are therefore sizable at early times, where gradients are largest, but decrease rapidly as the system expands, indicating that the evolution remains within the regime of validity of the effective theory. As shown in Sec.~\ref{sec:sensitivity}, changing from frame 1 to frame 2, which differ by higher-order terms, modifies the observables only slightly. Consistently, the ratio $\mathcal R$ remains close in both frames for both events (Fig.~\ref{EFT_analysis}, left), which confirms that the evolution itself is frame robust.

For DNMR theory, the right panels of Fig.~\ref{EFT_analysis} compare two ratios. The first-order stress evaluated on the DNMR solution (blue) remains within about 10\% of the BDNK result at all times for both events, so that at the level of first-order quantities the DNMR and BDNK evolutions are very similar, consistent with the small differences found in the observables. The full viscous stress evolved by DNMR theory (red), which is the physically relevant quantity, is however considerably larger. For $\tau_\pi$, it gives $\mathcal R=13\%$ at $\tau=2$~fm/$c$ and $6.4\%$ at $\tau=5$~fm/$c$ in event A, and $16\%$ and $10\%$ in event B, compared with $9.4\%$, $4.2\%$, $8.9\%$ and $7.9\%$ for the first-order stress. Since both ratios are evaluated on the same solution, their difference measures the size of the second-order terms, which reach about $50\%$ of the first-order ones in event A and $80\%$ in event B. In event B, this excess is largest at $\tau\simeq2$~fm/$c$ and decreases afterwards, to $18\%$ at $\tau=10$~fm/$c$, while in event A it remains at $40$--$52\%$ between 2 and 10~fm/$c$.
Despite this excess, the first-order stress remains close to the BDNK one because it depends only on $\epsilon$ and $u^\mu$, which the dissipative fields affect only indirectly, through the momentum equation, so that the larger $\pi^{\mu\nu}$ modifies the velocity field only gradually.

This result is at first sight puzzling. In the regime of validity of the gradient expansion, the difference between the red and blue curves, which measures the second-order terms, should be small compared with the first-order stress. Instead, it is comparable to the first-order stress itself, so that the DNMR evolution, and in particular its early stage, is not within that regime. If these terms were simply large second-order corrections, doubling $\tau_\pi$, which multiplies them, should increase them further and change the evolution substantially. However, doubling $\tau_\pi$ leaves the ratio $\mathcal R$ almost unchanged at early times and modifies the observables by only a few percent, much less than the size of the second-order terms would suggest.

\textit{Dependence on the relaxation time.} At $\tau=2$~fm/$c$ the excess of the evolved stress over its first-order value is $40.7\%$, $39.8\%$ and $38.5\%$ in event A, and $88\%$, $83\%$ and $77\%$ in event B, for $2\tau_\pi$, $\tau_\pi$ and $\tau_\pi/2$, respectively, instead of scaling with $\tau_\pi$. At later times the regulator dependence reappears, and the ratio $\mathcal R$ changes between $\tau_\pi$ and $2\tau_\pi$ by $11\%$ at $\tau=5$~fm/$c$ and $20\%$ at $\tau=10$~fm/$c$ in event A, and by $8\%$ and $21\%$ in event B, but by then the dissipative stress is below about $7\%$ of the ideal one in event A. This explains the small regulator dependence of the observables despite the large departure from first-order behaviour: the second-order discrepancy only modifies the viscous contribution to the observables, which is itself small for integrated quantities, and it is largest in a short early window. The regulator dependence is accordingly larger in observables in which $\pi^{\mu\nu}$ enters directly, such as the elliptic flow, for which it increases from $1.3\%$ to $3.7\%$ when the viscous correction to the distribution function is included. Understanding the origin of this weak dependence of the second-order terms on $\tau_\pi$ requires further study.

\textit{Implications for particlization.} The large departure of $\Delta T^{\mu\nu}$ from its first-order value does not affect the energy density and velocity used at particlization. Since DNMR theory is formulated in the Landau frame and both $\pi^{\mu\nu}$ and $\Pi\Delta^{\mu\nu}$ are transverse to $u^\mu$, the evolved $\epsilon$ and $u^\mu$ are exactly the timelike eigenvalue and eigenvector of the full stress tensor, however large the dissipative fields are. The freeze-out hypersurface and the equilibrium part of the Cooper--Frye integral are therefore determined by the same $\epsilon$ and $u^\mu$ that agree with the BDNK evolution, Fig.~\ref{EFT_analysis}. The excess is instead carried by the spatial eigenvalues of $T^{\mu\nu}$, that is, by the effective pressures $p+\Pi+\lambda_i$, with $\lambda_i$ the eigenvalues of $\pi^{\mu\nu}$, and hence by the pressure anisotropy of the fluid. At particlization this information enters only through the viscous correction to the distribution function, Eq.~\eqref{eq:deltaf_shear}, which is built from $\pi^{\mu\nu}$ directly. At $\tau=10$~fm/$c$, the excess of the evolved stress over its first-order value is still $18\%$ in event B and $47\%$ in event A, so the shear correction at particlization differs from the one that Navier--Stokes theory would give for the same $\epsilon$ and $u^\mu$. This is consistent with the larger regulator dependence of the elliptic flow when the viscous correction to the distribution function is included. 
In BDNK theory the situation is reversed: $\epsilon$ and $u^\mu$ are defined in a general hydrodynamic frame, and matching to the Landau frame at particlization changes them by terms that are formally of second order on shell; including this matching, the results in frames 1 and 2 agree closely. %

\textit{Comparison with minimal MIS.} We have also analyzed the minimal MIS theory used in Ref.~\cite{Bea:2025eov}, in which all second-order coefficients other than the relaxation times are set to zero (App.~\ref{sec:minimalMIS}). Its second-order effects are much larger than those of DNMR and BDNK theories. Bjorken flow provides a simple understanding of this result: halving $\tau_\pi$ changes the solution by up to $67\%$ in minimal MIS theory, but only by $1.7\%$ in DNMR theory, where the additional second-order terms largely compensate each other. The large differences between first- and second-order theories found in Ref.~\cite{Bea:2025eov} were thus largely due to the use of minimal MIS theory; with DNMR theory, the variations become more comparable to those of BDNK theory. We provide details in Appendix \ref{sec:minimalMIS}.

\subsection{Causality violations}
\label{sec:causality}

\begin{figure}[thbp]
	\centering
	{\includegraphics[width=0.99\textwidth]{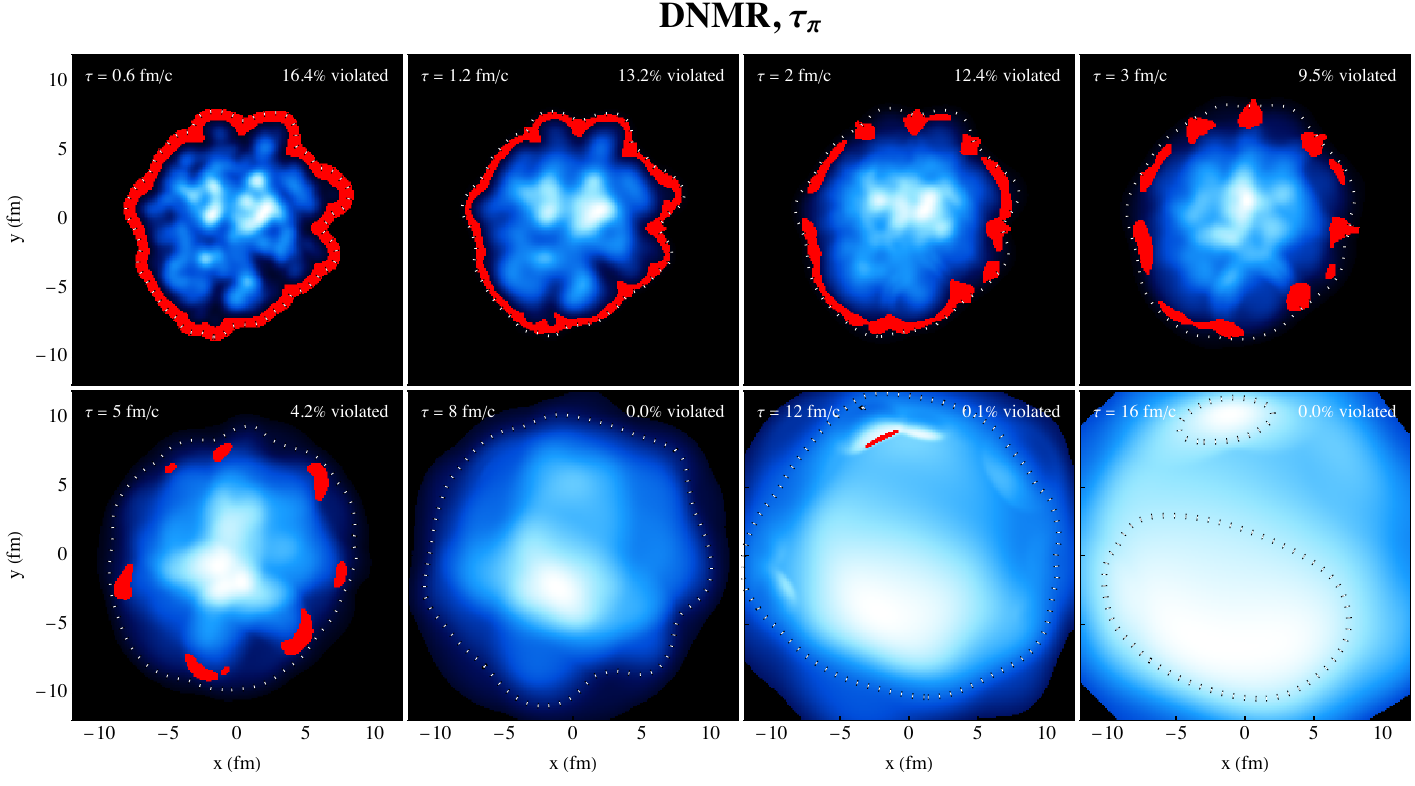}} 
	{\includegraphics[width=0.99\textwidth]{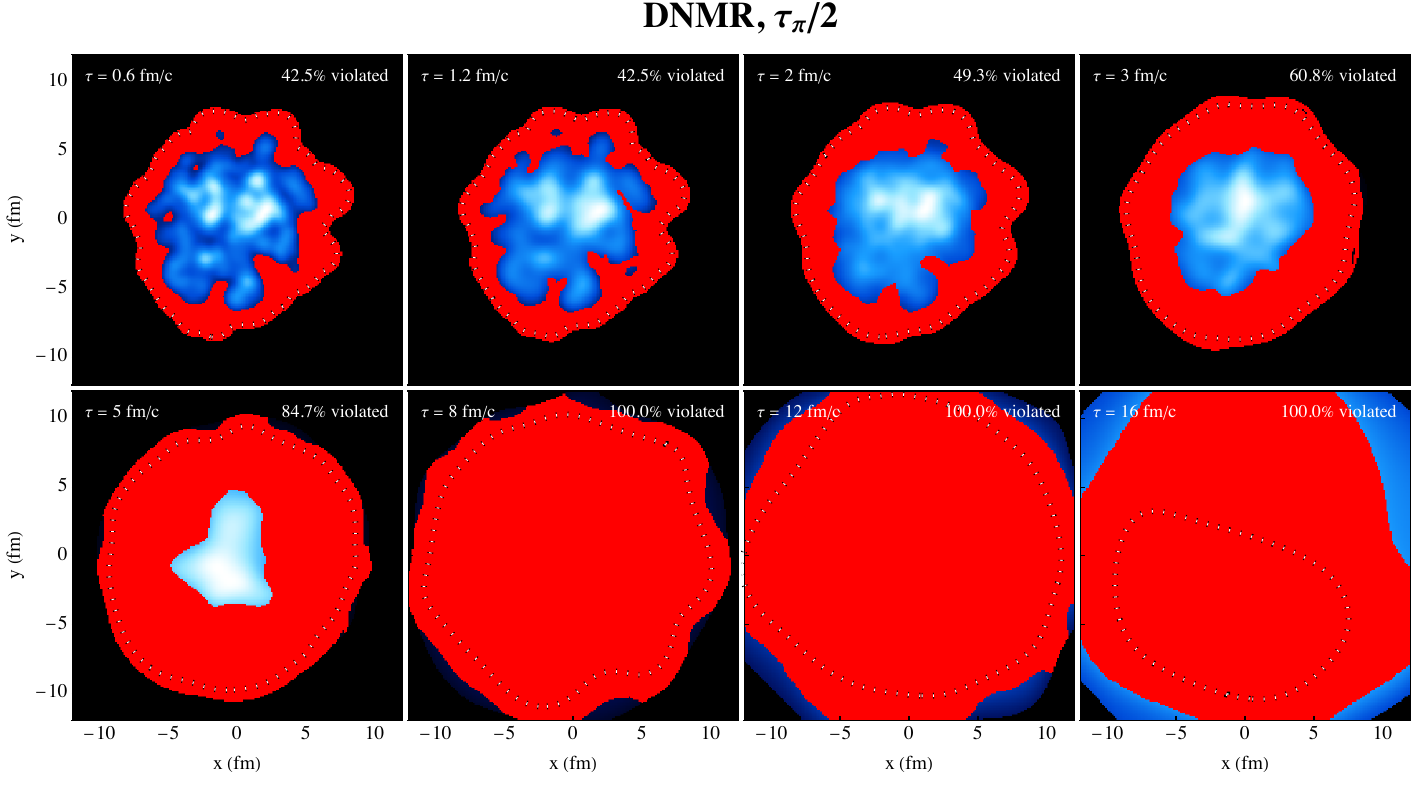}} 
	\caption{Nonlinear causality of the DNMR evolution of event A with the relaxation times~\eqref{eq:relaxation_times} (top) and with $\tau_\pi$ halved (bottom). The top row corresponds to the same simulation as the bottom row of Fig.~\ref{Evolution_central_1}, while the bottom row is an independent evolution with $\tau_\pi/2$. Blue (red) regions satisfy (violate) the causality conditions~\eqref{eq:causality_DNMR}; the conditions are shown only where $\epsilon\geq0.3\,\epsilon_{\rm fo}$, leaving the dilute periphery of the fireball uncoloured. The dotted line is the freeze-out surface, $\epsilon=\epsilon_{\rm fo}$, and the number in each panel is the fraction of the area inside it where the conditions are violated. Violations occur well inside the freeze-out surface and become much larger for $\tau_\pi/2$, revealing a tension between reducing the regulator and causality. By contrast, relativistic Navier--Stokes theory is causal by construction in our setup.}
	\label{DNMR_violations_event_A}
\end{figure}

\begin{figure}[thbp]
	\centering
	{\includegraphics[width=0.99\textwidth]{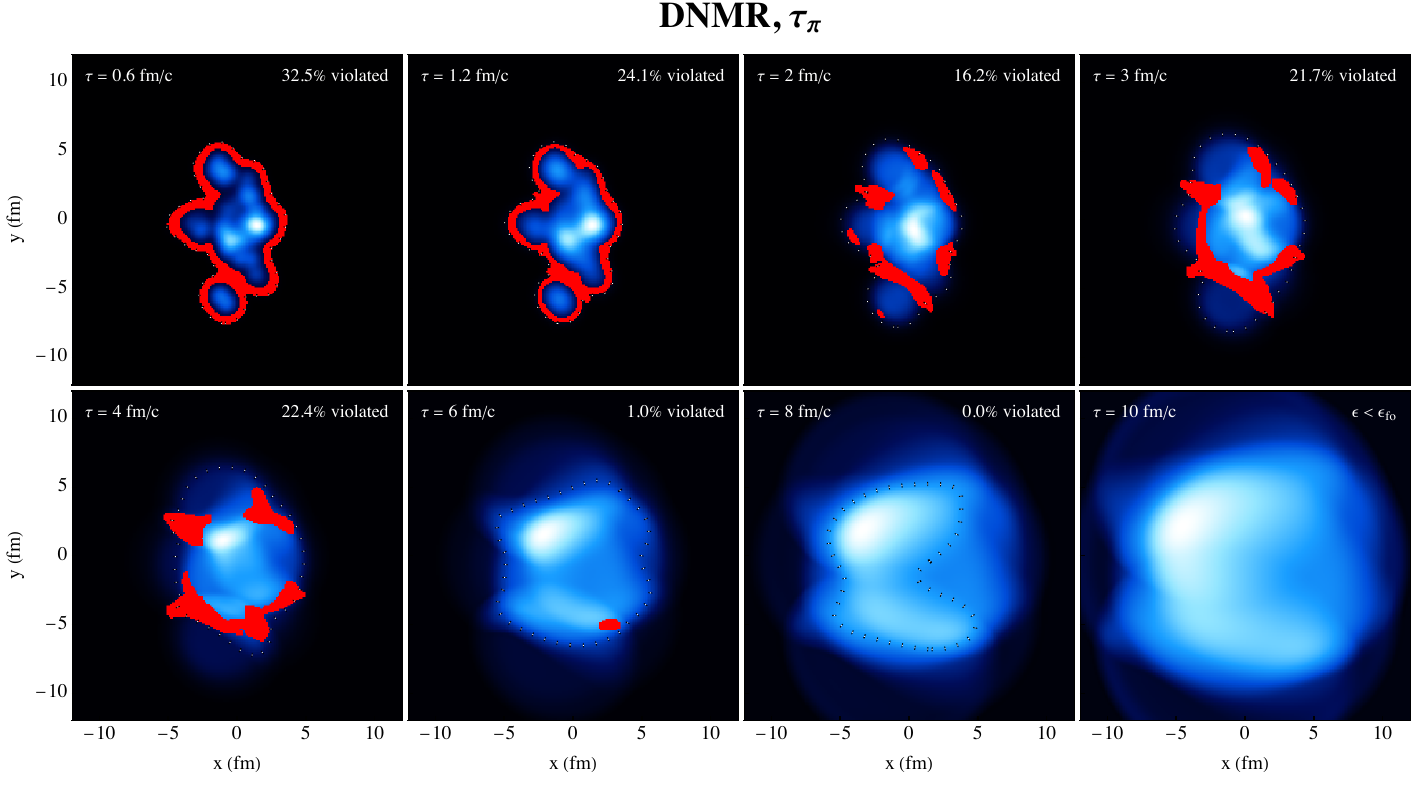}} 
	{\includegraphics[width=0.99\textwidth]{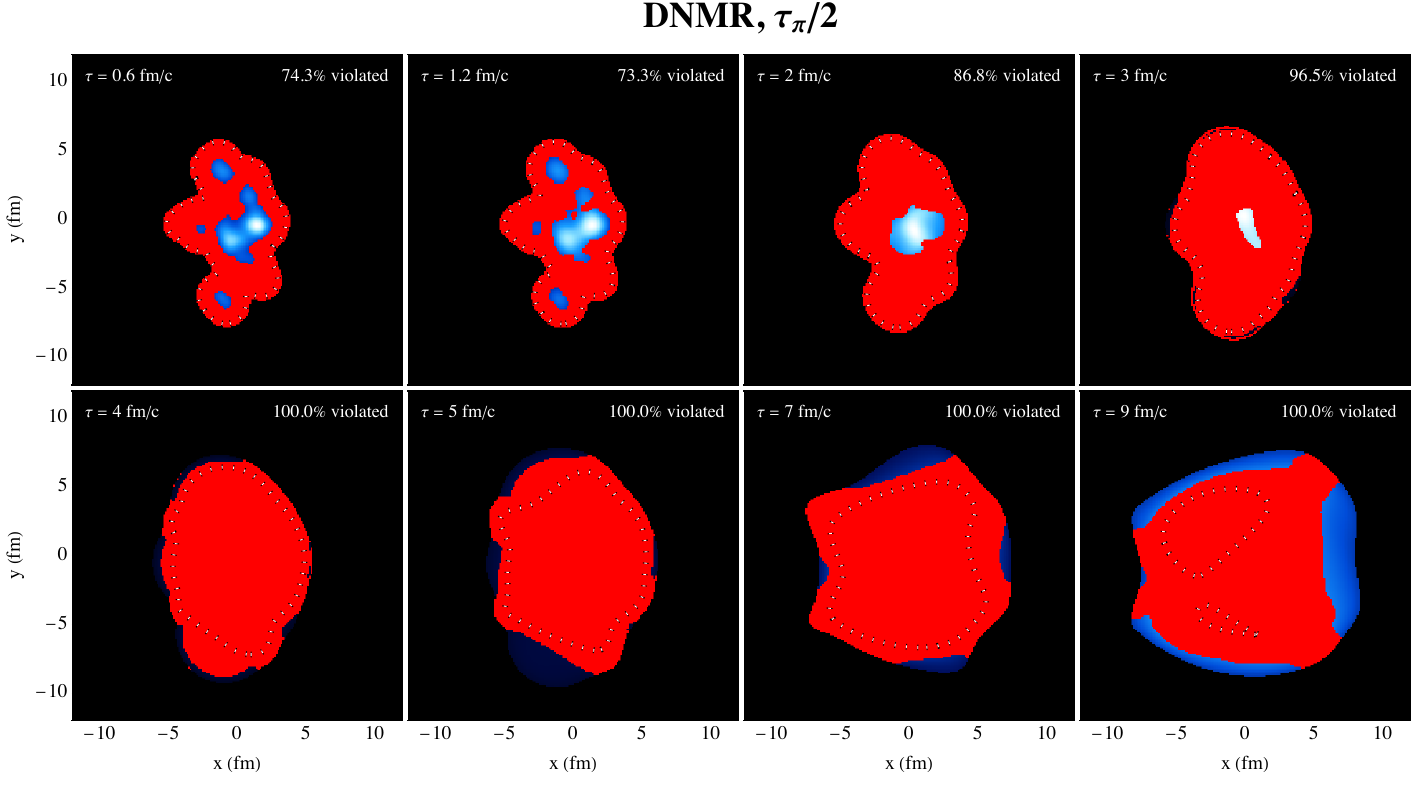}} 
\caption{Same as Fig.~\ref{DNMR_violations_event_A} for event B, in the 40--50\% class. The top row corresponds to the same simulation as the bottom row of Fig.~\ref{Evolution_off_central_1}, while the bottom row is an independent evolution with $\tau_\pi/2$. The violations are larger and last longer than for event A, confirming that the larger gradients of smaller systems enhance the violation of causality in DNMR theory.}
\label{DNMR_violations_event_B}
\end{figure}

The results above show that, in DNMR theory, the observables depend on the regulator several times more strongly than in BDNK theory. The natural remedy would be to reduce the relaxation time, bringing the evolution closer to its first-order limit. This, however, comes at the expense of causality. We evaluate the nonlinear causality conditions~\eqref{eq:causality_DNMR} at every grid point of the DNMR evolutions of events A and B, with $\tau_\pi$ and with $\tau_\pi/2$, Figs.~\ref{DNMR_violations_event_A} and~\ref{DNMR_violations_event_B}. In each panel we quote the fraction of the area inside the freeze-out surface where the conditions are violated.

With the reference relaxation time, the conditions are already violated in a sizable part of the fireball at early times. For event A, the violated fraction is $17\%$ at $\tau_0$ and decreases to $4\%$ at $\tau=5$~fm/$c$, with no violations from $\tau=8$~fm/$c$ on. This is consistent with previous studies of central Pb--Pb collisions with DNMR-based simulations, which found violations of the nonlinear causality conditions in a large fraction of the fluid cells at early times, decreasing during the first few fm/$c$~\cite{Plumberg:2021bme,ExTrEMe:2023nhy}; these studies used fixed relaxation times. For event B, in the smaller off-central system, the violations are larger and last longer: $33\%$ at $\tau_0$, around $16$--$22\%$ between $2$ and $4$~fm/$c$, $1\%$ at $6$~fm/$c$, and none from $8$~fm/$c$ on. This confirms that larger gradients, as in smaller systems, enhance the violations, in line with the larger violations found in p--Pb and p--Au than in Pb--Pb and Au--Au collisions~\cite{Chiu:2021muk,ExTrEMe:2023nhy}. Reducing the relaxation time to $\tau_\pi/2$ increases the violations dramatically. For event A, the violated fraction is $42\%$ at $\tau_0$ and grows to $84\%$ at $5$~fm/$c$, while for event B it is $74\%$ at $\tau_0$ and reaches $98\%$ at $3$~fm/$c$. In both events, the conditions are violated in the whole region inside the freeze-out surface at late times, from $\tau=8$~fm/$c$ for event A and from $4$~fm/$c$ for event B. This late-time behavior follows from the equilibrium limit of Eq.~\eqref{eq:causality_DNMR}: for $\tau_\pi/2$, causality in equilibrium requires $1/5\le c_s^2\le 2/5$, which is violated in a temperature window around the minimum of $c_s^2$, where the fluid inside the freeze-out surface lies at late times. Reducing $\tau_\pi$ therefore does not merely enlarge the regions with large gradients that already violate causality, but makes the theory acausal even close to equilibrium. The main conclusion from this subsection is that DNMR theory faces a tension: reducing the regulator to suppress its effect on the observables drives the evolution into acausal regimes. 

Finally, one may then ask whether increasing the relaxation time restores causality. Evolutions with $2\tau_\pi$ show that this is not the case: the violated fraction decreases at late times, but increases at early times, where the gradients are largest. %
In DNMR theory, there is therefore no value of $\tau_\pi$ that simultaneously ensures causality and a weak dependence of the observables on the regulator. 

\subsection{Impact on the extraction of the shear viscosity}
\label{sec:viscosity}

\begin{figure}[thbp]
	\centering
		{\includegraphics[width=0.99\textwidth]{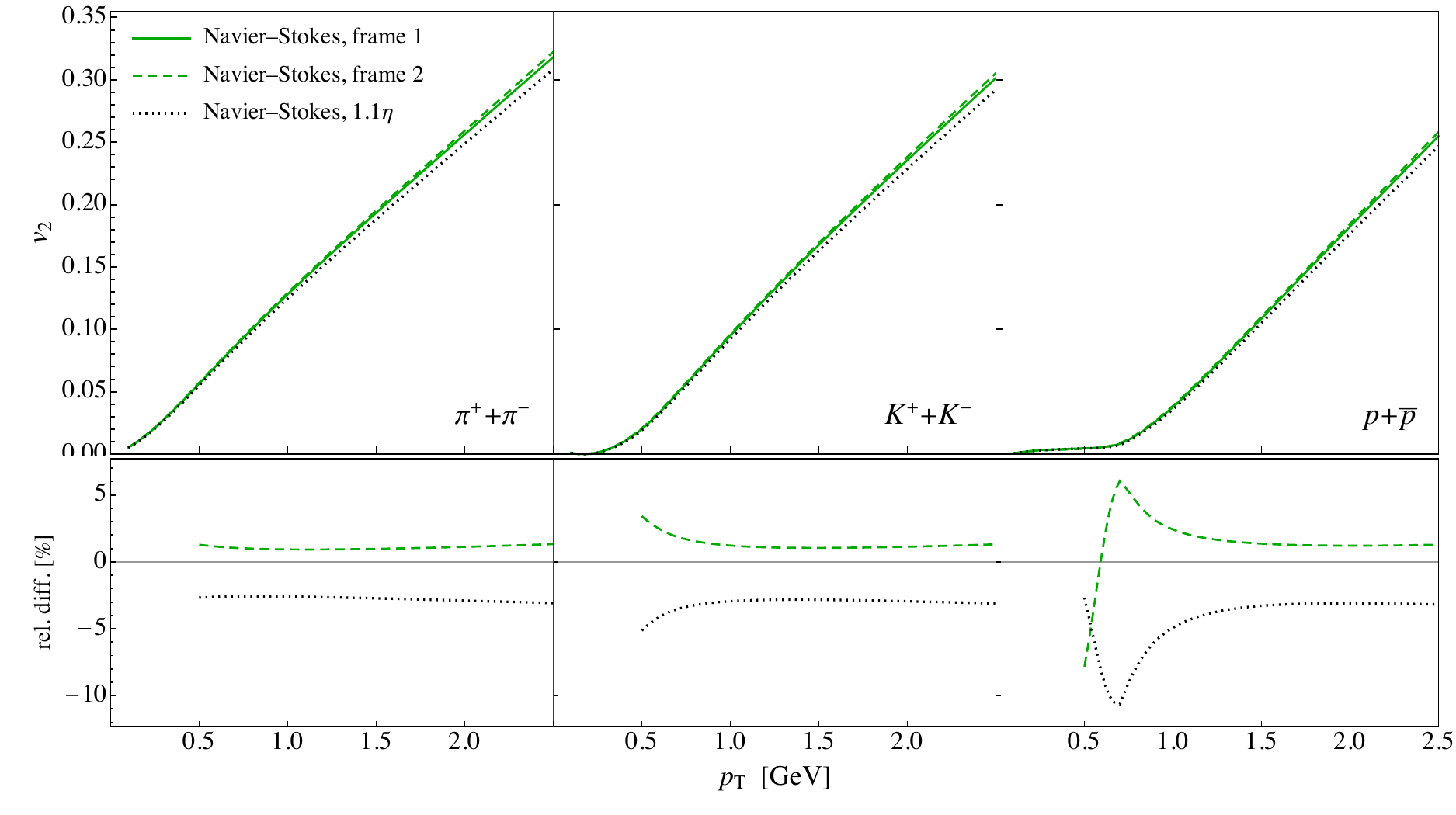}}
	{\includegraphics[width=0.99\textwidth]{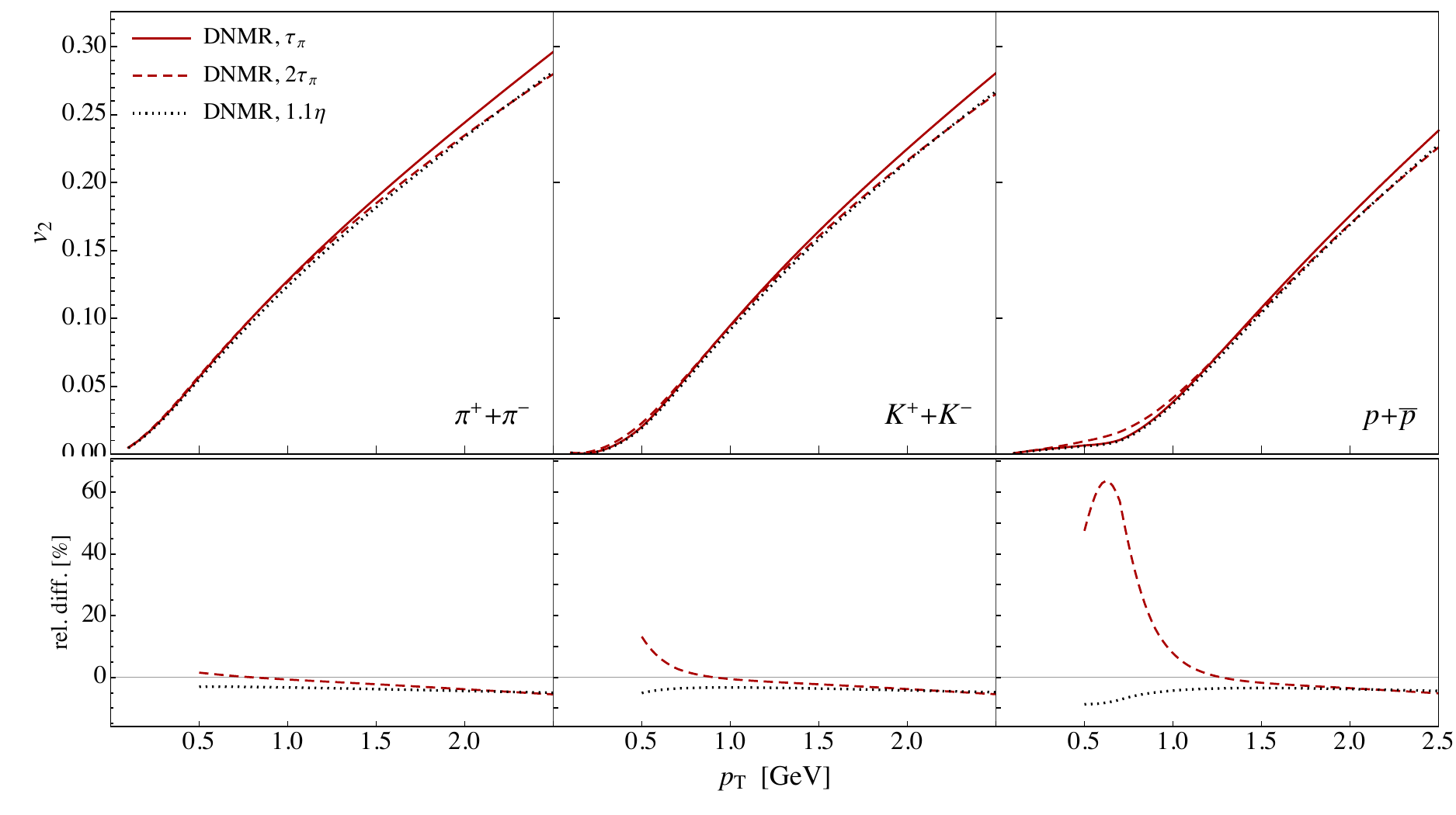}}
	\caption{Effect of doubling the regulator compared with that of increasing the shear viscosity by 10\%, for event 41 of the 40--50\% class, in relativistic Navier--Stokes (BDNK) theory (top) and DNMR theory (bottom). For each theory, the upper panels show the elliptic flow of pions, kaons and protons, including the shear viscous correction to the distribution function, Eq.~\eqref{eq:deltaf_shear}, for the reference evolution (solid; frame~1 and $\tau_\pi$, respectively), with the regulator doubled (dashed; frame~2 and $2\tau_\pi$), and with $1.1\,\eta$ (dotted), which in DNMR theory also implies $1.1\,\tau_\pi$. The lower panels show the relative difference with respect to the reference evolution, for $p_T\geq0.5$~GeV, with the same scale for both theories.}
	\label{fig:viscosity}
\end{figure}

To put the regulator dependence found above in perspective, we compare it with the effect of a physical change of the transport coefficients. We consider event 41 of the 40--50\% class, which is representative of the ensemble in this respect: the ratio between the regulator dependences of the elliptic flow in DNMR and BDNK theories is 3.3 for this event, equal to that of the ensemble average (Sec.~\ref{sec:sensitivity}). We repeat its evolutions in both theories increasing the shear viscosity by 10\%, $\eta\to1.1\,\eta$, with all other ingredients unchanged. In DNMR theory, the relaxation time $\tau_\pi=5\eta/(\epsilon+p)$ then increases by the same factor, and in BDNK theory the frame-dependent terms $\mathcal A$ and $\mathcal Q^\mu$, which are proportional to $\eta+3\zeta/4$, increase accordingly. Figure~\ref{fig:viscosity} compares, for each theory, the change of the elliptic flow produced by doubling the regulator with the one produced by increasing the viscosity, and the table below lists the corresponding differences $\Delta^{v_2}$, Eq.~\eqref{eq:Delta_v2}.

\begin{center}
\begin{tabular}{lc@{\hspace{2em}}ccc}
\hline\hline
Event 41 & $\Delta^{v_2}$ [\%] & $\Delta^{v_2}_\pi$ [\%] & $\Delta^{v_2}_K$ [\%] & $\Delta^{v_2}_p$ [\%] \\
\hline
BDNK: frame 2 vs frame 1 & \textbf{1.2} & 1.1 & 1.2 & 1.3 \\
BDNK: $1.1\,\eta$ vs $\eta$ & \textbf{3.0} & 2.9 & 3.0 & 3.2 \\
\hline
DNMR: $2\tau_\pi$ vs $\tau_\pi$ & \textbf{3.9} & 3.8 & 3.9 & 4.3 \\
DNMR: $1.1\,\eta$ vs $\eta$ & \textbf{4.2} & 4.3 & 4.2 & 4.0 \\
\hline\hline
\end{tabular}
\end{center}

For DNMR theory, doubling $\tau_\pi$ changes the elliptic flow by $\Delta^{v_2}=3.9\%$, close to the $\Delta^{v_2}=4.2\%$ produced by increasing the viscosity by 10\%. Although both changes have a different $p_T$ dependence, with the regulator increasing $v_2$ at low $p_T$, most visibly for protons, and decreasing it at high $p_T$, doubling the relaxation time has an effect on the elliptic flow comparable to that of a change of the shear viscosity of about 10\%. In DNMR theory, the dependence on the regulator thus translates directly into an uncertainty of this size in the shear viscosity extracted from comparisons with data. For BDNK theory, changing from frame 1 to frame 2 changes the elliptic flow by $\Delta^{v_2}=1.2\%$, while increasing the viscosity by 10\% changes it by $\Delta^{v_2}=3.0\%$, so that the frame dependence corresponds to a change of the viscosity of only about 4\%.

\subsection{Smaller systems: Xe--Xe collisions}
\label{sec:XeXe}

To test the framework in a smaller system, we now consider Xe--Xe collisions at $\sqrt{s_{\rm NN}}=5.44$~TeV, measured by ALICE. The smaller size of the xenon nucleus leads to larger gradients than in Pb--Pb collisions, and therefore to a more demanding test of both theories and of their sensitivity to the regulators.

We generate the initial conditions in the same way as for Pb--Pb collisions. Using the modified version of TRENTo described in App.~\ref{app:trento_smooth}, we produce a minimum-bias sample of 1000 events with the same parameters, $p=0$, $k=1.6$ and nucleon width $w=0.5$~fm, and the same random seed, 12345, on the same grid, $x,y\in[-20,20]$~fm with spacing $0.025$~fm. The only changes are the colliding nuclei and the inelastic nucleon--nucleon cross section, which we set to $\sigma_{\rm NN}=68$~mb, appropriate for $\sqrt{s_{\rm NN}}=5.44$~TeV. The xenon nuclei are taken to be spherical; the nuclear deformation of $^{129}$Xe, which mainly affects the eccentricity in the most central collisions, is not included. Centrality classes are defined, as before, from the total entropy $S$ of the initial profile.

In this first study we restrict ourselves to the 0--5\% class and, as for Pb--Pb collisions, we evolve a single representative event, which we call event A$'$. It is selected with the same criterion as event A: among the events of the class, we choose the one that minimizes the sum of the squared deviations of its total entropy from the class mean, and of its eccentricities $\epsilon_2$ and $\epsilon_3$ from their root-mean-square values in the class, each normalized by the corresponding standard deviation within the class. The properties of the class and of event A$'$ are listed in the table below.

\begin{center}
\begin{tabular}{lcccccc}
\hline\hline
 & $N_{\rm ev}$ & $S$ range & $\langle S\rangle$ & $\langle b\rangle$ [fm] & $\epsilon_2^{\rm rms}$ & $\epsilon_3^{\rm rms}$ \\
\hline
0--5\% class & 50 & 88.8--119.4 & 100.1 & 2.18 & 0.135 & 0.146 \\
\hline\hline
 & TRENTo event & $S$ & $b$ [fm] & $N_{\rm part}$ & $\epsilon_2$ & $\epsilon_3$ \\
\hline
Event A$'$ & 419 & 100.8 & 2.29 & 241 & 0.106 & 0.126 \\
\hline\hline
\end{tabular}
\end{center}

Unlike for Pb--Pb collisions, we do not perform any calibration: no parameter is adjusted to the Xe--Xe data. We keep the initial time, the freeze-out temperature and the normalization constants $c_i$ of the Pb--Pb calibration, Eqs.~\eqref{calib_params} and~\eqref{calib_constants}. The only parameter that must change is the normalization $N_s$ of the initial entropy density, since the multiplicity per participant pair grows with the collision energy. We fix it using the empirical scaling $\propto s_{\rm NN}^{0.155}$ of the charged-particle multiplicity per participant pair measured in central Pb--Pb and Au--Au collisions~\cite{ALICE:2015juo}, which gives $N_s = 37\,(5.44/2.76)^{0.155} \simeq 41$. With these parameters, we perform four evolutions of event A$'$: with BDNK theory in frames 1 and 2, and with DNMR theory with the relaxation times~\eqref{eq:relaxation_times}, $\tau_\pi$, and with $2\tau_\pi$. The results are compared with the spectra of pions, kaons and protons measured by ALICE in the 0--5\% class of Xe--Xe collisions~\cite{ALICE:2021lsv}.

\begin{figure}[thbp]
	\centering
	\includegraphics[width=0.99\textwidth]{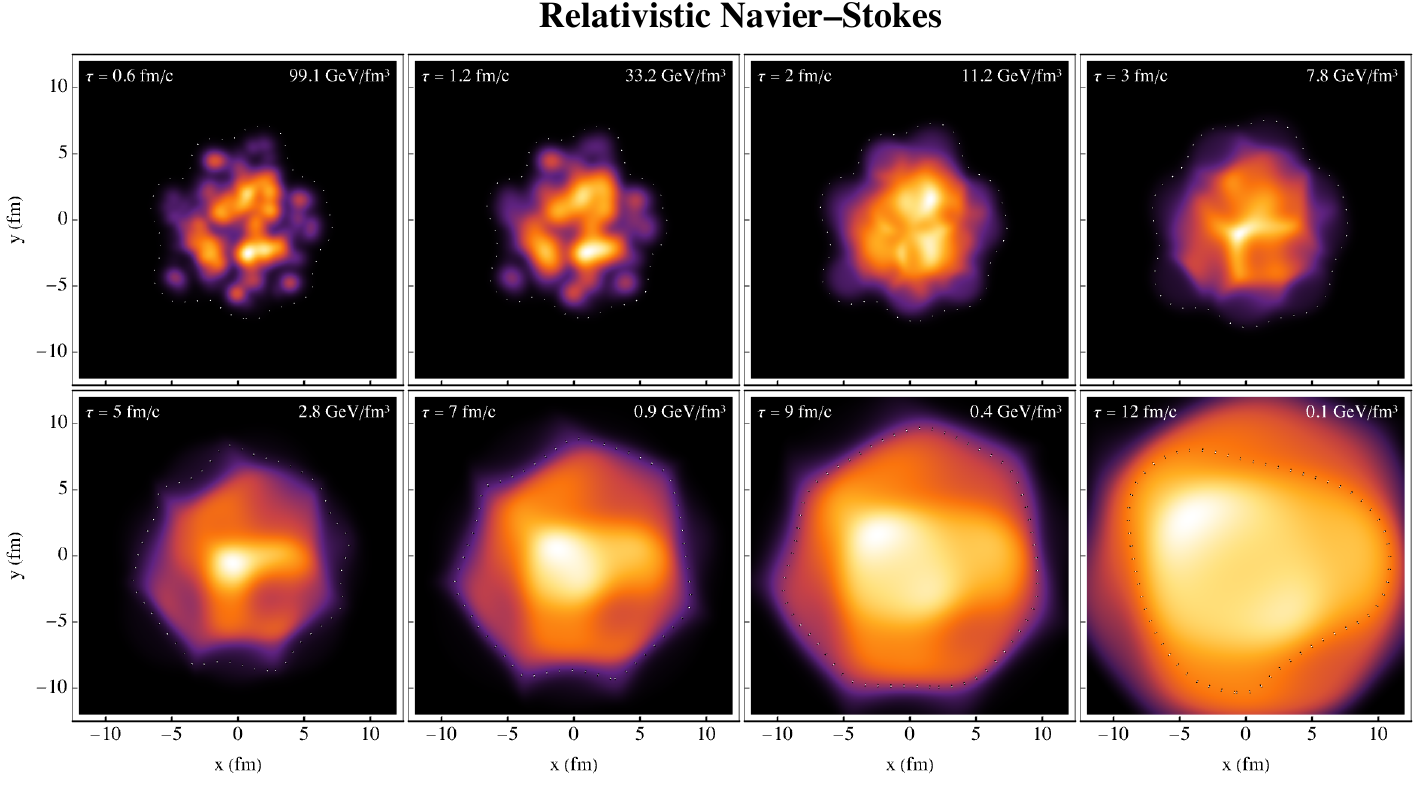}
	\includegraphics[width=0.99\textwidth]{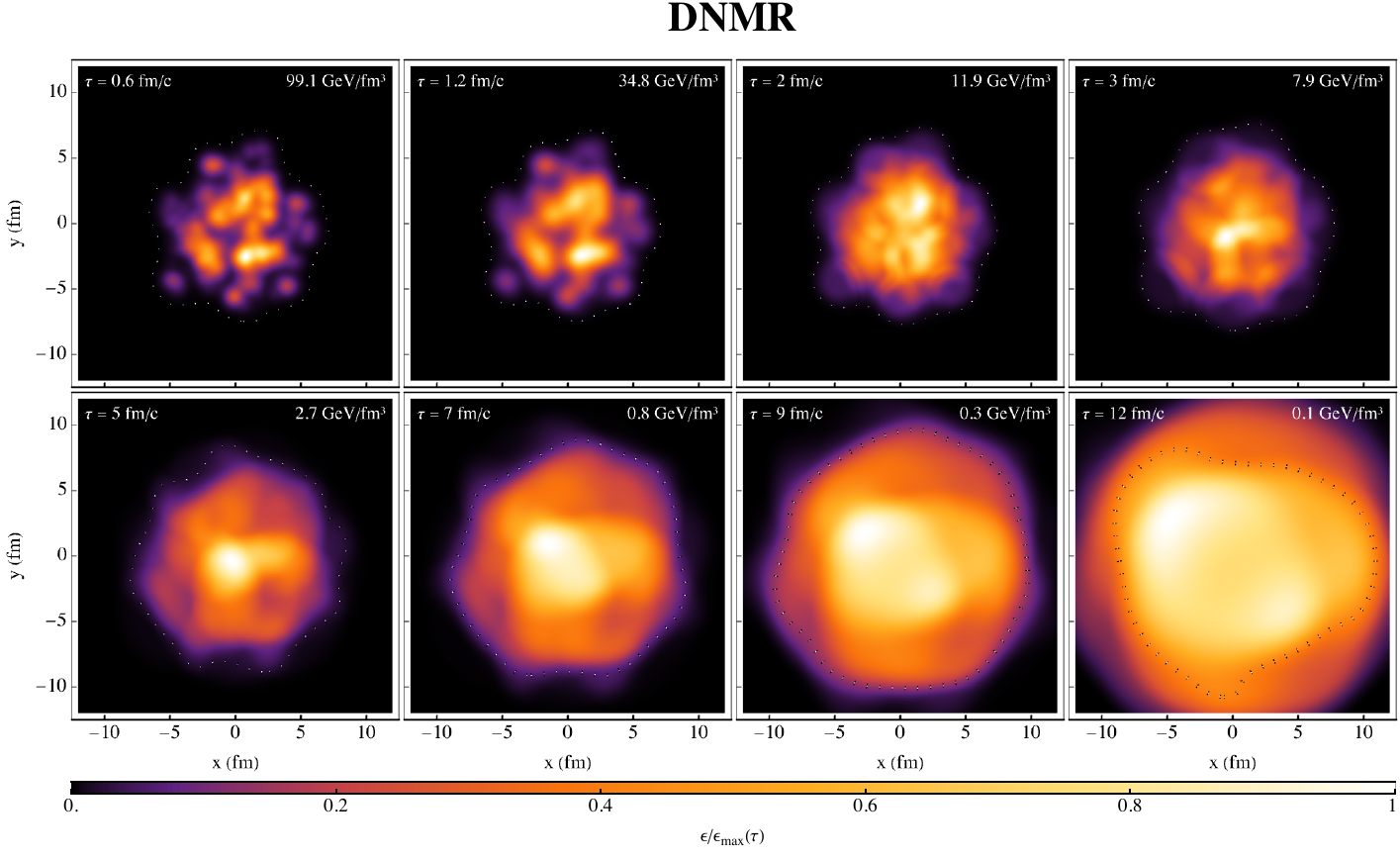}
	\caption{Real-time evolution of event A$'$, in the 0--5\% class of Xe--Xe collisions at $\sqrt{s_{\rm NN}}=5.44$~TeV, obtained with BDNK theory in frame 1 (top) and with DNMR theory with the relaxation times~\eqref{eq:relaxation_times} (bottom). Each snapshot shows the energy density in the transverse plane normalized to its maximum at that proper time, $\epsilon/\epsilon_{\rm max}(\tau)$, from the initial TRENTo profile at $\tau_0=0.6$~fm/$c$ to $\tau=13$~fm/$c$. The dotted line is the freeze-out surface, $\epsilon=\epsilon_{\rm fo}$.}
	\label{Evolution_central_XeXe}
\end{figure}

Figure~\ref{Evolution_central_XeXe} shows the real-time evolution of event A$'$, obtained with BDNK theory in frame 1 (top) and with DNMR theory (bottom), with the same initial profile, equation of state, shear and bulk viscosities and freeze-out temperature. As for event A, the initially lumpy profile is smoothed out as the system expands, and the fireball develops a nearly isotropic radial flow. Owing to the smaller size of the xenon nucleus, the fireball is smaller than in Pb--Pb collisions. %
The two theories again produce very similar evolutions.

\begin{figure}[thbp]
	\centering
	\includegraphics[width=0.6\textwidth]{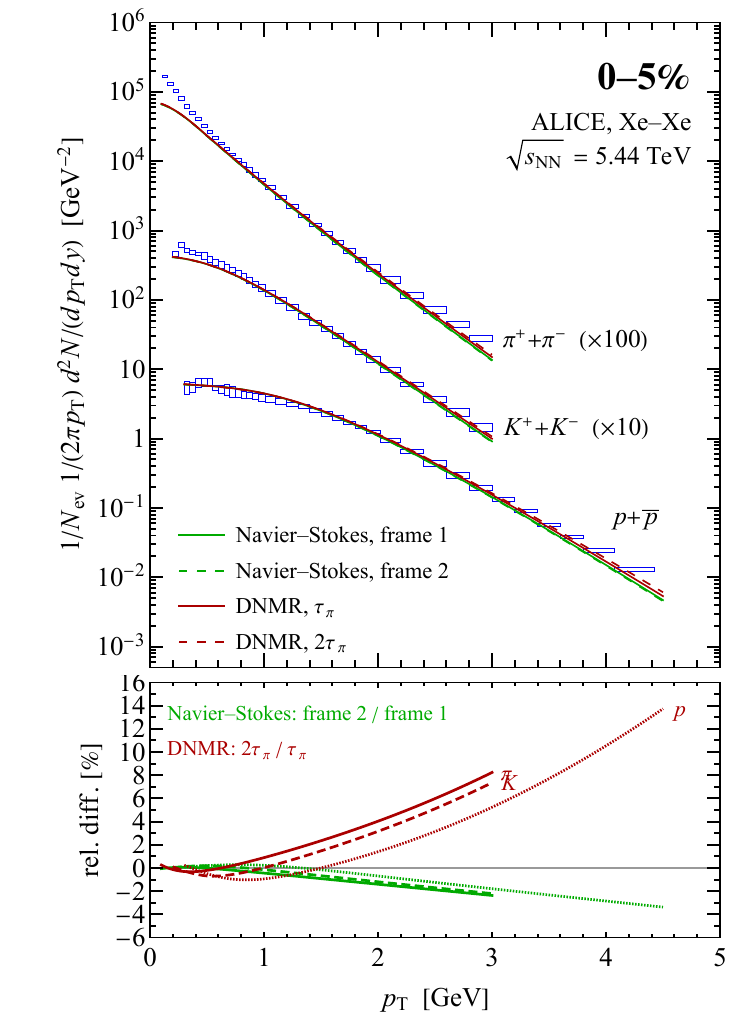}
	\caption{Transverse-momentum spectra of pions, kaons and protons in the 0--5\% class of Xe--Xe collisions at $\sqrt{s_{\rm NN}}=5.44$~TeV, for event A$'$, compared with the ALICE measurements~\cite{ALICE:2021lsv} (blue boxes, statistical and systematic uncertainties added in quadrature). The curves are obtained with the parameters and normalization constants of the Pb--Pb calibration and with $N_s$ scaled to the collision energy, without any adjustment to the Xe--Xe data: BDNK theory in frames 1 (solid green) and 2 (dashed green), and DNMR theory with $\tau_\pi$ (solid red) and $2\tau_\pi$ (dashed red). The data are shown in the same $p_T$ ranges as for Pb--Pb collisions. Lower panel: relative differences between the two frames of BDNK theory and between the two relaxation times of DNMR theory.}
	\label{fig:spectra_XeXe}
\end{figure}

Figure~\ref{fig:spectra_XeXe} compares the spectra with the ALICE data. Without any parameter adjusted to the Xe--Xe data, BDNK theory in frame 1 describes the data with $\Delta = 17.2\%$ (see Eq.~\eqref{eq:Delta_rms}), and $\Delta_\pi = 22.5\%$, $\Delta_K = 12.3\%$ and $\Delta_p = 15.8\%$. This lies between the $13.3\%$ obtained in the 0--5\% class of Pb--Pb collisions, where the parameters were calibrated, and the $18.8\%$ obtained in the 40--50\% class, where they were not. DNMR theory with $\tau_\pi$ describes the data with $\Delta = 14.3\%$, and $\Delta_\pi = 19.7\%$, $\Delta_K = 10.5\%$ and $\Delta_p = 11.7\%$. The difference between the two theories, of about $3\%$, is smaller than the sensitivity of DNMR theory to its regulator, $4.8\%$ (see below), and therefore does not allow us to favour one theory over the other.

\begin{figure}[thbp]
	\centering
	\includegraphics[width=0.99\textwidth]{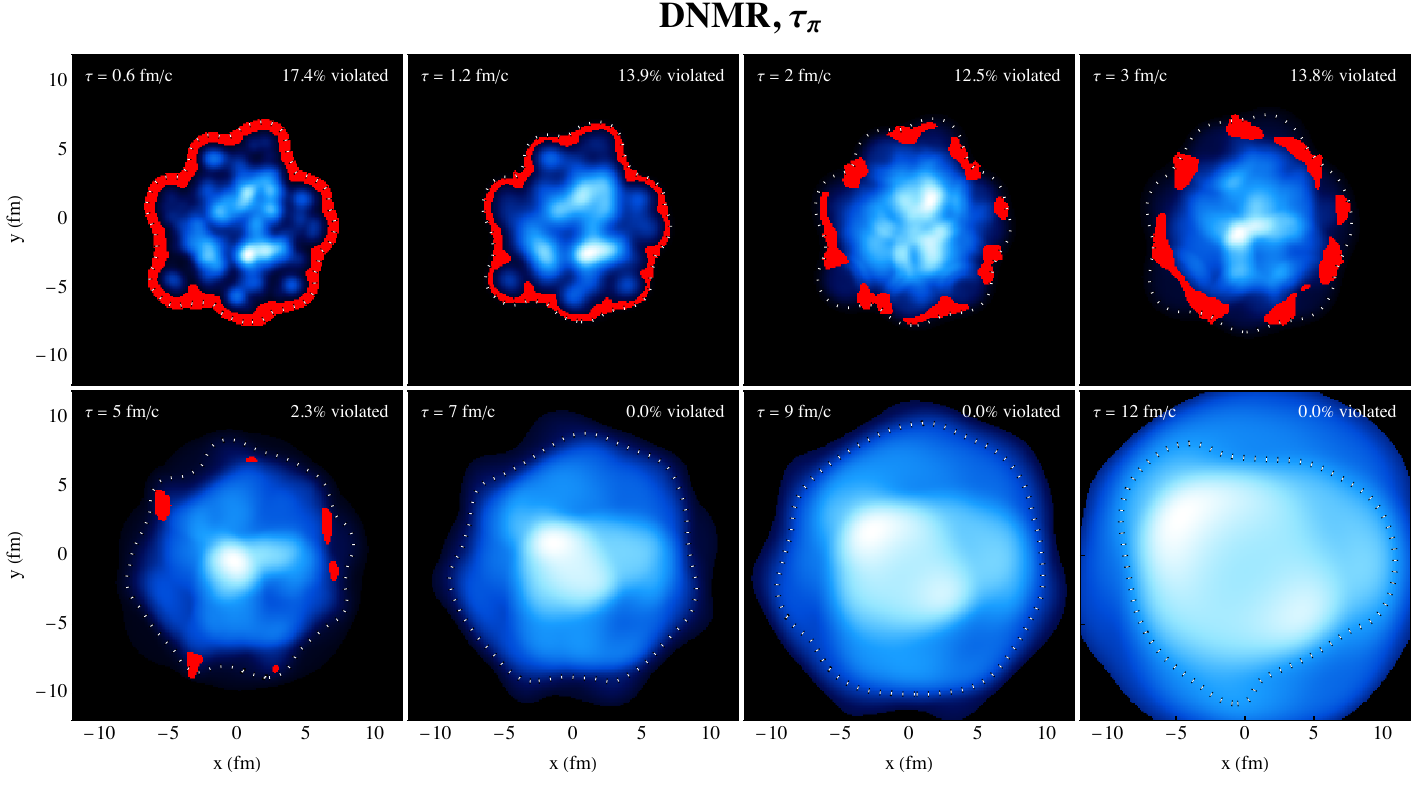}
	\caption{Nonlinear causality of the DNMR evolution of event A$'$, in the 0--5\% class of Xe--Xe collisions at $\sqrt{s_{\rm NN}}=5.44$~TeV, with the relaxation times~\eqref{eq:relaxation_times}. Blue (red) regions satisfy (violate) the causality conditions~\eqref{eq:causality_DNMR}; the conditions are shown only where $\epsilon\geq0.2\,\epsilon_{\rm fo}$, leaving the dilute periphery of the fireball uncoloured. The dotted line is the freeze-out surface, $\epsilon=\epsilon_{\rm fo}$, and the number in each panel is the fraction of the area inside it where the conditions are violated.}
	\label{DNMR_violations_event_Aprime}
\end{figure}

Figure~\ref{DNMR_violations_event_Aprime} shows the nonlinear causality conditions of DNMR theory evaluated on the evolution of event A$'$. The violated fraction inside the freeze-out surface is $17.4\%$ at $\tau_0$, compared with $16.4\%$ for event A in Pb--Pb collisions, and $13.8\%$ at $\tau=3$~fm/$c$, compared with $9.5\%$. The violations disappear from $\tau=7$~fm/$c$ onwards, compared with $8$~fm/$c$ for event A, owing to the shorter lifetime of the fireball. The increase is moderate, as expected from the similar size of both systems, the radius of the xenon nucleus being only about $15\%$ smaller than that of lead.

We now repeat the analysis of the sensitivity to the regulators of Sec.~\ref{sec:sensitivity}, doubling the regulators of each theory as for Pb--Pb collisions; see the resulting spectra in Fig.~\ref{fig:spectra_XeXe}. The table below lists the differences $\Delta$ and $\Delta_i$ between the spectra obtained in frames 1 and 2 of BDNK theory and with $\tau_\pi$ and $2\tau_\pi$ in DNMR theory, together with their ratio.

\begin{center}
\begin{tabular}{lc@{\hspace{2em}}ccc}
\hline\hline
Xe--Xe, $0$--$5\%$ & $\Delta$ [\%] & $\Delta_\pi$ [\%] & $\Delta_K$ [\%] & $\Delta_p$ [\%] \\
\hline
BDNK: frame 2 vs frame 1 & \textbf{1.4} & 1.3 & 1.1 & 1.7 \\
DNMR: $2\tau_\pi$ vs $\tau_\pi$ & \textbf{4.8} & 3.9 & 3.3 & 6.0 \\
\hline
Ratio DNMR / BDNK & \textbf{3.3} & 3.1 & 3.0 & 3.5 \\
\hline\hline
\end{tabular}
\end{center}

The ratio between the sensitivities of both theories to their regulators is 3.3 in central Xe--Xe collisions, larger than the value 2.2 found in central Pb--Pb collisions and smaller than the value 6.5 found in the 40--50\% class of Pb--Pb collisions. This ordering follows the size of the system, and supports the conclusion that the stronger dependence of DNMR theory on its regulator becomes more pronounced as the system becomes smaller.

\section{Discussion}
\label{sec:Discussion}

We have shown that relativistic Navier--Stokes theory, in the causal and well-posed formulation of BDNK, successfully describes experimental data from heavy-ion collisions. Using an ensemble of event-by-event fluctuating TRENTo initial conditions, a lattice-QCD equation of state and temperature-dependent shear and bulk viscosities, the BDNK evolutions reproduce the essential features of the transverse-momentum spectra of identified pions, kaons, and protons and their elliptic flow $v_2\{\mathrm{SP}\}(p_T)$ measured by the ALICE Collaboration in Pb--Pb collisions at $\sqrt{s_{\rm NN}}=2.76$~TeV. These results demonstrate that relativistic Navier--Stokes theory is a viable and robust framework for heavy-ion phenomenology.

For comparison with standard frameworks, we have evolved the same events with the second-order theory of the M\"uller--Israel--Stewart class, namely DNMR theory with the transport coefficients implemented in MUSIC \cite{Schenke:2010nt,Schenke:2010rr,Paquet:2015lta}, using identical initial conditions, equation of state, transport coefficients, freeze-out prescription, and numerical code. Both theories describe the same data, and their results are compatible with each other to a large extent. However, the two descriptions differ in two important respects. 
First, the results depend more strongly on the regulators of DNMR theory than on those of BDNK theory: the sensitivity of the observables to the regulator is between 2 and 6 times larger in DNMR theory, growing from central to off-central collisions.
Second, a natural way to reduce this dependence in DNMR theory is to decrease the relaxation time, thereby suppressing second-order effects. Doing so indeed brings DNMR theory closer to BDNK theory, but at the same time enlarges the regions of the fireball in which the causality conditions are violated. This reveals a tension in DNMR theory between getting deeper into the effective-field-theory regime and preserving causality, whereas BDNK theory is causal by construction throughout the evolution. \newline

We now discuss these results, and the developments that made them possible, in more detail.

\textit{Theoretical aspects.} 
On the theoretical side, we have worked within the class of type~II hydrodynamic frames introduced in Ref.~\cite{Bea:2025eov}, where they were used to successfully describe the spectra in central collisions. These frames are particularly well suited for phenomenological applications for two reasons. First, they leave the physical meaning of the usual Landau-frame variables $\epsilon$ and $u^{\mu}$ unchanged up to terms of second or higher order, while rendering the equations causal and well posed. Second, in this class of frames the causality conditions reduce to a simple set of inequalities that are easy to use in practical applications.

Moreover, it was shown in Ref.~\cite{Bea:2025eov} that a frame can be constructed that satisfies the causality and well-posedness inequalities for every state with a QCD equation of state; this is frame 1, Eq.~\eqref{sharply_causal_frame1}, which we use in this work. This is essential, as it ensures that causality is automatically satisfied in the BDNK evolutions, which is their main advantage over MIS theories. This frame was constructed to have an additional property: it is sharply causal, that is, its largest characteristic speed equals the speed of light, which makes it well suited to capture the shock waves that form at the edge of the fireball. In this work we also use other frames that satisfy the causality conditions by construction, which we use to verify the frame robustness of the results.

\textit{Numerical implementation.} On the numerical side, we have developed a new code, NASIC ({\it relativistic Navier--Stokes for Ion Collisions}), to perform (2+1)-dimensional evolutions of the relativistic Navier--Stokes equations in the BDNK formulation. The only symmetry assumption imposed is boost invariance along the longitudinal direction, identified with the collision axis, while the dynamics in the transverse plane is fully resolved. The implementation allows for general functional forms of the equation of state $p(\epsilon)$, the shear and bulk viscosities $\eta(\epsilon)$ and $\zeta(\epsilon)$, and the functions $a_1(\epsilon)$ and $a_2(\epsilon)$ specifying the hydrodynamic frame \eqref{Our_field_redefinition}.
The code has been validated against standard tests and shown to exhibit the expected convergence properties.
Event-by-event fluctuating initial conditions are provided by TRENTo, the freeze-out surface is reconstructed using Cornelius, and particle distributions are obtained using the Cooper--Frye prescription.  

\textit{Phenomenology.} We apply this framework to Pb--Pb collisions at \(\sqrt{s_{NN}}=2.76~\mathrm{TeV}\), with the aim of describing both radial and elliptic flow in the 0--5\% and 40--50\% centrality classes. As an illustration of the underlying hydrodynamic dynamics, Figs.~\ref{Evolution_central_1} and \ref{Evolution_off_central_1} show representative evolutions of a central and a non-central collision, respectively, in which the nontrivial transverse energy-density profile of an event-by-event fluctuating TRENTo initial condition evolves until freeze-out.
We compare our results with the transverse-momentum spectra of identified particles measured by ALICE in Ref.~\cite{ALICE:2013mez} and with the elliptic-flow coefficient \(v_2\) of Ref.~\cite{ALICE:2014wao}.
The parameters of the model, namely the initial time \(\tau_0\), the freeze-out temperature \(T_{\rm fo}\), the normalization of the initial entropy density and the normalization constants of each species, are calibrated on a single event of the 0--5\% class. With the same parameters, the 40--50\% class is a genuine prediction, which we compute from an ensemble of 10 fluctuating TRENTo events, each evolved independently with NASIC up to freeze-out. As shown in Figs.~\ref{Transverse_momentum_figure} and \ref{v2_figure}, BDNK theory in frame 1 describes the spectra with \(\Delta = 13.3\%\) in the 0--5\% class and \(18.8\%\) in the 40--50\% class, and the elliptic flow \(v_2\{\mathrm{SP}\}\) in the 40--50\% class with \(\Delta^{v_2} = 14.2\%\). DNMR theory yields a description of comparable quality, with \(\Delta = 15.5\%\) and \(19.2\%\) for the spectra and \(\Delta^{v_2} = 10.3\%\) for the elliptic flow. %
We emphasize that we have included the viscous corrections to the Cooper--Frye integral, Eq.~\eqref{eq:deltaf_shear}, which are relevant to obtain a sufficiently low \(v_2\) at high \(p_T\).

\textit{Sensitivity to the regulators.} In BDNK theory the regulators are the frame-dependent terms, while in DNMR theory this role is played by the relaxation time $\tau_\pi$: although it can be interpreted as a genuine second-order coefficient, in heavy-ion phenomenology it acts as a regulator of a description whose aim is to capture first-order physics. We double the regulators of each theory, multiplying both coefficients $a_1$ and $a_2$ of frame 1 by 2 in BDNK theory (frame 2), and only the shear relaxation time $\tau_\pi$, not the bulk one $\tau_\Pi$, in DNMR theory. We find that the spectra depend on the regulator about 2.2 times more strongly in DNMR theory than in BDNK theory in the 0--5\% class, and about 6.5 times more strongly in the 40--50\% class. This ratio therefore grows as the size of the system decreases.
 For the elliptic flow, quantified with a different measure, the corresponding factor is 3.3. In all cases, the results of DNMR theory depend considerably more on its regulator than those of BDNK theory on the choice of frame, which makes relativistic Navier--Stokes theory a more robust and predictive framework.

Since the dependence on the regulator is larger in DNMR theory, a natural way to reduce it is to decrease $\tau_\pi$, thereby suppressing the second-order effects. We have performed this exercise in all cases, for the spectra in both centrality classes and for the elliptic flow, comparing DNMR theory with $2\tau_\pi$, $\tau_\pi$ and $\tau_\pi/2$ to BDNK theory in both frames. In all of them, going from $2\tau_\pi$ to $\tau_\pi$ brings DNMR theory closer to relativistic Navier--Stokes theory, and going further to $\tau_\pi/2$ brings it closer still: with respect to frame 1, the difference decreases from $8.9\%$ to $3.2\%$ for the spectra in the 0--5\% class, from $17.2\%$ to $6.2\%$ in the 40--50\% class, and from $7.5\%$ to $2.4\%$ for the elliptic flow.
Finally, the large second-order effects found in Ref.~\cite{Bea:2025eov} are specific to the minimal MIS theory used there, and are largely compensated in DNMR theory by the additional second-order terms (App.~\ref{sec:minimalMIS}).

\textit{Causality violations.} This route, however, collides with causality. We have evaluated the nonlinear causality conditions of DNMR theory at every point of the evolutions of event A, in the 0--5\% class, and event B, in the 40--50\% class, both for $\tau_\pi$ and for $\tau_\pi/2$ (Sec.~\ref{sec:causality}, Figs.~\ref{DNMR_violations_event_A} and~\ref{DNMR_violations_event_B}). Already for $\tau_\pi$, the conditions are violated in a sizable part of the fireball at early times: in event A, in $16\%$ of the region inside the freeze-out surface at $\tau_0$, decreasing to $4\%$ at $5$~fm/$c$, and in event B, in $33\%$ at $\tau_0$ and still $16$--$22\%$ between $2$ and $4$~fm/$c$. The violations thus grow as the size of the system decreases. 
Reducing the relaxation time to $\tau_\pi/2$, the natural step to suppress second-order effects, makes the violations dramatically worse: the violated fraction reaches $85\%$ at $5$~fm/$c$ in event A and $97\%$ at $3$~fm/$c$ in event B, and in both events causality is violated in the whole region inside the freeze-out surface at late times, from $8$~fm/$c$ in event A and from $4$~fm/$c$ in event B. DNMR theory therefore faces a genuine tension: getting deeper into the effective-field-theory regime by reducing its regulator drives the evolution into acausal regimes, all the more so in smaller systems. BDNK theory is free of this tension, since it is causal by construction throughout the evolution.

The violations of the causality and well-posedness conditions reported above should be interpreted with care. When they are violated, it could happen that either the conditions of well-posedness fail, or the conditions of causality fail, or both fail. If the conditions for well-posedness fail, the solution cannot be trusted. But if only the conditions of causality fail, and not that of well-posedness, we would like to clarify that this does not imply that signals actually propagate faster than light, but only that subluminal propagation is no longer guaranteed, and it may still happen to hold in a given evolution.
It is therefore conceivable that some regions marked as violating causality in the DNMR evolutions of Figs.~\ref{DNMR_violations_event_A} and~\ref{DNMR_violations_event_B} do not affect the physical results. This does not mean that such violations can be ignored: it means that each DNMR evolution must be examined case by case, checking first whether well-posedness holds, since otherwise the solution is not reliable, and then, where causality is not guaranteed, whether superluminal propagation actually occurs. The great advantage of BDNK theory in the frames considered here is that none of this is needed, since both causality and well-posedness are guaranteed for every evolution. Throughout this work, following common usage in the literature, we refer to the failure of these conditions as causality violations. This is an abuse of language: it should be understood in the sense discussed above, namely that causality is not guaranteed, or that well-posedness is violated.

\textit{Implications for observables and the extraction of viscosities.} The sensitivity to the regulators translates into an uncertainty in any observable computed with either theory, and this uncertainty is expected to grow as the size of the system decreases. While we do not quantify it for all observables, we do so for the extraction of the shear viscosity from the elliptic flow. For a representative event of the 40--50\% class, doubling $\tau_\pi$ in DNMR theory changes the elliptic flow by roughly the same amount as a $10\%$ change of the shear viscosity, whereas changing the frame in BDNK theory corresponds to a change of about $4\%$. Relativistic Navier--Stokes theory thus allows the shear viscosity to be extracted from data with a smaller regulator uncertainty. 

As heavy-ion phenomenology moves towards higher precision, observables sensitive to fluctuations and smaller collision systems, this uncertainty becomes increasingly relevant, and a causal first-order formulation, in which it is substantially reduced and causality is guaranteed by construction, provides a natural framework to control it.

\textit{Smaller systems: Xe--Xe collisions.} To assess whether these features become more pronounced in smaller systems, we have also considered central Xe--Xe collisions at $\sqrt{s_{\rm NN}}=5.44$~TeV. No parameter is adjusted to the Xe--Xe data: all parameters are taken from the Pb--Pb calibration, with the normalization of the initial entropy density scaled to the collision energy.
Even so, BDNK theory describes the measured spectra with a quality comparable to that obtained for Pb--Pb collisions. Moreover, the ratio between the sensitivities of DNMR and BDNK theories to their regulators increases from 2.2 in central Pb--Pb collisions to 3.3 in central Xe--Xe collisions, and the fraction of the fireball where the causality conditions of DNMR theory are violated increases, at $\tau=3$~fm/$c$, from $9.5\%$ to $13.8\%$. These results confirm that the limitations of DNMR theory are accentuated in smaller systems.

\textit{Future directions.} The results of this work open several avenues. First, a Bayesian analysis of the QCD transport coefficients based on relativistic Navier--Stokes theory, along the lines of previous studies based on MIS-type hydrodynamics~\cite{JETSCAPE:2020shq,JETSCAPE:2020mzn,Nijs:2020ors,Nijs:2020roc}. Since the observables are less sensitive to the regulator in BDNK theory, such an analysis could yield transport coefficients with a reduced systematic uncertainty and reduce the degeneracy between the shear viscosity and the second-order sector. 
Second, a systematic study of further observables and of their sensitivity to the regulators of both theories, including observables sensitive to event-by-event fluctuations, such as $v_2\{4\}/v_2\{2\}$, the distributions of flow coefficients and their correlations with the mean transverse momentum, as well as higher harmonics such as $v_3$ and $v_4$, which probe smaller length scales. 
Third, a more complete characterization of the second-order sector, including variations of the bulk relaxation time and its associated coefficients, other hydrodynamic frames, including type-I frames~\cite{Bea:FrameRobustness}, other formulations of the Israel--Stewart class, and alternative prescriptions for the viscous corrections at particlization, including the bulk viscous correction. 
Fourth, the inclusion of further ingredients of realistic simulations, such as resonance decays, a hadronic afterburner and pre-equilibrium initial conditions such as IP-Glasma~\cite{Schenke:2018fci}, which can also provide the initial time derivatives required by BDNK theory, in order to test whether the differences between both theories persist at a more refined level. 
Fifth, the extension to even smaller systems, such as light-ion and proton--nucleus collisions. The larger gradients in these systems may strengthen the tension between causality and the control of the gradient expansion in DNMR theory, as already suggested by the comparison between Xe--Xe and Pb--Pb collisions, while BDNK theory remains causal and well posed by construction. Finally, the inclusion of a conserved baryon current and the extension to $(3+1)$-dimensional evolutions would allow the application of this framework to the beam-energy-scan programs and to the forthcoming experiments at FAIR and NICA.

\section*{Acknowledgments}
I thank Jorge Casalderrey-Solana, Pavel Kovtun, Raimon Luna and \'Angel Paredes
for very useful discussions. 
I acknowledge support by the Beatriu de Pin\'os postdoctoral program under the Ministry
of Research and Universities of the Government of Catalonia (2022 BP 00225).
This work was also supported by grant ED431B 2024/42 (Consellería de Cultura, Educación, Formación Profesional y Universidades, Xunta de Galicia).
This publication is part of the R\&D\&i projects
PID2022-136224NB-C21, PID2022-136224NB-C22,
PID2025-172448NB-I00 and PID2025-169343NB-C21,
funded by MICIU/AEI/10.13039/501100011033. 

\paragraph{Use of AI tools.} The code NASIC and the simulation framework were developed by the author following Ref.~\cite{Bea:2025eov}. In the preparation of this work, mainly in its final stage, I used the large language model Claude Opus 5.5 (Anthropic). It was used to draft and edit parts of the text; to write and debug Mathematica code for the post-processing of the simulations, including the computation of the differences, ratios and tables reported here, and for the construction of the figures; to review parts of the simulation and analysis codes; and as an interlocutor in discussions on the interpretation of the results and on some theoretical aspects. All text, code and results were checked by the author, who takes full responsibility for the content of this paper.

\begin{appendix}

\addcontentsline{toc}{section}{Appendices}

\section{Numerical method and validation tests of \textsc{NASIC}}
\label{sec:AppendixA}

\paragraph{Resolution independence of the physical results.}
Before testing the convergence order of the scheme, we verify that the physical observables do not change when the resolution is increased.
We therefore repeat the evolutions used to describe the data on finer grids and compare the resulting spectra and elliptic flow.

For the event of the 0--5\% class, increasing the grid from $400\times400$ to $500\times500$ points changes the spectra of BDNK theory and of DNMR theory with $2\tau_\pi$ by less than 0.01\%. In contrast, DNMR theory with $\tau_\pi$ and $\tau_\pi/2$ is not converged on the $400\times400$ grid: the spectra change by 7\% and about 270\%, respectively, between $400\times400$ and $500\times500$ points, while for $\tau_\pi/2$ the change between $450\times450$ and $500\times500$ points is below 1\%. All results for this class are therefore obtained on a $500\times500$ grid. For the events of the 40--50\% class, increasing the grid from $300\times300$ to $400\times400$ points changes the spectra by less than 0.2\% for BDNK theory and DNMR theory with $2\tau_\pi$ and by less than 0.8\% for DNMR theory with $\tau_\pi$, and $v_2$ by less than 0.6\% in all three cases. All results for this class are therefore obtained on a $400\times400$ grid. For DNMR theory with $\tau_\pi/2$, the changes between $300\times300$ and $400\times400$ points are larger, but additional evolutions on a $350\times350$ grid show changes below $0.3\%$ between $350\times350$ and $400\times400$ points, confirming that the results on the $400\times400$ grid are converged. Frame 2 is numerically more demanding than frame 1: for the event of the 0--5\% class, the evolution on the $450\times450$ and $500\times500$ grids required increasing the regulator to $\epsilon_{\rm reg}=10^{-4}\epsilon_{\rm max}$ and the Kreiss--Oliger coefficient to $\sigma_{\rm KO}=0.6$. Unlike frame 1, frame 2 is not sharply causal (see below Eq.~\eqref{sharply_causal_frame2}), and we suggest that this may make it less suited to capture the steep fronts that form at the edge of the fireball, since smooth shock profiles of arbitrary strength are guaranteed only in sharply causal frames~\cite{Bea:2023rru,Pandya:2021ief}.

\paragraph{Convergence order.} To assess the accuracy of the numerical scheme, we consider three evolutions with the same initial data on grids of $N_1\times N_1$, $N_2\times N_2$ and $N_3\times N_3$ points, $N_1<N_2<N_3$, in the same box and with the time step proportional to the grid spacing. If the three values of $N$ are multiples of a common integer $n$, the three grids share $n\times n$ points and the three evolutions share a common set of time slices, so that the solutions can be compared without interpolation. We denote by $q_{A}^{(N)}$ the evolved variable $A$ on the grid with $N\times N$ points, and define the convergence order $\mathcal{Q}(\tau)$ through
\begin{equation}
\frac{\sum_A\sum_{i,j}\big|q_{A}^{(N_1)}-q_{A}^{(N_2)}\big|}{\sum_A\sum_{i,j}\big|q_{A}^{(N_2)}-q_{A}^{(N_3)}\big|}
=\frac{N_1^{-\mathcal{Q}}-N_2^{-\mathcal{Q}}}{N_2^{-\mathcal{Q}}-N_3^{-\mathcal{Q}}}\,,
\label{eq:convergence_order}
\end{equation}
where the sums run over all evolved variables and over the common grid points at a given time $\tau$. For a scheme of order $p$, the numerical error scales as $\Delta x^p$, so that $\mathcal{Q}=p$; for $N_2=2N_1$ and $N_3=4N_1$, Eq.~\eqref{eq:convergence_order} reduces to $\mathcal{Q}=\log_2$ of the left-hand side. With sixth-order finite differences in space and a fourth-order time integrator, a Runge--Kutta start followed by a fourth-order Adams--Bashforth scheme, the expected convergence order is the lowest of the two, that is, $4$.

\begin{figure}[t]
\centering
	{\includegraphics[width=0.495\textwidth]{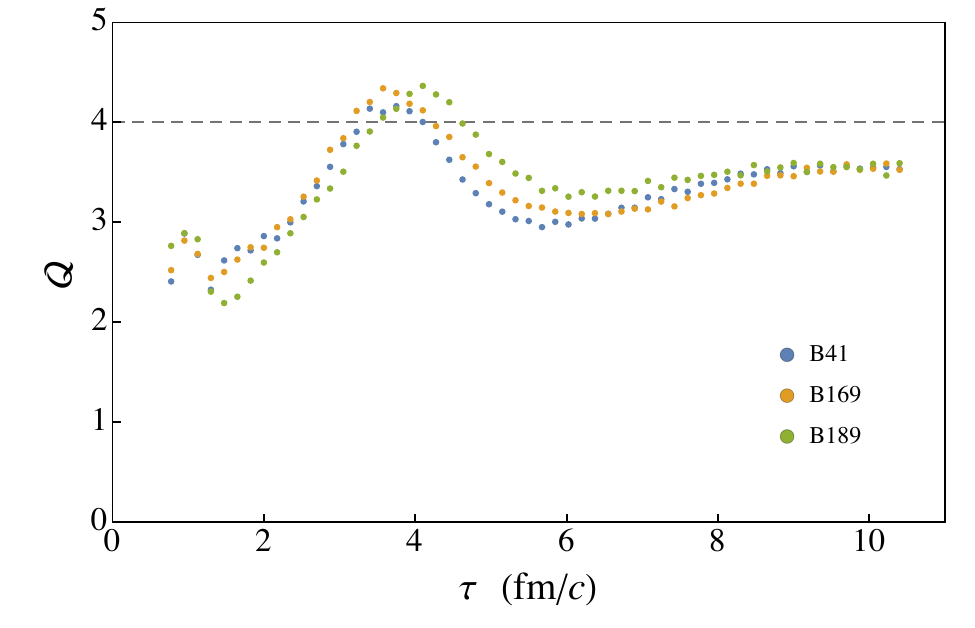}}
\caption{Convergence order $\mathcal{Q}$, Eq.~\eqref{eq:convergence_order}, for the BDNK evolutions in frame~1 of events 41, 169 (event B) and 189 of the 40--50\% class, obtained from evolutions with $N=300$, 400 and 500 grid points. The dashed line indicates the expected order, $\mathcal{Q}=4$.}
\label{fig:convergence}
\end{figure}

\paragraph{Convergence test on a realistic event.} We apply this test to the BDNK evolutions in frame~1 of three events of the 40--50\% class, events 41, 169 (event B) and 189, on grids with $N=300$, $400$ and $500$ points in the box $|x|,|y|\le17.5$~fm and the same absolute value of the regulator $\epsilon_{\rm reg}$. The three grids share $100\times100$ points, every third, fourth and fifth point, respectively, and the common time slices are every third, fourth and fifth time step. Figure~\ref{fig:convergence} shows $\mathcal{Q}$ from the initial time to $\tau=11$~fm/$c$, covering the whole evolution up to freeze-out. The three events behave very similarly. At early times, $\tau\lesssim2$~fm/$c$, where the gradients of the fluctuating initial state are largest, $\mathcal{Q}\approx2.3$--$2.9$; it then increases to $\mathcal{Q}\approx4$ around $\tau\simeq3$--$4$~fm/$c$, and settles at $\mathcal{Q}\approx3$--$3.5$ for the rest of the evolution. The solution therefore converges throughout the evolution, with an order somewhat below the formal value, which we attribute to the steep gradients of the realistic, fluctuating system, not fully in the asymptotic regime at these resolutions.

\begin{figure}[t]
\centering
	{\includegraphics[width=\textwidth]{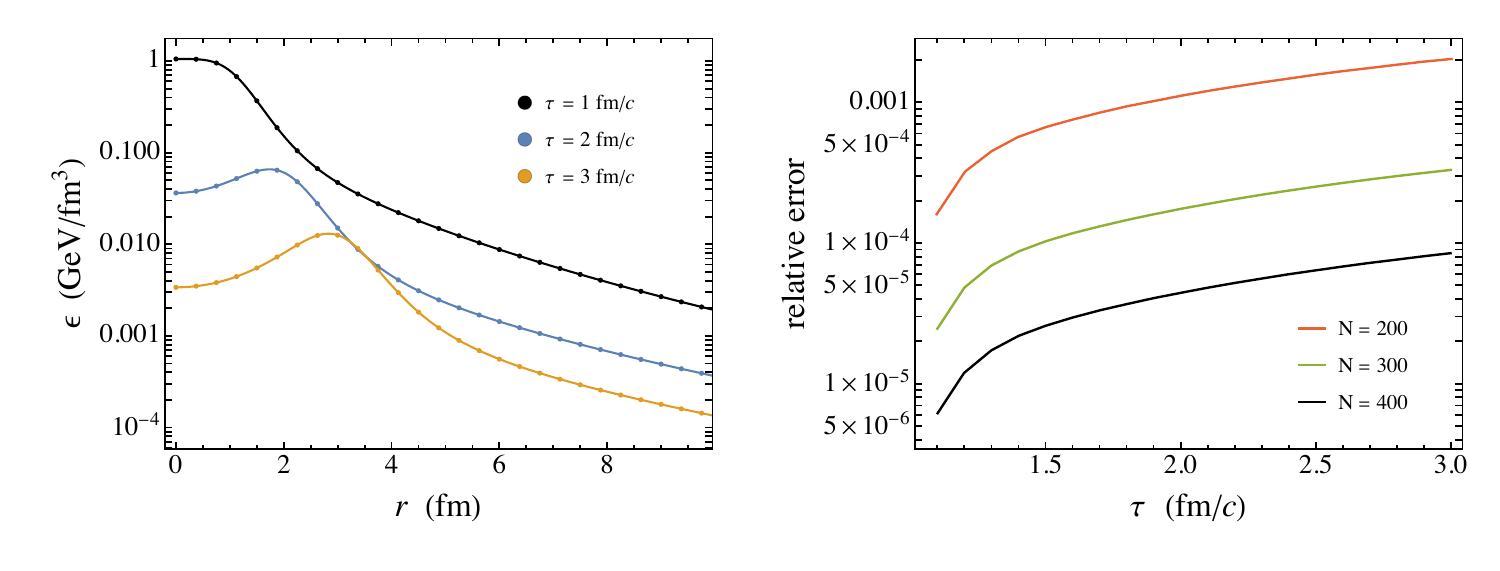}}
\caption{Gubser-flow test, for $q=1$~fm$^{-1}$, $\eta/s=1/(4\pi)$ and frame~1. Left: energy density along a radial line at $\tau=1$, 2 and 3~fm/$c$, obtained with \textsc{NASIC} on a $400\times400$ grid (points) and from the semi-analytic solution (lines). Right: relative $L^1$ difference between the numerical and semi-analytic solutions within $r\le8$~fm, summed over the energy density and the radial velocity, as a function of time, for $N=200$, 300 and 400 grid points.}
\label{fig:gubser}
\end{figure}

\paragraph{Gubser flow.} As a further test, we consider Gubser flow, a standard benchmark in hydrodynamic simulations of heavy-ion collisions: a boost-invariant and axially symmetric flow of a conformal fluid~\cite{Gubser:2010ze}, for which the equations of motion reduce to an ordinary differential equation that can be solved to high accuracy. This test is restricted to a conformal theory and to a smooth solution, and is in this sense less demanding than the convergence test on a realistic, fluctuating event presented above. The symmetry of the flow is made manifest by the de Sitter coordinates $(\rho,\theta)$, related to the Milne coordinates through
\begin{equation}
\sinh\rho=-\frac{1-q^2\tau^2+q^2r^2}{2q\tau}\,,\qquad
\tan\theta=\frac{2qr}{1+q^2\tau^2-q^2r^2}\,,
\end{equation}
where $r$ is the transverse radius and $q$ sets the transverse size of the system. In these coordinates the fluid is at rest, and the BDNK equations reduce to a second-order ordinary differential equation in $\rho$ for the temperature $\hat T(\rho)$, which we solve numerically. The solution in Milne coordinates follows from a Weyl rescaling, $T(\tau,r)=\hat T(\rho)/\tau$, with the radial velocity $u^r=\sinh\kappa$, where
\begin{equation}
\tanh\kappa=\frac{2q^2\tau r}{1+q^2\tau^2+q^2r^2}\,.
\end{equation}
We consider a conformal equation of state, $\epsilon=s^{4/3}$, with $\eta/s=1/(4\pi)$, $\zeta=0$ and frame~1, and take $q=1$~fm$^{-1}$ and $T=0.4$~GeV at the centre at $\tau_0=1$~fm$/c$, with the remaining free datum of the second-order equation chosen such that $\mathcal A=0$ at the centre. We use the energy density, the velocity and their time derivatives obtained from this solution at $\tau_0$ as initial data for \textsc{NASIC}, on grids with $N=200$, 300 and 400 points in the box $|x|,|y|\le15$~fm. Figure~\ref{fig:gubser} compares the numerical evolution with the semi-analytic solution up to $\tau=3$~fm/$c$. The numerical solution follows the Gubser solution throughout the evolution: the relative $L^1$ difference within $r\le8$~fm, summed over the energy density and the radial velocity, is $2.0\times10^{-3}$, $3.3\times10^{-4}$ and $8.5\times10^{-5}$ at $\tau=3$~fm/$c$ for $N=200$, 300 and 400, respectively. This corresponds to convergence orders of 4.5 and 4.7, consistent with the fourth-order time integration and sixth-order spatial discretization of the scheme.

\paragraph{Relation to previous work.} \textsc{NASIC} builds upon the code introduced in Ref.~\cite{Bea:2025eov}, developed for axially symmetric $(1+1)$-dimensional evolutions. Besides extending it to full $(2+1)$-dimensional transverse dynamics, we have optimized and extensively tested the numerical implementation, as described in Sec.~\ref{sec:NASIC} and in this appendix.

\paragraph{Finite differences versus conservative methods.} Numerical simulations of relativistic hydrodynamics commonly employ conservative, flux-based methods. These are required in ideal hydrodynamics, where shock waves appear as discontinuities, but not in viscous theories with well-behaved dynamics, in which viscosity smooths out shock waves over a finite width. This is the case of BDNK theory in sharply causal frames, for which shock waves are smooth~\cite{Freistuhler:2021lla,Pandya:2021ief,Bea:2023rru}, whereas in second-order theories such as Müller--Israel--Stewart smooth shock profiles may fail to exist for sufficiently strong shocks~\cite{Olson:1990pnz}. Finite-difference methods are therefore well suited to the problem at hand, and conservative methods become optional rather than necessary. In the evolutions of the quark--gluon plasma performed in this work, all features of the solutions are indeed smooth and well resolved, as confirmed by the convergence tests above. This differs from other systems, such as neutron stars, where sharp features like the stellar surface make conservative methods necessary~\cite{Shum:2025jnl}. Finite differences are, in addition, computationally cheaper, since they avoid the recovery of the primitive variables from the conserved ones required at every step by conservative methods.

\paragraph{Numerical regulation of the dilute periphery.}
Numerical implementations of second-order viscous hydrodynamics used in heavy-ion phenomenology commonly include regulators that rescale the dissipative quantities when they become large compared with the ideal part of the energy-momentum tensor~\cite{Shen:2014vra,Du:2019obx}. In MUSIC, for instance, the shear stress tensor and the bulk viscous pressure are artificially reduced in regions of very low energy density when their ratio to $\epsilon+P$ exceeds a prescribed threshold~\cite{Chiu:2021muk}. These regulators typically act in the dilute periphery of the fireball, where hydrodynamics is not expected to apply but the equations are still solved. We emphasize that, in the current version of NASIC, no regulation of this kind is used, and in the simulations presented in this work, for both BDNK and DNMR, the dissipative quantities are evolved exactly as dictated by the equations of motion. We find that the BDNK evolutions run stably without any regulation, whereas the DNMR evolutions are more prone to numerical failure in the dilute periphery, in particular for larger relaxation times.

\section{Details on initial data}
\label{app:trento_smooth}

The initial time derivatives of the velocity, Eqs.~\eqref{Initial_data_boost_inv1}, are proportional to $\partial_i\epsilon/(\epsilon+p)$, a relative gradient that remains of order one wherever the profile has a jump or a kink, regardless of how small $\epsilon$ is there. Since our scheme uses sixth-order finite differences, the initial data must be smooth to high order over the whole grid, including the dilute edges of the fireball. We summarize here the steps that ensure this; all tests refer to event A.

\paragraph{TRENTo profiles.} The number of participants $N_{\rm part}$ is the number of nucleons of either nucleus that undergo at least one inelastic collision, and the eccentricities of the initial entropy profile are
\begin{equation}
\varepsilon_n = \frac{\left| \int r^n e^{in\phi}\, s_{\rm TR}(x,y)\, dx\, dy \right|}{\int r^n\, s_{\rm TR}(x,y)\, dx\, dy} ,
\end{equation}
where $r$ and $\phi$ are polar coordinates centred at the entropy-weighted centre of the profile. In TRENTo, the thickness function of each nucleon is a Gaussian of width $w$, and the entropy deposition is the generalized mean of the participant thicknesses of the two nuclei, which for $p=0$ reduces to $s_{\rm TR}\propto\sqrt{T_A T_B}$. Two numerical simplifications of the default implementation make the profiles non-smooth. First, the Gaussian of each nucleon is truncated at five widths (\texttt{max\_radius\_widths} $=5$ in \texttt{nucleon.cxx}), which for $p=0$ produces jumps of $\sim10^{-3}$ of the maximum at the edge of the overlap region. Second, the exponential is evaluated with a tabulated approximation (\texttt{FastExp}), which is discontinuous, with relative jumps of order $10^{-4}$ throughout the profile. We set \texttt{max\_radius\_widths} $=10$ and replaced \texttt{FastExp} by \texttt{std::exp} in \texttt{nucleon.h}, leaving \texttt{max\_impact\_widths}, which enters the calibration of the inelastic cross section, unchanged. With the same random seed, the modified code generates the same events, with identical nucleon positions, impact parameters and numbers of participants, while the total entropy and the eccentricities change only at the level of $10^{-4}$. Table~\ref{tab:trento_convergence} shows the self-convergence order of the sixth-order finite-difference derivatives of the initial data,
\begin{equation}
\mathcal{O}=\log_2\frac{\|f_{4h}-f_{2h}\|_1}{\|f_{2h}-f_{h}\|_1}\,,
\label{conv_order}
\end{equation}
computed on three nested grids and evaluated at the points of the coarsest one. With the default profiles the order is $\approx4$ or lower, and $\partial_\tau u^x$ does not converge once the edge of the overlap region is included; with the modified profiles all quantities converge with order between 5.4 and 5.9 in the whole domain, close to the formal order of the scheme.

\begin{table}[h]
\centering
\begin{tabular}{l ccc ccc}
\hline\hline
 & \multicolumn{3}{c}{Default TRENTo} & \multicolumn{3}{c}{Modified TRENTo} \\
 & $R=3$~fm & $R=6$~fm & all & $R=3$~fm & $R=6$~fm & all \\
\hline
$\partial_x s_{\rm TR}$ & 3.98 & 3.92 & 3.19 & 5.53 & 5.38 & 5.37 \\
$\partial_x \epsilon$ & 4.05 & 4.21 & 3.98 & 5.55 & 5.46 & 5.46 \\
$\partial_\tau u^x$ & 4.14 & $-0.27$ & $-0.12$ & 5.50 & 5.45 & 5.93 \\
\hline\hline
\end{tabular}
\caption{Self-convergence order, Eq.~\eqref{conv_order}, of sixth-order finite-difference derivatives on the initial time slice of event A, computed from grids with spacings $0.05$, $0.1$ and $0.2$~fm, within the region $|x|,|y|\le R$.}
\label{tab:trento_convergence}
\end{table}

\paragraph{Equation of state.} With smooth profiles, the equation of state becomes the limiting factor. In the dilute edges of the fireball the energy density falls steeply, $|\partial_x\ln\epsilon|\sim10$~fm$^{-1}$, so any structure of the equation of state at low energy densities is compressed into a few hundredths of a fermi. A continuation that is smooth in the mathematical sense is therefore not sufficient: it must also have moderate high-order derivatives. With the analytic blend of Eq.~\eqref{EoS_blend}, the initial $\partial_\tau u^x$ converges with order 5.7--6.0 in all regions, including the dilute edges, as for a conformal equation of state, whereas a polynomial continuation matching HotQCD with seven continuous derivatives reduces the order to $\approx4$ around the junction. On the production grid, with spacing $0.025$~fm, the error of the initial data is of order $10^{-8}$ in the region inside the freeze-out surface.

\paragraph{Transfer to the hydrodynamic grid.} The hydrodynamic grid need not coincide with the TRENTo grid. We interpolate the TRENTo profile $s_{\rm TR}$, padded with zeros outside the TRENTo box, with a seventh-order B-spline, which is continuous with its first six derivatives, and compute the energy density and its initial time derivatives on the hydrodynamic grid with the same finite differences used in the evolution. A piecewise polynomial interpolation of the same order, the default in common interpolation routines, is only continuous, and its derivatives jump at every TRENTo grid point. The relative interpolation error in $s_{\rm TR}$ is $\sim10^{-11}$, and the convergence orders of the initial data are preserved within $0.1$ after the transfer.

\section{Phenomenology: Additional details}
\label{Appendix_pheno}

\begin{figure}[thbp]
 \centering
 	{\includegraphics[width=0.99\textwidth]{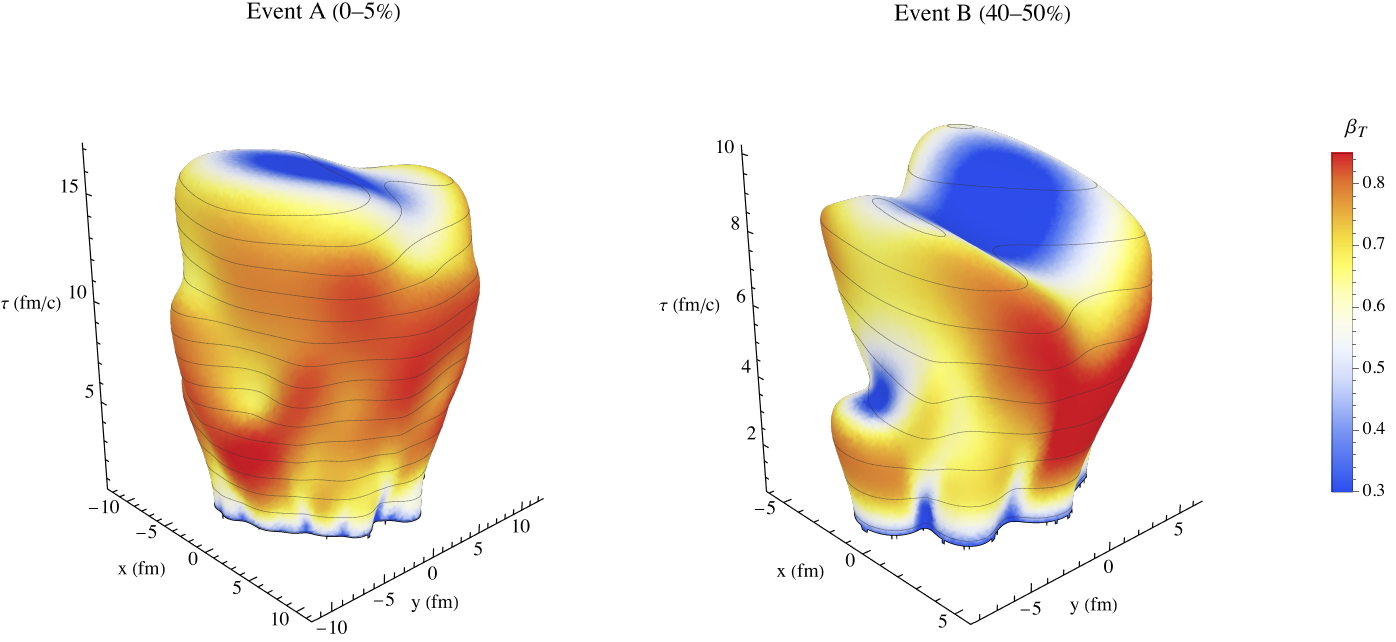}}
\caption{Freeze-out hypersurfaces of events A (left) and B (right), evolved with BDNK theory in frame~1 and reconstructed with the Cornelius algorithm. The color indicates the transverse velocity $\beta_T$ of each surface element.}
 	\label{Freezout_surface_cornellius}
 \end{figure}

\paragraph{Freeze-out surfaces.} Figure~\ref{Freezout_surface_cornellius} shows the freeze-out hypersurfaces $\epsilon=\epsilon_{\rm fo}$ of events A and B, evolved with BDNK theory in frame~1 and reconstructed with the Cornelius algorithm, as described in Sec.~\ref{sec:cornelius}. The color indicates the transverse velocity $\beta_T$ of each surface element. 
In event B, the almond-shaped initial profile, elongated along $y$, develops larger velocities along $x$, where the pressure gradients are steeper.

\begin{figure}[thbp]
	\centering
		{\includegraphics[width=0.99\textwidth]{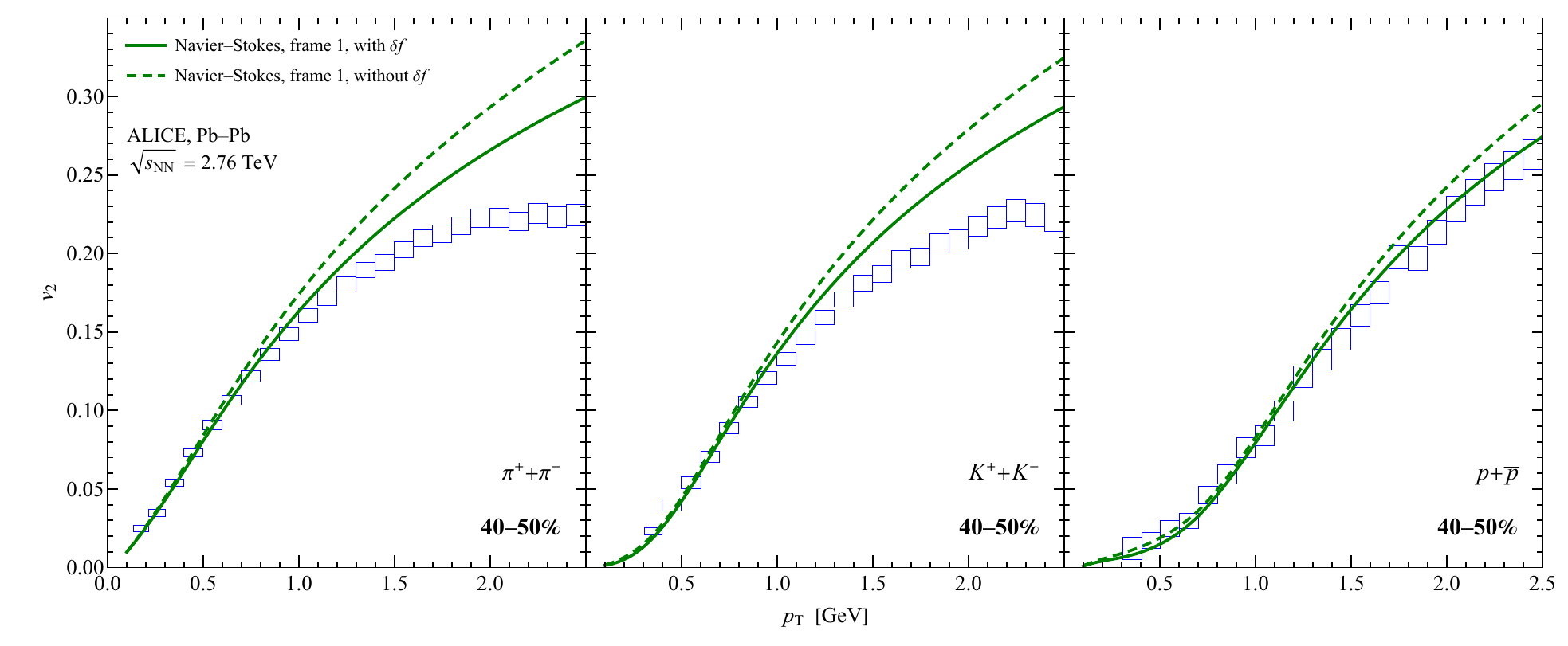}} 
	\caption{Effect of the shear viscous correction to the distribution function, Eq.~\eqref{eq:deltaf_shear}, on the elliptic flow $v_2\{\rm SP\}(p_T)$ of pions (left), kaons (center) and protons (right) in the 40--50\% class, for relativistic Navier--Stokes (BDNK) theory in frame 1, with (solid) and without (dashed) the correction, averaged over the 10 events of the ensemble. Boxes: ALICE data~\cite{ALICE:2014wao}, with total uncertainties.}
	\label{fig:deltaf}
\end{figure}

\paragraph{Viscous correction to the distribution function.} Figure~\ref{fig:deltaf} shows the effect of the shear viscous correction to the distribution function, Eq.~\eqref{eq:deltaf_shear}, on the elliptic flow of pions, kaons and protons in the 40--50\% class. We illustrate it for relativistic Navier--Stokes (BDNK) theory in frame 1, averaged over the 10 events of the ensemble. The correction reduces $v_2$, and its effect grows with $p_T$: it amounts to 4--6\% at $p_T=1$~GeV and to 6--9\% at $p_T=2$~GeV, larger for lighter hadrons, which brings the calculation closer to the data at large $p_T$. The effect is similar in frame 2, while in DNMR theory it is larger, up to 13\% at $p_T=2$~GeV, consistent with the larger contribution of $\delta f$ to the regulator dependence of the elliptic flow discussed in Sec.~\ref{sec:sensitivity}.

\paragraph{Back to Landau frame: details.} In the type-II frames considered in this work, the frame-dependent terms $\mathcal A$ and $\mathcal Q^\mu$ are of second order on shell, so the evolved $\epsilon$ and $u^\mu$ already admit, to first order, the interpretation of the Landau-frame energy density and fluid velocity. Mapping them back to the Landau frame, Eq.~\eqref{Landau_matching}, is therefore not required by the effective theory. In practice, however, the terms $\mathcal A$ and $\mathcal Q^\mu$, although formally of second order, are not negligible at the level of precision of a phenomenological analysis. To illustrate this, we compute the spectra and the elliptic flow of event 41 of the 40--50\% class in frames 1 and 2, either with the evolved fields or after mapping them back to the Landau frame. The table below lists the differences $\Delta$, Eq.~\eqref{eq:Delta_rms}, and $\Delta^{v_2}$, Eq.~\eqref{eq:Delta_v2}, between both frames, the latter without the viscous correction to the distribution function.

\begin{center}
\begin{tabular}{lc@{\hspace{2em}}cccc}
\hline\hline
Event 41, frame 2 vs frame 1 & $\Delta$ [\%] & $\Delta_\pi$ [\%] & $\Delta_K$ [\%] & $\Delta_p$ [\%] & $\Delta^{v_2}$ [\%] \\
\hline
Evolved fields & \textbf{5.6} & 5.5 & 5.3 & 6.0 & 2.5 \\
Mapped back to the Landau frame & \textbf{0.9} & 0.9 & 0.8 & 1.1 & 0.6 \\
\hline\hline
\end{tabular}
\end{center}

Mapping the fields back to the Landau frame reduces the frame dependence of the spectra from 5.6\% to 0.9\%, and that of the elliptic flow from 2.5\% to 0.6\%. The prediction of the theory for the physical fields is given by the Landau-frame quantities, and including this mapping is therefore necessary for a precise comparison with data.

\section{Minimal MIS theory}
\label{sec:minimalMIS}

In Ref.~\cite{Bea:2025eov}, the first description of experimental data using BDNK theory was presented, for central, axially symmetric collisions, and relativistic Navier--Stokes theory was compared with a minimal version of MIS theory. In this theory, only the relaxation terms of Eqs.~\eqref{eq:DNMR_bulk} and~\eqref{eq:DNMR_shear} are kept, with $\tau_\pi$ and $\tau_\Pi$ given by Eq.~\eqref{eq:relaxation_times}, while all other second-order coefficients are set to zero, $\delta_{\Pi\Pi}=\lambda_{\Pi\pi}=\delta_{\pi\pi}=\tau_{\pi\pi}=\varphi_7=\lambda_{\pi\Pi}=0$. The second-order terms were found to be large, of the order of the first-order viscous stress, so that the two theories differed considerably, and halving $\tau_\pi$ reduced the deviation from Navier--Stokes theory by about a factor of two, as expected within the effective theory. In the present work, instead, DNMR theory and relativistic Navier--Stokes theory yield comparable results. In this appendix we show that the large deviations of Ref.~\cite{Bea:2025eov} are a consequence of using the minimal theory, in which the second-order terms are much larger than in DNMR theory, because the cancellations among them that occur in the complete theory are absent.

For minimal MIS theory, with no conserved charge, $c_s^2\ge0$ and $\zeta/\tau_\Pi\ge0$, the full set of causality conditions of Ref.~\cite{Cordeiro:2026jle} is equivalent to the single condition
\begin{equation}
\left(\epsilon+p+\Pi+\Lambda_1\right)\left(1-c_s^2\right)\;\ge\;
\frac{4\eta}{3\tau_\pi}+\frac{\zeta}{\tau_\Pi}\,.
\label{eq:MIScausality}
\end{equation}
This condition is sufficient because, when it holds, every inequality of Ref.~\cite{Cordeiro:2026jle} is satisfied, and necessary because, when it fails, at least one of them is violated. In particular, Eq.~\eqref{eq:MIScausality} implies $\epsilon+p+\Pi+\Lambda_1>0$. Only the smallest eigenvalue $\Lambda_1$ enters: the characteristic velocities are largest in the direction where the effective enthalpy $\epsilon+p+\Pi+\Lambda_a$ is smallest. With the relaxation times of Eq.~\eqref{eq:relaxation_times}, Eq.~\eqref{eq:MIScausality} becomes
\begin{equation}
\left(1+\frac{\Pi+\Lambda_1}{\epsilon+p}\right)\left(1-c_s^2\right)\;\ge\;
\frac{4}{15}+15\left(\frac{1}{3}-c_s^2\right)^2 .
\label{eq:causality_MUSIC}
\end{equation}
In equilibrium it reduces to the same condition as in DNMR theory, $2/15\le c_s^2\le 7/15$. Out of equilibrium, Eq.~\eqref{eq:causality_MUSIC} sets a lower bound on $(\Pi+\Lambda_1)/(\epsilon+P)$ that depends only on $c_s^2$. This bound is $-0.60$ in the conformal limit, $c_s^2\to1/3$, but only $-0.060$ at the minimum of $c_s^2$, because the bulk contribution $\zeta/\tau_\Pi=15(1/3-c_s^2)^2(\epsilon+p)$ grows as $c_s^2$ decreases. Since $\Lambda_1\le0$ always, and $\Pi<0$ in the crossover region where $\zeta/s$ peaks, violations of causality are most likely in this temperature range.

\begin{figure}[thbp]
\centering
	{\includegraphics[width=0.48\textwidth]{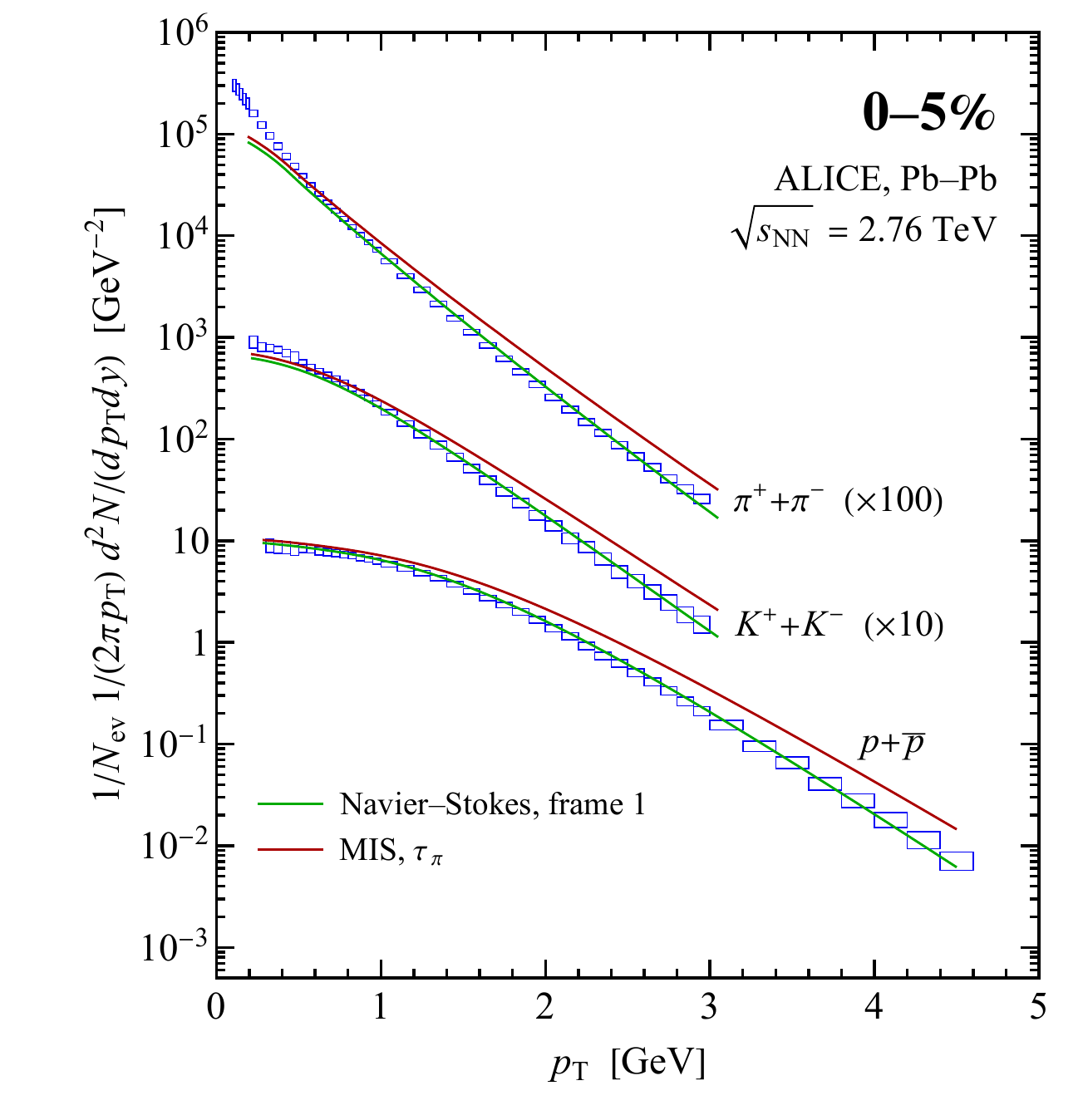}}
	\caption{Transverse-momentum spectra of pions, kaons and protons in the 0--5\% class for event A, obtained with relativistic Navier--Stokes (BDNK) theory in frame 1 (green) and with minimal MIS theory with relaxation time $\tau_\pi$ (red), with identical initial data, equation of state, transport coefficients and calibration. Boxes: ALICE data~\cite{ALICE:2013mez}, with total uncertainties.}
	\label{Transverse_momentum_MIS}
\end{figure}

To compare with the present results, we evolve event A of the 0--5\% class with minimal MIS theory, without assuming axial symmetry, using the same initial data, equation of state, transport coefficients and freeze-out prescription as for relativistic Navier--Stokes theory in frame~1. Figure~\ref{Transverse_momentum_MIS} shows the resulting spectra. In contrast with DNMR theory, whose spectra differ from those of relativistic Navier--Stokes theory by a few percent (Sec.~\ref{sec:sensitivity}), minimal MIS theory produces considerably harder spectra, which lie above the data and above the Navier--Stokes results at large $p_T$, most visibly for protons. The second-order terms of minimal MIS theory therefore modify the radial flow substantially, consistently with the large deviations found in Ref.~\cite{Bea:2025eov}.

The contrast with DNMR theory is the main point of this comparison. In DNMR theory the second-order terms are not small either: the evolved viscous stress exceeds its first-order value by about 50\% in event A and up to 80\% in event B (Sec.~\ref{sec:eft}). Their effect on the observables is, however, moderate. In minimal MIS theory, the deviation from first-order behaviour is larger and directly affects the observables. The difference originates in the additional second-order terms of DNMR theory, which largely cancel the relaxation term, so that the complete second-order theory remains close to its first-order limit, as we show below for Bjorken flow. Minimal MIS theory lacks these terms, and its second-order sector is therefore not suppressed. For this reason, minimal MIS theory is not a suitable framework for a quantitative description of the data, and the comparison of relativistic Navier--Stokes theory with second-order hydrodynamics must be performed with the complete DNMR theory, as done in this work.

\paragraph{Causality violations in minimal MIS theory.} We evaluate the nonlinear causality condition of minimal MIS theory, Eq.~\eqref{eq:MIScausality}, on the evolutions of events A and B, with the relaxation times~\eqref{eq:relaxation_times} and with $\tau_\pi$ reduced to $0.65\,\tau_\pi$. The results follow the same pattern as for DNMR theory, Sec.~\ref{sec:causality}, but the violations are larger. For the reference relaxation time, the condition is violated in a sizable part of the fireball, reaching a maximum of $38\%$ of the region inside the freeze-out surface at $\tau=3$~fm/$c$ in event A and $69\%$ at $\tau=2$~fm/$c$ in event B, compared with $16\%$ and $33\%$ in DNMR theory, and no violations remain from $\tau=8$~fm/$c$ on in both events. When $\tau_\pi$ is reduced to $0.65\,\tau_\pi$, the violations extend to most of the region inside the freeze-out surface, reaching $91\%$ at $\tau=12$~fm/$c$ in event A and $94\%$ at $\tau=4$~fm/$c$ in event B.

\paragraph{Second-order terms in Bjorken flow.}
The different behaviour of DNMR and minimal MIS theories can be understood in boost-invariant Bjorken flow of a conformal fluid, $p=\epsilon/3$, which captures the early, longitudinally dominated stage of the evolution, where the gradients are largest. With $\theta=\nabla\cdot u=1/\tau$ and $\phi\equiv\pi^{xx}=\pi^{yy}$, the energy equation reads
\begin{equation}
\frac{d\epsilon}{d\tau}=-\frac{\epsilon+p-2\phi}{\tau}\,,
\label{eq:bj_energy}
\end{equation}
and the shear relaxation equation becomes
\begin{equation}
\tau_\pi\frac{d\phi}{d\tau}+\phi=\frac{2\eta}{3\tau}
-\left(\delta_{\pi\pi}+\frac{\tau_{\pi\pi}}{3}\right)\frac{\phi}{\tau}
+\varphi_7\,\phi^2\,,
\label{eq:bj_mis}
\end{equation}
where the last two terms follow from $-\delta_{\pi\pi}\pi^{\mu\nu}\theta-\tau_{\pi\pi}\pi_\alpha^{\langle\mu}\sigma^{\nu\rangle\alpha}+\varphi_7\pi_\alpha^{\langle\mu}\pi^{\nu\rangle\alpha}$ in Bjorken flow, written in the conventions of MUSIC~\cite{Schenke:2010nt,Schenke:2010rr,Paquet:2015lta}, with mostly-minus metric and $\pi^{\mu\nu}=2\eta\sigma^{\mu\nu}$ to first order. Minimal MIS theory corresponds to $\delta_{\pi\pi}=\tau_{\pi\pi}=\varphi_7=0$, while DNMR theory, with the coefficients of Eq.~\eqref{eq:DNMR_coefficients}, has $\delta_{\pi\pi}=\tfrac43\tau_\pi$, $\tau_{\pi\pi}=\tfrac{10}{7}\tau_\pi$ and $\varphi_7=9/(70p)$, which is the complete conformal shear equation of MUSIC. 
Unlike in our $(2+1)$-dimensional simulations, here we keep $\varphi_7=9/(70p)$; setting $\varphi_7=0$ reduces the differences quoted below to $1.5\%$ between $\tau_\pi$ and $\tau_\pi/2$ and to $3\%$ with respect to Navier--Stokes theory, without changing the conclusions.
Relativistic Navier--Stokes theory in a conformal type-II frame reduces, with $\epsilon+p=\tfrac43\epsilon$, to
\begin{equation}
\frac{dE}{d\tau}=-\frac{4}{3\tau}\left(E-\frac{\eta}{\tau}\right),\qquad
E\equiv\epsilon+\eta\,a_1\!\left(\frac{\dot\epsilon}{\epsilon+p}+\frac1\tau\right),
\label{eq:bj_bdnk}
\end{equation}
where we consider $a_1=25/4$, the conformal limit of frame 1, Eq.~\eqref{sharply_causal_frame1}, and $a_1=4$, with the regulator vanishing at $\tau_0$ as in Ref.~\cite{Bea:2025eov}. As in Ref.~\cite{Bea:2025eov}, we take $T=0.45$~GeV at $\tau_0=0.6$~fm/$c$, $\eta/s=0.16$, $\tau_\pi=5\eta/(\epsilon+p)$, and first-order initial data for all theories. To compare theories with different hydrodynamic variables, we use the frame-independent ratio $\chi\equiv(T^{xx}-T^{\tau\tau}/3)/(T^{\tau\tau}/3)$, which equals $\phi/p$ in MIS and DNMR theories.

\begin{figure}[h!]
\centering
\includegraphics[width=0.6\columnwidth]{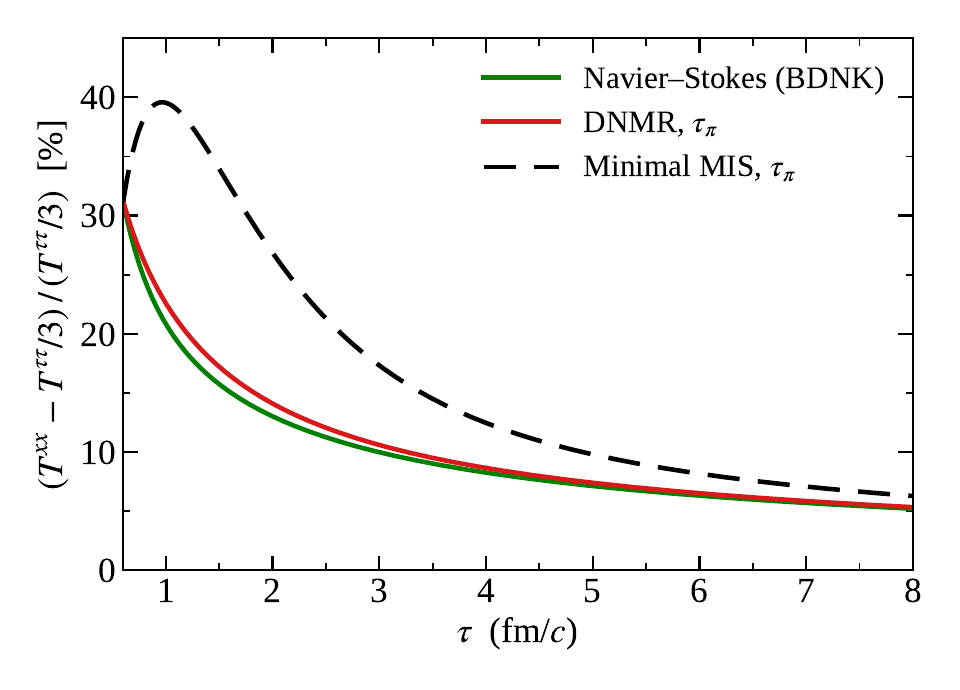}
\caption{Bjorken flow of a conformal fluid with $T=0.45$~GeV at $\tau_0=0.6$~fm/$c$ and $\eta/s=0.16$: ratio $\chi=(T^{xx}-T^{\tau\tau}/3)/(T^{\tau\tau}/3)$ for relativistic Navier--Stokes (BDNK) theory in the conformal limit of frame 1 (green), DNMR theory (red) and minimal MIS theory (black, dashed), with the same initial data and relaxation time $\tau_\pi=5\eta/(\epsilon+p)$.}
\label{fig:bjorken}
\end{figure}

Figure~\ref{fig:bjorken} shows the results. In minimal MIS theory, $\chi$ grows from $31\%$ at $\tau_0$ to $38\%$ at $\tau=1.2$~fm/$c$, about twice the Navier--Stokes value, as found in Ref.~\cite{Bea:2025eov}. DNMR theory instead follows relativistic Navier--Stokes theory closely. The maximum difference between the evolutions with $\tau_\pi$ and $\tau_\pi/2$, normalized to the Navier--Stokes viscous correction, is $67\%$ in minimal MIS theory and only $1.7\%$ in DNMR theory, comparable to the $1.3\%$ difference between the two frames of relativistic Navier--Stokes theory. The maximum difference between DNMR theory and Navier--Stokes theory in the Landau frame is $5\%$, comparable to the $4\%$ difference between a BDNK frame and the Landau frame.

This agreement does not mean that the second-order terms of DNMR theory are small. Since $\tau_\pi/\tau_0\simeq0.58$, at $\tau_0$ the terms on the right-hand side of Eq.~\eqref{eq:bj_mis}, normalized to the first-order term $2\eta/(3\tau)$, are $-\tau_\pi\dot\phi\simeq+102\%$, $-\delta_{\pi\pi}\phi/\tau\simeq-78\%$, $-\tau_{\pi\pi}\phi/(3\tau)\simeq-28\%$ and $\varphi_7\phi^2\simeq+4\%$. The first three are comparable to the first-order term, but the sum of all four nearly vanishes: the relaxation term is almost exactly compensated by the terms proportional to $\delta_{\pi\pi}$ and $\tau_{\pi\pi}$. The cancellation has a simple origin: for Bjorken flow of a conformal fluid, the Navier--Stokes stress decays as $\phi_{\rm NS}=2\eta/(3\tau)\propto\tau^{-2}$, so that $\tau_\pi\dot\phi_{\rm NS}\simeq-2\tau_\pi\phi_{\rm NS}/\tau$, which is almost compensated by $(\delta_{\pi\pi}+\tau_{\pi\pi}/3)\phi/\tau=\tfrac{38}{21}\tau_\pi\phi/\tau$. Minimal MIS theory retains only the relaxation term, so the compensation is lost and the second-order effects are overestimated.

Bjorken flow thus suggests that, for heavy-ion collisions, the complete second-order theory, DNMR, reproduces the first-order physics, but only through a cancellation between individually large terms, which relies on the specific structure of the flow. Such a cancellation is not guaranteed in general: transverse expansion, a nonconformal equation of state and fluctuating initial conditions modify both $\phi_{\rm NS}$ and the second-order terms, and the cancellation may degrade where gradients are larger, as in smaller systems. Relativistic Navier--Stokes theory reproduces the same physics without relying on it. This may provide a possible explanation of why DNMR theory is more sensitive to its regulator than BDNK theory.

\end{appendix}

\bibliographystyle{unsrt}
\bibliography{refs_BDNK}

\end{document}